\documentclass[a4paper,11pt]{article}
\pdfoutput=1
\usepackage{jheppub}
\usepackage{tikz}
\usepackage{pgfplots}
\usetikzlibrary{decorations.pathreplacing,arrows.meta}
\pgfplotsset{compat=1.17}
\usepackage{booktabs}
\usepackage{multirow}
\usepackage{bm}
\usepackage[most]{tcolorbox}
\usepackage{enumitem}
\newtcolorbox{resultbox}[1]{colback=blue!4,colframe=blue!45!black,boxrule=0.5pt,arc=2pt,left=6pt,right=6pt,top=3pt,bottom=3pt,
  fonttitle=\bfseries\small,coltitle=blue!45!black,colbacktitle=blue!10,title={#1},before skip=8pt,after skip=8pt}
\DeclareFontEncoding{LGR}{}{}
\DeclareMathAlphabet{\mathsfgrbf}{LGR}{cmss}{bx}{n}
\DeclareMathAlphabet{\mathsfbf}{OT1}{cmss}{bx}{n}
\newcommand{\bA}{\mathsfbf{A}}
\newcommand{\bB}{\mathsfbf{B}}
\newcommand{\bC}{\mathsfbf{C}}
\newcommand{\bCb}{\bar{\mathsfbf{C}}}
\newcommand{\bD}{\mathsfbf{D}}
\newcommand{\bH}{\mathsfbf{H}}
\newcommand{\bJ}{\mathsfbf{J}}
\newcommand{\bM}{\mathsfbf{M}}
\newcommand{\bL}{\mathsfbf{L}}
\newcommand{\bG}{\mathsfbf{G}}
\newcommand{\bp}{\mathsfbf{p}}
\newcommand{\px}{\mathsfbf{x}}
\newcommand{\py}{\mathsfbf{y}}
\newcommand{\sth}{\mathsfgrbf{j}}
\newcommand{\rk}{\operatorname{rank}}
\newcommand{\metric}{I_{f,f}}
\newcommand{\tr}{\operatorname{tr}}
\newcommand{\GK}{\operatorname{GKdim}}
\newcommand{\Deg}{\operatorname{Deg}}
\newcommand{\Hs}{{\cal H}}
\newcommand{\cV}{{\cal V}}
\newcommand{\CC}{\mathbb C}
\newcommand{\RR}{\mathbb R}
\newcommand{\ii}{{\rm i}}
\newcommand{\dd}{{\rm d}}

\title{\boldmath Color Singlets at Finite $N$:\\ The Shape of Phase Space and Hidden Fermions}

\author[a,b,c]{Robert de Mello Koch,}
\author[c]{Euihun Joung}
\author[c,d]{and Junggi Yoon}

\affiliation[a]{School of Science, Huzhou University, Huzhou 313000, China}
\affiliation[b]{Mandelstam Institute for Theoretical Physics, School of Physics, University of the Witwatersrand,\\ Private Bag 3, Wits 2050, South Africa}
\affiliation[c]{Department of Physics and Research Institute of Basic Science, Kyung Hee University,\\ Seoul 02447, Republic of Korea}
\affiliation[d]{International Research Institute for Quantum Materials, Kyung Hee University,\\ Seoul 02447, Republic of Korea}

\emailAdd{robert.demellokoch@gmail.com}
\emailAdd{euihun.joung@khu.ac.kr}
\emailAdd{junggi.yoon@khu.ac.kr}

\abstract{In a simple quantum-mechanical vector model of free bosonic quarks with $N$ colors and $f$ flavors, finite-$N$ effects are worked out exactly and their mechanisms made explicit.
The color singlets are polynomials in the mesons, the quark--antiquark pairs.
As for gauge invariants in general, they form $n_s$ copies of the Fock space of $n_p$ independent combinations of the mesons.
The model is analyzed through the dual pair correspondence for $(U(N),U(f,f))$, which gives both numbers: for finite $N<f$, $n_p=N(2f-N)$, and $n_s$ is the number of plane partitions in an $N\times(f-N)\times(f-N)$ box.
Two pictures of the finite-$N$ structure emerge.
First, finite $N$ shapes the phase space.
The $f\times f$ matrix of mesons has rank at most $N$, and such matrices form a cone of complex dimension $n_p$, the classical phase space of the mesons.
The cone covers flat space $n_s$ times, and its link, the shell of unit energy, has $n_s$ times the volume of the unit sphere.
Second, finite $N$ brings in fermions.
The $n_s$ copies are counted by the states of different mesons, made this time of fermionic quarks, with the same $N$ colors but only $f-N$ flavors.
A second, fermionic dual pair, $(U(N),U(2(f-N)))$, organizes these states into a single multiplet, of dimension $n_s$.
As in level--rank duality, $N$ plays two roles: it bounds the rank of the bosonic mesons, and sets the level of the fermionic mesons.
At large $N$ with $f/N$ fixed the color singlets have a third-order phase transition of Gross--Witten--Wadia type. The fermionic realization of the secondary invariants makes the thermodynamic interpretation of the transition explicit: below it the thermodynamics is that of $f^2$ free mesons, while above it the energy and the specific heat are those of $2fN-N^2$ quark oscillators.}

\begin{document}
\let\origpagenumbering\pagenumbering
\renewcommand\pagenumbering[1]{\def\pntmp{#1}\def\pnarabic{arabic}\ifx\pntmp\pnarabic\else\origpagenumbering{#1}\fi}
\maketitle

\clearpage
\let\pagenumbering\origpagenumbering
\pagenumbering{arabic}
\section{Introduction}
Finite $N$ is where holography meets its hardest questions:
the stringy exclusion principle \cite{Maldacena:1998bw,Jevicki:1999hb}, the microstates of black holes, and the bulk at finite Newton's constant.
Finite-$N$ physics has recently become a very active subject.
In gauge theories with adjoint matter, the relations among traces lead to the giant graviton expansion,
which writes the finite-$N$ spectrum as the large-$N$ one plus corrections from giant gravitons \cite{Imamura:2021ytr,Gaiotto:2021xce,Murthy:2022ien,Lee:2023iil,Budzik:2026ggq}.
Typical black hole microstates are fortuitous: they are BPS only at particular ranks, not in the large-$N$ limit \cite{Chang:2013fba,Chang:2022mjp,Choi:2022caq,Choi:2023znd,Choi:2023fnc,Chang:2024zqi,Chang:2024lxt,Chang:2025rqy}.
The gauge invariants split into primary and secondary invariants, and the secondary ones can be exponentially many \cite{deMelloKoch:2025loop,deMelloKoch:2025cec,deMelloKoch:2025qeq}.
In vector models, collective field theory has described the finite-$N$ Hilbert space of bilocal holography in the same terms \cite{deMelloKoch:2026dfo,Ahn:2026fop}.
In this paper we work out finite-$N$ effects exactly in a simple quantum-mechanical model of quarks,
and find that they have two simple faces: finite $N$ gives the phase space a definite shape, and it brings in hidden fermions, the color singlets of free fermionic quarks.

The model is the simplest vector model, the one whose finite-$N$ counting was studied in \cite{deMelloKoch:2025cec}
and whose Hilbert space was organized by trace relations in \cite{deMelloKoch:2026dfo,Ahn:2026fop}.
It is made of free bosonic oscillators, quarks and antiquarks, with $f$ flavors of each and colors in $U(N)$, and a Hamiltonian that counts them.
Contracting the colors of a quark and an antiquark gives a color singlet, a \emph{meson}.
The $f^2$ mesons form an $f\times f$ matrix $\bC^j_i$, and they commute with one another.
Every color singlet is a polynomial in the mesons acting on the vacuum.
For $N\ge f$ different polynomials give different states, and the color-singlet states form the Fock space of $f^2$ free mesons.
For $N<f$, which we assume from now on, this is no longer so.
Each entry of $\bC$ is a sum over only $N$ colors, so $\bC$ has rank at most $N$ and its $(N+1)\times(N+1)$ minors vanish as operators;
by the second fundamental theorem of invariant theory, they generate all the relations.
Our question is what remains once the minors are set to zero:
how many independent color singlets there are at each energy, how they are organized, and what they mean physically.

Much of the mathematics is known, each piece in its own field.
The color singlets form a representation of a dual pair of Howe, and the two numbers that organize them, called $n_p$ and $n_s$ below, are its Gelfand--Kirillov dimension and Bernstein degree \cite{Vogan:1991av,Nishiyama:2001bd};
$n_s$ counts plane partitions \cite{Erickson:2024bd};
the Hilbert series has a Hironaka decomposition, whose numerator is the character of a finite-dimensional representation \cite{Enright:1987es,Enright:2004hs};
and the phase space is a nilpotent orbit, a determinantal variety.
What has been missing is the physical meaning, and this paper aims to supply it:
the sheets and the volume of the phase space (sections~\ref{sec:classical} and~\ref{sec:counting}),
a model of fermionic quarks that realizes the numerator, with its hidden symmetry (section~\ref{sec:bf}),
and the thermodynamics that follows from it (section~\ref{sec:secondary-thermodynamics}).

The simplest case, $f=2$ and $N=1$, already shows the whole structure, and it will be our running example.
Expand the $2\times2$ matrix of mesons in Pauli matrices, $\bC=\bp_0\,1+\vec\bp\cdot\vec\sigma$.
This defines four linear combinations $\bp_\mu$ of the mesons, which we regard as the components of a complex four-momentum.
The single relation $\det \bC=0$ becomes the mass-shell condition of a massless particle, $\bp_0^2=\vec\bp^{\,2}$.
This equation restricts the four momenta to a complex light cone of complex dimension three, the phase space of a massless particle (as a complex space, the conifold).
Since $\bp_0^2$ can always be replaced by $\vec\bp^{\,2}$, every color singlet can be written in exactly one way as
\begin{equation}
    F_1(\vec\bp)\,+\,F_2(\vec\bp)\;\bp_0\,,
    \label{eq:towers-ex}
\end{equation}
with $F_1$ and $F_2$ arbitrary polynomials.
The color-singlet states are thus two copies of the Fock space of three free mesons $\vec\bp$:
one copy built on the vacuum, and one built on the state $\bp_0|0\rangle$.
Both numbers are geometric: the cone has three dimensions, hence three free mesons,
and over each $\vec\bp$ two points, $\bp_0=\pm\sqrt{\vec\bp^{\,2}}$, hence two copies,
the two sheets of one surface, like the Riemann surface of $\sqrt z$.
They will also turn out to be the two states of a hidden spin $\frac12$, the simplest case of the fermions that finite $N$ brings in, which we meet later.

The same structure persists for all $f$ and $N$.
The color-singlet states are $n_s$ copies of the Fock space of $n_p$ independent mesons,
\begin{equation}
    \Hs=\bigoplus_{j=1}^{n_s}\ \sth_j\;\CC[\px_1,\dots,\px_{n_p}]\,|0\rangle\,.
    \label{eq:hironaka-intro}
\end{equation}
This decomposition is called a Hironaka decomposition in commutative algebra \cite{Sturmfels:2008ait}.
It exists for the gauge invariants of any gauge theory of free fields~\cite{deMelloKoch:2025loop,deMelloKoch:2026dfo}; what depends on the model are the numbers $n_p$ and $n_s$.
It involves two kinds of invariants:
\begin{itemize}
\item The \emph{primary invariants} $\px_1,\dots,\px_{n_p}$ are $n_p$ combinations of the mesons that determine every other meson up to finitely many choices, as $\vec\bp$ determines $\bp_0$ up to a sign (section~\ref{sec:counting}).
Their polynomials $\CC[\px_1,\dots,\px_{n_p}]$ form one Fock space of $n_p$ independent, or free, mesons.
In the example they are the three components of $\vec\bp$.
\item The \emph{secondary invariants} $\sth_1,\dots,\sth_{n_s}$ are $n_s$ further polynomials in the mesons.
The $j$-th copy of the Fock space is built on the state $\sth_j|0\rangle$: its states are $F(\px)\,\sth_j|0\rangle$, with $F$ any polynomial in the primary invariants.
In the example they are $1$ and $\bp_0$.
\end{itemize}
The invariants are not unique, but their numbers $n_p$ and $n_s$ are, once the primary invariants are taken linear in the mesons, as we do throughout.

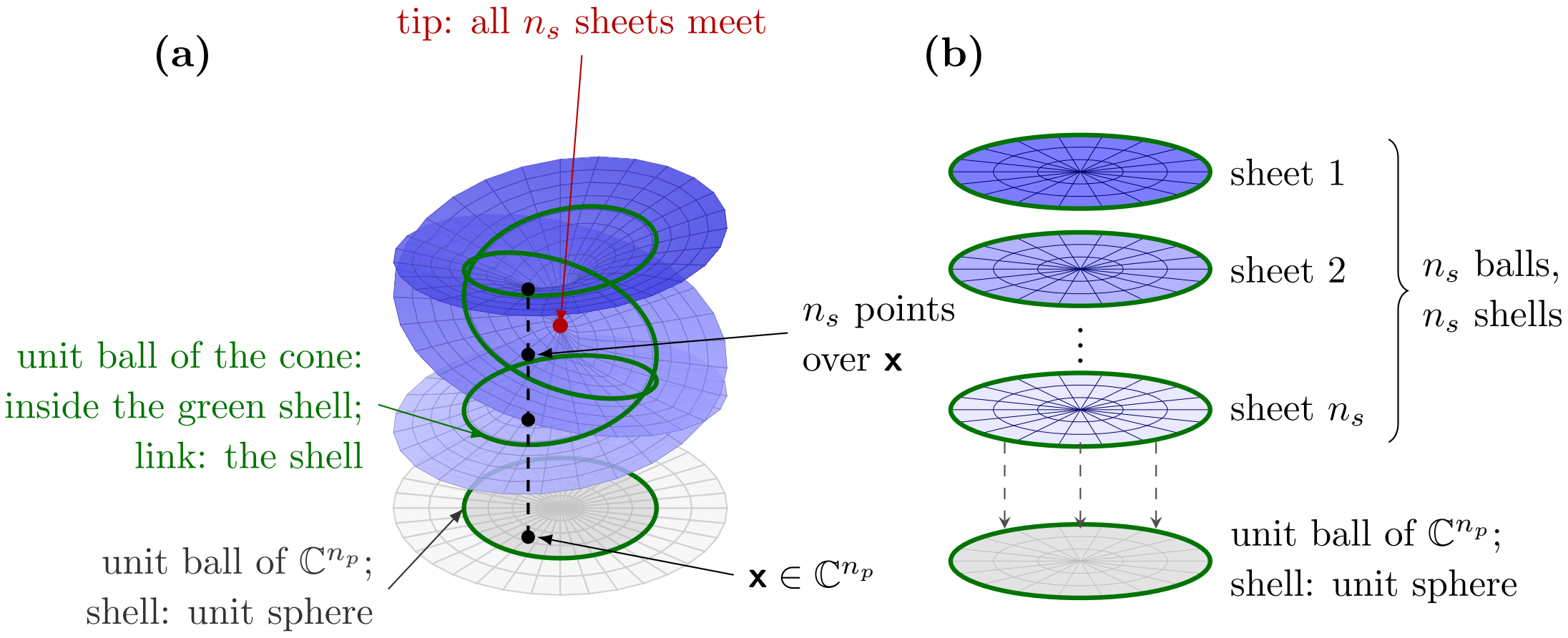
\begin{figure}[t]
\centering
\begin{tikzpicture}
\begin{axis}[name=A,view={30}{28},axis lines=none,width=5.8cm,height=6.8cm,
  xmin=-1.3,xmax=1.3,ymin=-1.3,ymax=1.3,zmin=-2.7,zmax=1.6,clip=false]
\addplot3[surf,shader=flat,draw=gray!35,fill=gray!6,domain=0.75:1.3,y domain=0:360,samples=3,samples y=37]
  ({x*cos(y)},{x*sin(y)},{-2.4});
\addplot3[surf,shader=flat,draw=gray!45,fill=gray!25,domain=0:0.75,y domain=0:360,samples=5,samples y=37]
  ({x*cos(y)},{x*sin(y)},{-2.4});
\addplot3[very thick,green!45!black,domain=0:360,samples=73,samples y=0] ({0.75*cos(x)},{0.75*sin(x)},{-2.4});
\addplot3[surf,shader=faceted interp,draw=blue!40!black,line width=0.08pt,
  colormap={s}{color=(blue!10) color=(blue!40) color=(blue!85!black!75)},opacity=0.85,
  domain=0.0005:1.3,y domain=0:1080,samples=10,samples y=82,z buffer=sort]
  ({x*cos(y)},{x*sin(y)},{1.25*x^(1/3)*cos(y/3)});
\addplot3[very thick,green!45!black,domain=0:1080,samples=217,samples y=0] ({0.75*cos(x)},{0.75*sin(x)},{1.25*0.75^(1/3)*cos(x/3)});
\coordinate (ballrim) at (axis cs:{0.75*cos(250)},{0.75*sin(250)},{1.25*0.75^(1/3)*cos(250/3+120)});
\coordinate (baserim) at (axis cs:{0.75*cos(-150)},{0.75*sin(-150)},-2.4);
\pgfmathsetmacro{\rr}{0.5}\pgfmathsetmacro{\tt}{-90}
\pgfmathsetmacro{\hh}{1.25*\rr^(1/3)}
\draw[dashed,thick] (axis cs:{\rr*cos(\tt)},{\rr*sin(\tt)},-2.4) -- (axis cs:{\rr*cos(\tt)},{\rr*sin(\tt)},{\hh*cos(\tt/3)});
\fill (axis cs:{\rr*cos(\tt)},{\rr*sin(\tt)},{\hh*cos((\tt+0)/3)}) circle (1.8pt);
\fill (axis cs:{\rr*cos(\tt)},{\rr*sin(\tt)},{\hh*cos((\tt+360)/3)}) circle (1.8pt);
\fill (axis cs:{\rr*cos(\tt)},{\rr*sin(\tt)},{\hh*cos((\tt+720)/3)}) circle (1.8pt);
\fill (axis cs:{\rr*cos(\tt)},{\rr*sin(\tt)},-2.4) circle (1.8pt);
\fill[red!70!black] (axis cs:0,0,0) circle (2pt);
\coordinate (tip) at (axis cs:0,0,0);
\coordinate (pt) at (axis cs:{\rr*cos(\tt)},{\rr*sin(\tt)},-2.4);
\coordinate (mid) at (axis cs:{\rr*cos(\tt)},{\rr*sin(\tt)},{\hh*cos((\tt+360)/3)});
\end{axis}
\node[font=\bfseries,anchor=north west] at ([xshift=-1.8cm,yshift=0.6cm]A.north west) {(a)};
\node[red!70!black,font=\small,anchor=south] (tl) at ([xshift=0.2cm,yshift=2.5cm]tip) {tip: all $n_s$ sheets meet};
\draw[red!70!black,-latex] (tl.south) -- (tip);
\node[font=\small,anchor=west,align=left] (pu) at ([xshift=2.4cm,yshift=0.2cm]mid) {$n_s$ points\\ over $\px$};
\draw[-latex,thin] (pu.west) -- ([xshift=0.08cm]mid);
\node[font=\small,anchor=west] (pz) at ([xshift=1.9cm,yshift=-0.35cm]pt) {$\px\in\CC^{n_p}$};
\draw[-latex,thin] (pz.west) -- ([xshift=0.08cm]pt);
\node[font=\small,green!45!black,anchor=east,align=right] (bl) at ([xshift=-1.0cm,yshift=0.3cm]ballrim) {unit ball of the cone:\\ inside the green shell;\\ link: the shell};
\draw[green!45!black,-latex] (bl.east) -- (ballrim);
\node[font=\small,gray!40!black,anchor=east,align=right] (bb) at ([xshift=-0.7cm,yshift=-0.75cm]baserim) {unit ball of $\CC^{n_p}$;\\ shell: unit sphere};
\draw[gray!40!black,-latex] (bb.east) -- (baserim);
\begin{scope}[shift={([xshift=2.7cm]A.north east)},>=stealth]
\node[font=\bfseries,anchor=north west] at (-1.6,0.6) {(b)};
\foreach \h/\col/\lab in {-0.8/blue!60/sheet 1, -1.7/blue!35/sheet 2, -3.0/blue!10/sheet $n_s$} {
  \fill[\col,opacity=0.85] (0,\h) ellipse (1.2 and 0.34);
  \foreach \rf in {0.33,0.67} \draw[blue!40!black,line width=0.15pt] (0,\h) ellipse ({1.2*\rf} and {0.34*\rf});
  \foreach \an in {0,20,...,340} \draw[blue!40!black,line width=0.15pt] (0,\h) -- ++({1.2*cos(\an)},{0.34*sin(\an)});
  \draw[very thick,green!45!black] (0,\h) ellipse (1.2 and 0.34);
  \node[font=\small,anchor=west] at (1.25,\h) {\lab};}
\node at (0,-2.3) {$\vdots$};
\fill[gray!22] (0,-4.4) ellipse (1.2 and 0.34);
\foreach \rf in {0.33,0.67} \draw[gray!50,line width=0.15pt] (0,-4.4) ellipse ({1.2*\rf} and {0.34*\rf});
\foreach \an in {0,20,...,340} \draw[gray!50,line width=0.15pt] (0,-4.4) -- ++({1.2*cos(\an)},{0.34*sin(\an)});
\draw[very thick,green!45!black] (0,-4.4) ellipse (1.2 and 0.34);
\foreach \x in {-0.7,0,0.7} \draw[->,dashed,gray!60!black] (\x,-3.3) -- (\x,-4.1);
\draw[decorate,decoration={brace,amplitude=5pt}] (2.85,-0.5) -- (2.85,-3.3) node[midway,right=5pt,font=\small,align=left] {$n_s$ balls,\\ $n_s$ shells};
\node[font=\small,anchor=west,align=left] at (1.25,-4.4) {unit ball of $\CC^{n_p}$;\\ shell: unit sphere};
\end{scope}
\end{tikzpicture}
\caption{A cartoon of the sheets and of the volume of the phase space.
(a) The cone lies over the space $\CC^{n_p}$ of the primary invariants (bottom).
Over each point $\px$ it has $n_s$ points, one on each sheet, and all the sheets meet at the tip.
The part of the cone inside the green shell is its unit ball, drawn over the unit ball of $\CC^{n_p}$ (gray disc).
The shell is a surface of fixed energy, the link of the cone.
(b) Each sheet carries one copy of the unit ball of $\CC^{n_p}$, and its shell one copy of the unit sphere,
so the unit ball of the cone has $n_s$ times the volume of the unit ball, and its link $n_s$ times the volume of the unit sphere.}
\label{fig:sheets}
\end{figure}

The classical phase space, obtained by setting the color charges to zero and dividing by color rotations,
is the cone of $f\times f$ matrices $\bC$ of rank at most $N$, a \emph{determinantal variety}.
Its complex dimension is $f^2$ minus $(f-N)^2$:
a matrix of rank $N$ is fixed by $N$ of its rows and $N$ of its columns,
and the remaining $(f-N)\times(f-N)$ block is then determined.
The primary invariants are global functions on the cone.
The mesons that are not primary invariants are multivalued functions of the primary invariants, as $\bp_0$ is of $\vec\bp$.
So the cone has finitely many sheets over the primary invariants (figure~\ref{fig:sheets}a).
Two sheets meet where two values of a multivalued meson coincide, and all of them meet at the tip of the cone, where every meson vanishes.
The sheets also show up in the volume of the phase space.
Call the \emph{unit ball} the region of the phase space where the classical energy, in units of one meson, is at most one,
and its \emph{link} the shell of unit energy that bounds it (figure~\ref{fig:sheets}).

\begin{resultbox}{Finite $N$ shapes the phase space (sections~\ref{sec:classical} and~\ref{sec:counting})}
The phase space of the color singlets is the cone of $f\times f$ matrices of rank at most $N$, of complex dimension $n_p=N(2f-N)$.
The primary invariants map it onto flat $\CC^{n_p}$, over which the cone has $n_s$ sheets, as many as there are copies of the Fock space;
the secondary invariants distinguish them.
In units of flat space, $n_s$ is also the volume of the unit ball of the cone, and of its link.
\end{resultbox}

The bilinears of the oscillators that are color singlets generate the non-compact group $U(f,f)$:
the flavor rotations $U(f)\times U(f)$, the mesons, which raise the energy, and their conjugates, which lower it.
This group and the color group $U(N)$ form a dual pair \cite{Howe:1989nad}:
each is generated by exactly the bilinears that are invariant under the other.
By Howe's theory of dual pairs, the color-singlet states form a single irreducible representation of $U(f,f)$.
Under $U(f)\times U(f)$ it splits into multiplets $\ell\otimes\bar\ell$, one for each Young diagram $\ell$ with at most $N$ rows.
The multiplet $\ell\otimes\bar\ell$ has $({\rm dim}_{U(f)}\ell)^2$ states, and each of them contains $|\ell|$ mesons, one for each box of $\ell$.
A meson has energy $2$, so we give it the Boltzmann weight $t={\rm e}^{-2\beta}$.
The color singlets are then counted by
\begin{equation}
    {\rm H}(t)=\sum_{\ell}\big({\rm dim}_{U(f)}\ell\big)^2\,t^{|\ell|}\,.
\end{equation}
Finite $N$ enters only through this bound, and by the Hironaka decomposition \eqref{eq:hironaka-intro}
\begin{equation}
    {\rm H}(t)=\frac{s(t)}{(1-t)^{n_p}}\,,
    \label{eq:H-s-intro}
\end{equation}
where the $n_p$ primary invariants give the denominator, and the numerator $s(t)$ counts the secondary invariants by their number of mesons, so that $s(1)=n_s$.
The pole of ${\rm H}(t)$ at $t=1$ then gives both numbers in closed form; in particular, with $r=f-N$, $n_s={\rm PP}(N,r,r)$ is the number of plane partitions that fit in an $N\times r\times r$ box \cite{Erickson:2024bd}.

The value of $n_s$ holds a surprise.
Besides counting plane partitions, it is the dimension of a single multiplet of $U(2r)$, with the rectangular Young diagram of $r$ rows and $N$ columns,
although $U(2r)$ is not a symmetry of the problem.
Where does it come from?
\begin{resultbox}{Finite $N$ brings in fermions (section~\ref{sec:bf})}
\centerline{$s(t)=Z_{\rm fer}(t)\,.$}\vspace{3pt}
The color singlets of bosonic quarks with $N$ colors and $f$ flavors are counted by $n_p$ independent mesons together with the color singlets of $N$ colors and $r=f-N$ flavors of fermionic quarks, whose partition function is $Z_{\rm fer}$.
Through a second, fermionic dual pair $(U(N),U(2r))$, the fermionic color-singlet states form a single multiplet of $U(2r)$, with the rectangular Young diagram $(N^r)$, so that $n_s={\rm dim}_{U(2r)}(N^r)$.
\end{resultbox}
We show this \emph{boson--fermion duality} in section~\ref{sec:bf}; its mathematical counterpart, not evident from the construction here, is the Enright--Shelton reduction of unitary highest weight modules \cite{Enright:1987es,Enright:2004hs}.
For $f=3$ and $N=1$, $s(t)=1+4t+t^2$.
The fermionic model then has $N=1$ color and $r=2$ flavors of quarks and of antiquarks.
Its color-singlet states are the vacuum, four states with one quark--antiquark pair, and one state with two pairs, which gives $1+4t+t^2$ again.
Under $U(4)=U(2r)$, the group generated by the color-singlet bilinears of the fermions, these six states form a single multiplet,
as the bosonic color-singlet states do under $U(f,f)$.
The number of colors plays two roles, as in level--rank duality:
it bounds the rank of $\bC$ for the bosons and sets the level, the length of the rows, for the fermions.
Exchanging filled and empty fermion states, a particle--hole symmetry, is why $s(t)$ is palindromic: its coefficients read the same backwards.
The fermions also give a physical interpretation of the thermodynamics. At large $N$ with $f/N$ fixed the color singlets have a third-order phase transition at $e^{-1/T_c}=N/(2f-N)$, with the temperature in units of the quark energy. Transitions of this kind are known in free gauge theories with fundamental matter \cite{Schnitzer:2004qt}, and the corresponding matrix-model free energy was obtained in \cite{Santilli:2020}. The fermionic description reveals the role of the secondary invariants in the transition: below $T_c$ they restore the thermodynamics of $f^2$ free mesons, while above $T_c$ they give the energy and the specific heat of $n_p$ quark oscillators, the $2fN$ of the quarks and antiquarks less the $N^2$ removed by the color reduction.

Beyond finite $N$, our model belongs to a wide family. In the language of field theory it is a vector model: its color singlets are bilinears, the mesons, rather than traces of arbitrary length \cite{Moshe:2003xn}.
Its flavors are like a finite number of modes of a field, or the points of a discretized space, here all with the same energy;
field theory is the limit $f\to\infty$ with the energies restored.
The same kind of cone, a determinantal variety, appears in supersymmetric QCD as the classical moduli space of the mesons \cite{Seiberg:1994pq,Gray:2008yu}.
There its Hilbert series counts the chiral operators; here it counts the color singlets.
More broadly, vector models describe the Wilson--Fisher and Gross--Neveu fixed points \cite{Wilson:1971dc,Gross:1974jv}
and underlie bosonization in Chern--Simons-matter theories \cite{Aharony:2011jz,Giombi:2011kc,Aharony:2012ns,Jain:2013gza,Aharony:2015mjs,Karch:2016sxi,Seiberg:2016gmd}.
In all of them the bilinears of $N$ colors obey the same rank relations,
which the model studied here isolates in their simplest form.
The duality found here is of a different kind from that bosonization, which exchanges the number of colors with a level at a fixed number of flavors: here the colors are fixed and the flavors change from $f$ to $f-N$.
We hope that the exact picture of this simple model will help with the questions raised at the beginning,
and we return to them in sequels to this paper: the giant graviton expansion, matrix models and supersymmetric gauge theory.

The paper is organized as follows.
Section~\ref{sec:setup} constructs $\Hs$ and counts its states, and section~\ref{sec:GK} extracts $n_p$ and $n_s$;
sections~\ref{sec:classical} and~\ref{sec:counting} give them their geometric meaning;
section~\ref{sec:bf} derives the boson--fermion duality, and section~\ref{sec:secondary-thermodynamics} uses it for the thermodynamics and finds the phase transition at large $N$.
Section~\ref{sec:discussion} summarizes the results and gives an outlook.

\section{Color singlets as one representation of $U(f,f)$}
\label{sec:setup}
\label{sec:construction}

\subsection{Oscillators and symmetries}
\label{sec:oscillators}

Consider bosonic oscillators with annihilation operators $a^i_a$ and $b^a_i$,
and creation operators $\tilde a^a_i=a^i_a{}^\dagger$ and $\tilde b^i_a=b^a_i{}^\dagger$, like the modes of a complex scalar field.
Here $i,j=1,\dots,f$ are flavor indices and $a,b=1,\dots,N$ are color indices.
They satisfy $[a^i_a,\tilde a^b_j]=\delta^i_j\,\delta^b_a$ and
$[b^a_i,\tilde b^j_b]=\delta^j_i\,\delta^a_b$, and all other commutators vanish.
The vacuum $|0\rangle$ is annihilated by all $a^i_a$ and $b^a_i$.
The operator $\tilde a^a_i$ creates a \emph{quark}, in the fundamental of the color group $U(N)$,
and $\tilde b^i_a$ creates an \emph{antiquark}, in the antifundamental.
Color rotations are generated by
\begin{equation}
    \bJ^a{}_b=\tilde a^a_i\,a_b^i-\tilde b^i_b\,b^a_i\,.
    \label{eq:color-generators}
\end{equation}
Each oscillator carries one flavor index and one color index, so flavor and color enter on the same footing.
We decompose the Fock space $\cal F$ under color, and keep the color singlets.
The color-invariant bilinears generate the group $U(f,f)$.
Its generators are \cite{Gunaydin:1981yq,Bars:1982ep}
\begin{equation}
     \bA_i{}^j=\tilde a^a_i\,a_a^j
     +\frac{N}2\,\delta_i^j\,,
     \qquad
     \bB_i{}^j=-\tilde b^j_a\,b_i^a
     -\frac{N}2\,\delta_i^j\,,
     \qquad
     \bC^j_i=\tilde a^a_i\,\tilde b_a^j\,,
     \qquad
     \bCb^j_i=a_a^j\,b^a_i\,.
     \label{eq:uff-generators}
\end{equation}
The generators $\bA$ and $\bB$ rotate the flavors of the quarks and of the antiquarks separately, and generate $U(f)\times U(f)$.
Its diagonal subgroup, generated by $\bA_i{}^j+\bB_i{}^j$, is the flavor symmetry $U(f)$ of the particles.
The sign in $\bB$ makes the antiquarks conjugate to the quarks under every group: $\tilde a^a_i$ is a fundamental of $U(N)$ and of the first $U(f)$, and $\tilde b^j_a$ an antifundamental of $U(N)$, of the second $U(f)$ and of the diagonal $U(f)$, with flavor charge $-1$.
The meson $\bC^j_i$ creates a quark--antiquark pair, and $\bCb^j_i=(\bC^i_j)^\dagger$ annihilates one.
The mesons commute with the color generators \eqref{eq:color-generators} and with each other, and their commutator with their conjugates closes on $\bA$ and $\bB$:
\begin{equation}
    [\bJ^a{}_b\,,\,\bC^j_i]=0\,,\qquad
    [\bC^j_i\,,\,\bC^l_k]=0\,,\qquad
    [\bCb^j_i\,,\,\bC^l_k]=\delta^l_i\,\bA_k{}^j-\delta^j_k\,\bB_i{}^l\,.
    \label{eq:CbC}
\end{equation}
The first two relations will be used throughout: the mesons are color singlets, and they can be treated as commuting variables.
The shifts $\pm N/2$ in $\bA$ and $\bB$ come from the symmetric ordering of the bilinears;
with them, \eqref{eq:CbC} has no extra constant.
The Hamiltonian is
\begin{equation}
    \bH=\bA_i{}^i-\bB_i{}^i=\tilde a^a_i\,a^i_a+\tilde b^i_a\,b^a_i+fN\,.
    \label{eq:H-def}
\end{equation}
It generates a $U(1)$ in the center of $U(f)\times U(f)$, so the energy is itself a generator of $U(f,f)$.

Let $\Hs$ be the space of all color-singlet states.
Its partition function is
\begin{equation}
    Z(q)={\rm Tr}_{\Hs}\big(q^{\bH}\big)=q^{fN}\,{\rm H}(t)\,,\qquad t=q^2\,.
    \label{eq:Z-and-H}
\end{equation}
Here $q={\rm e}^{-\beta}$ is the Boltzmann weight of one quantum.
The factor $q^{fN}$ is the zero-point energy.
A meson has two quanta, so we use $t=q^2$ throughout.
The \emph{Hilbert series}
\begin{equation}
    {\rm H}(t)=\sum_{k=0}^\infty h_k\,t^k
\end{equation}
counts the independent color singlets: $h_k$ of them have $k$ mesons, that is, degree $k$.
\subsection{The dual pair $(U(N),U(f,f))$}
\label{sec:dual-pair}

We need only the main statement of the dual pair correspondence; proofs and a detailed treatment of all dual pairs can be found in \cite{Basile:2020gqi}
and in the original references \cite{Howe:1989trans,Howe:1989nad,Howe:1987tv,Kashiwara:1978ssw}.

We begin with the simplest example, one flavor.
For $f=1$, the generators of $U(1,1)$ are
$\bA=\tilde a^a\,a_a+\tfrac N2$, $\bB=-\tilde b_a\,b^a-\tfrac N2$, $\bC=\tilde a^a\,\tilde b_a$ and $\bCb=a_a\,b^a$.
With the energy $\bH=\bA-\bB$ they satisfy $[\bH,\bC]=2\,\bC$, $[\bH,\bCb]=-2\,\bCb$ and $[\bCb,\bC]=\bH$,
the commutation relations of $SU(1,1)$ with $\bC$ and $\bCb$ as raising and lowering operators.
The only color-invariant contraction of one $\tilde a^a$ and one $\tilde b_b$ is $\bC=\tilde a^a\tilde b_a$,
so the color singlets are the states $\bC^n|0\rangle$ with $n=0,1,2,\dots$.
They form a \emph{lowest weight} representation: its energy is bounded from below, and it is built by $\bC$ on a lowest state of energy $N$, here the vacuum.
Its partition function is $Z(q)=q^N/(1-q^2)$, that is, ${\rm H}(t)=1/(1-t)$:
one free meson and no relation, as expected for $f\le N$.

\paragraph{Howe's theorem.}
The bilinears of the oscillators generate all linear canonical transformations,
the Bogoliubov transformations, which form a symplectic group acting on the Fock space $\cal F$ \cite{Howe:1989trans}.
A dual pair $(G,G')$ is a pair of subgroups of this group such that each one is the full set of symmetries commuting with the other;
here $G=U(N)$ and $G'=U(f,f)$.
We write $[\lambda]_G$ for the irreducible representation of a group $G$ with label $\lambda$, and $\overline{[\lambda]}_G$ for its conjugate;
for $U(N)$ and $U(f)$ the label is a Young diagram or, more generally, a highest weight.
Howe's theorem says that the Fock space decomposes as
\begin{equation}
    {\cal F}=\bigoplus_{\zeta}\,[\zeta]_{U(N)}\otimes[\theta(\zeta)]_{U(f,f)}\,,
    \label{eq:howe}
\end{equation}
where $\zeta$ runs over the color multiplets that appear in $\cal F$,
and the label $\theta(\zeta)$ of the irreducible representation of $U(f,f)$ is fixed by $\zeta$.
Each $\zeta$ appears once, and $\theta$ is a one-to-one correspondence between the representations of the two groups that appear in $\cal F$:
the representation of one group fixes that of the other.
The color-singlet sector is the term with the trivial representation $\zeta=0$ of $U(N)$, whose color multiplet is one-dimensional,
so $\Hs=[\theta(0)]_{U(f,f)}$ is itself an irreducible representation of $U(f,f)$.
The map $\theta$ is unrelated to the secondary invariants $\sth_j$.

\paragraph{The color singlets are polynomials in the mesons.}
Since each meson adds two quanta, the $\bC^j_i$ raise the energy and the $\bCb^j_i$ lower it,
so all the representations in \eqref{eq:howe} are of lowest weight type.
For the color singlets the lowest state is the vacuum: it has no oscillators, so $\bCb^j_i|0\rangle=0$.
In an irreducible representation any one state generates all the others,
so $\Hs$ is spanned by the generators of $U(f,f)$ acting on the vacuum.
Since the $\bCb^j_i$ annihilate it and the $\bA_i{}^j$, $\bB_i{}^j$ act on it as the constants $\pm\frac N2\,\delta_i^j$, the lowest weight of $\Hs$,
only the mesons remain:
\begin{equation}
    \Hs=\big\{\,P(\bC)\,|0\rangle\,\big\}\,,
    \label{eq:Hs-PC}
\end{equation}
with $P$ any polynomial.
For $SU(N)$ one could also contract $N$ quarks with the $\epsilon$ tensor into a baryon;
for $U(N)$ such states carry a determinant charge and are not color singlets \cite{Ahn:2026lvt}.
But \eqref{eq:Hs-PC} does not tell us which polynomials give independent states.
The polynomials that give zero are the \emph{relations},
and $\Hs$ is the ring of polynomials in the $\bC^j_i$ modulo the relations.
The question of the introduction is the structure of this ring.

\subsection{Counting the color singlets: Young diagrams and the rank relations}
\label{sec:seesaw}

To find out, we decompose $\Hs$ under the compact subgroup $U(f)\times U(f)$ of $U(f,f)$, generated by $\bA_i{}^j$ and $\bB_i{}^j$.
We do so by building $\Hs$ from a simpler dual pair, $(U(N),U(f))$, which the quarks and the antiquarks each carry.
We label a Young diagram by its row lengths, $\ell=(\ell_1,\ell_2,\dots)$, and write $|\ell|$ for its number of boxes.
The diagram $(n)$ is a single row of $n$ boxes, $(1^h)$ a single column of $h$ boxes, $(m^h)$ the rectangle with $h$ rows of length $m$,
and $\ell^T$ is the transposed diagram.

Consider first the states made of quarks only,
$\tilde a^{a_1}_{i_1}\cdots\tilde a^{a_k}_{i_k}|0\rangle$.
Since the $\tilde a$'s commute with each other, such a state does not change
when the pairs $(i_s,a_s)$ are permuted, that is, when color and flavor indices are permuted together.
So whenever the color indices have the symmetry of a Young diagram $\ell$,
the flavor indices have the symmetry of the same Young diagram.
Schur--Weyl duality then says that the states with $k$ quarks split as
\begin{equation}
    \bigoplus_{|\ell|=k}\,[\ell]_{U(N)}\otimes[\ell]_{U(f)}\,,
    \label{eq:schur-weyl}
\end{equation}
with each $\ell$ appearing once.
Here $\ell$ has at most $N$ rows, because there are only $N$ colors,
and at most $f$ rows, because there are only $f$ flavors.
For the antiquarks the same argument, with a Young diagram $\tilde\ell$, gives the conjugate multiplets $\bigoplus_{|\tilde\ell|=k}\overline{[\tilde\ell]}_{U(N)}\otimes\overline{[\tilde\ell]}_{U(f)}$,
under the color group and the second flavor group $U(f)$, generated by $\bB_i{}^j$, and equally under the diagonal one.

A state with color multiplet $[\ell]_{U(N)}$ from the $\tilde a$'s and $\overline{[\tilde\ell]}_{U(N)}$ from the $\tilde b$'s
contains a color singlet only if $\tilde\ell=\ell$, and then exactly one.
In it all the color indices are contracted, and each contracted pair $\tilde a^a_i\,\tilde b^j_a$ becomes a $\bC^j_i$, in agreement with \eqref{eq:Hs-PC}.
Hence $\mathcal H$ contains each multiplet $[\ell]_{U(f)}\otimes\overline{[\ell]}_{U(f)}$ of $U(f)\times U(f)$ with at most $\min(f,N)$ rows exactly once, and no other. Its content under the diagonal flavor group $U(f)$ follows by restricting these tensor products to the diagonal subgroup. The multiplet labeled by $\ell$ is spanned by the products of $|\ell|$ mesons whose lower and upper indices are each symmetrized according to $\ell$.
For a single row $\ell=(n)$ and a single column $\ell=(1^h)$ they are
\begin{equation}
    \bC^{(j_1}_{(i_1}\cdots \bC^{j_n)}_{i_n)}\,|0\rangle\,,
    \qquad
    \bC^{[j_1}_{[i_1}\cdots \bC^{j_h]}_{i_h]}\,|0\rangle\,.
    \label{eq:row-column}
\end{equation}
Each box of $\ell$ is one meson, hence one power of $t$.
Summing over $\ell$ gives the sum quoted in the introduction:
\begin{equation}
    Z(q)=q^{fN}\sum_{\ell}\,\big({\rm dim}_{U(f)}\ell\big)^2\,t^{|\ell|}\,,
    \label{eq:Z-sum}
\end{equation}
where ${\rm dim}_{U(f)}\ell$ is the dimension of the $U(f)$ multiplet with Young diagram $\ell$.
For $f=1$, $\ell=(n)$ and \eqref{eq:Z-sum} gives back $q^N/(1-q^2)$.
For the running example, $f=2$ and $N=1$, again $\ell=(n)$, and $({\rm dim}_{U(2)}\ell)^2=(n+1)^2$ counts the states $\bC^{(j_1}_{(i_1}\cdots \bC^{j_n)}_{i_n)}|0\rangle$,
symmetric in the $n$ lower and in the $n$ upper indices, each taking two values.
Summing over $n$,
\begin{equation}
    Z(q)=q^2\sum_{n\ge0}(n+1)^2\,t^n=q^2\,\frac{1+t}{(1-t)^3}\,,
    \label{eq:Z-running}
\end{equation}
two copies of the Fock space of three free mesons, as in \eqref{eq:towers-ex}.

\paragraph{The seesaw.}
In the language of dual pairs, the step just made is a seesaw \cite{Kudla:1984seesaw}:
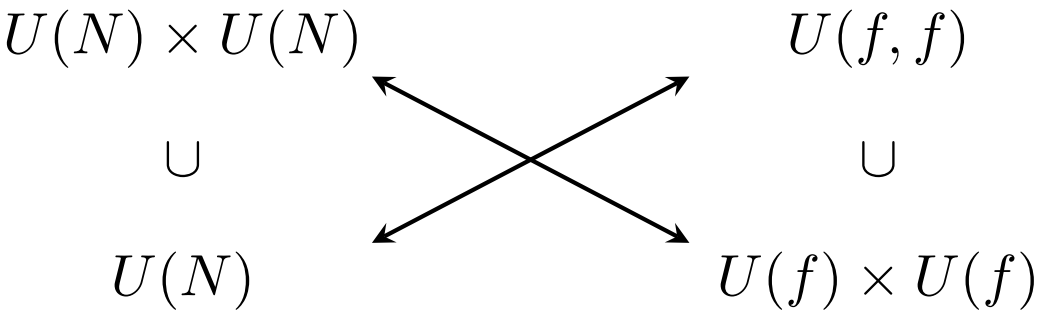
\begin{equation}
\begin{tikzpicture}[baseline=(c.base),
    dual/.style={<->,>=stealth,thick}]
  \node (G)  at (0,1.6)   {$U(N)\times U(N)$};
  \node (K)  at (0,0)     {$U(N)$};
  \node (Hp) at (4.6,1.6) {$U(f,f)$};
  \node (H)  at (4.6,0)   {$U(f)\times U(f)$};
  \node (c)  at (2.3,0.8) {};
  \node at (0,0.8)   {$\cup$};
  \node at (4.6,0.8) {$\cup$};
  \draw[dual] (1.25,1.35) -- (3.35,0.25);
  \draw[dual] (1.25,0.25) -- (3.35,1.35);
\end{tikzpicture}
    \label{eq:seesaw-main}
\end{equation}
The two diagonals of the diagram are dual pairs, $(U(N),U(f,f))$ and $(U(N)\times U(N),U(f)\times U(f))$;
the two factors of $U(N)\times U(N)$ rotate the colors of the quarks and of the antiquarks separately.
The seesaw identity, a consequence of Howe's theorem, says that the multiplicity of $[\zeta]_{U(N)}$ in $[\ell]_{U(N)}\otimes\overline{[\tilde\ell]}_{U(N)}$, on the left,
equals the multiplicity of $[\ell]_{U(f)}\otimes\overline{[\tilde\ell]}_{U(f)}$ in $[\theta(\zeta)]_{U(f,f)}$, on the right.
For $\zeta=0$, the left side is the number of color singlets found above, one if $\tilde\ell=\ell$ and none otherwise,
and the right side is the multiplicity in $\Hs$.
The same diagram, with fermions, will give the fermionic color singlets in section~\ref{sec:bf}.

\paragraph{The rank relations.}
The two bounds on the number of rows of $\ell$ play different roles.
The bound $f$ is automatic: an $f\times f$ matrix has no minor larger than $f\times f$.
The bound $N$ is where the relations come from,
and the reason given in the introduction, that each entry of $\bC$ is a sum over $N$ colors, holds at the operator level.
Think of $\bC^j_i$ as an $f\times f$ matrix with row index $i$ and column index $j$,
and consider one of its $(N+1)\times(N+1)$ minors, which up to a factor $(N+1)!$ is
\begin{equation}
    \bC^{[j_1}_{i_1}\cdots \bC^{j_{N+1}]}_{i_{N+1}}
    =\tilde a^{a_1}_{i_1}\cdots\tilde a^{a_{N+1}}_{i_{N+1}}\;
    \tilde b^{[j_1}_{a_1}\cdots\tilde b^{j_{N+1}]}_{a_{N+1}}\,.
\end{equation}
Since the $\tilde b$'s commute with each other,
antisymmetrizing their $N+1$ flavor indices also antisymmetrizes their $N+1$ color indices.
But a color index takes only $N$ values, so the product vanishes.
Hence
\begin{equation}
    \text{every }(N+1)\times(N+1)\text{ minor of the matrix }\bC^j_i\text{ vanishes:}\qquad
    \rk \bC\le N\,,
    \label{eq:relation}
\end{equation}
as operators, not only on the vacuum.
This is the condition that defines the cone of the introduction, the determinantal variety of matrices of rank at most $N$,
which we study in section~\ref{sec:classical}.
The vanishing minor is the single-column state $\ell=(1^{N+1})$ of \eqref{eq:row-column}, which is absent from \eqref{eq:Z-sum}.

These are all the relations.
The polynomials in an $f\times f$ matrix modulo the ideal generated by its $(N+1)\times(N+1)$ minors form the \emph{determinantal ring},
and a classical result of commutative algebra gives its Hilbert series:
it is exactly the sum \eqref{eq:Z-sum} \cite{Bruns:1988dr}.
The minors vanish on $\Hs$ and the two counts agree, so $\Hs$ is the determinantal ring.
This answers the question of section~\ref{sec:dual-pair}.
In invariant theory this is the second fundamental theorem for $U(N)$ \cite{Weyl:1939cg};
for the vector model, see also appendix B of \cite{deMelloKoch:2026dfo}.
For $f\le N$ there is no such minor, and the $\bC^j_i$ satisfy no relation, as in the example $f=1$.
For the running example $(f,N)=(2,1)$ there is a single relation, $\det \bC=0$, the light-cone condition of the introduction.

\subsection{The same count as an integral over color rotations}
\label{sec:color-integral}

The sum \eqref{eq:Z-sum} counts the states diagram by diagram.
Projecting onto color singlets instead gives an integral over color rotations.
We use it for the worldline path integral of section~\ref{sec:classical} and for the fermionic model of section~\ref{sec:bf}.

Let $U(g)$ be the operator that performs the color rotation $g\in U(N)$ on the Fock space:
it multiplies each $\tilde a^a_i$ by $g$ and each $\tilde b^i_a$ by $g^{-1}$, and it leaves the vacuum invariant.
Its average over the color group, with the invariant measure normalized to $\int\dd g=1$, is the projector onto the color singlets,
so $Z(q)$ is the average of ${\rm Tr}_{\cal F}\big(q^{\bH}\,U(g)\big)$.
For $g={\rm diag}(z_1,\dots,z_N)$, each oscillator $\tilde a^a_i$ contributes a geometric series $1/(1-q\,z_a)$ and each $\tilde b^i_a$ a series $1/(1-q/z_a)$,
so with the zero-point energy $fN$
\begin{equation}
    Z(q)=\int_{U(N)}\dd g\;\frac{q^{fN}}{\det(1-q\,g)^f\,\det(1-q\,g^{-1})^f}\,.
    \label{eq:Z-integral}
\end{equation}
This is the Molien--Weyl formula, the standard way of counting gauge-invariant operators \cite{Benvenuti:2006qr,Dolan:2007rq}.

The integral reproduces the sum \eqref{eq:Z-sum}. By the Cauchy identity \cite{Macdonald:1995sf},
\begin{equation}
    \frac{1}{\det(1-q\,g)^f}=\sum_{\ell}\,\big({\rm dim}_{U(f)}\ell\big)\,q^{|\ell|}\,\chi_\ell(g)\,,
\end{equation}
where $\chi_\ell$ is the character of $[\ell]_{U(N)}$.
It vanishes when $\ell$ has more than $N$ rows, and ${\rm dim}_{U(f)}\ell$ vanishes when $\ell$ has more than $f$ rows.
The factor with $g^{-1}$ gives the conjugate characters $\overline{\chi_{\tilde\ell}(g)}$,
and the orthogonality $\int\dd g\,\chi_\ell(g)\,\overline{\chi_{\tilde\ell}(g)}=\delta_{\ell\tilde\ell}$ gives \eqref{eq:Z-sum}.
In this language the rank relations are the vanishing of the characters of diagrams with more than $N$ rows.

For $N=1$ only single rows $\ell=(n)$ survive, with ${\rm dim}_{U(f)}(n)=\binom{n+f-1}{n}$, and the sum can be done:
\begin{equation}
    \frac{Z(q)}{q^f}=\sum_{n\ge0}\binom{n+f-1}{n}^{\!2}\,t^n
    =\frac{\sum_{k=0}^{f-1}\binom{f-1}{k}^2\,t^k}{(1-t)^{2f-1}}\,.
    \label{eq:Z-N1}
\end{equation}
For $f=1$ this is $1/(1-t)$, the states $\bC^n|0\rangle$ of section~\ref{sec:dual-pair},
and for $f=2$ it is $(1+t)/(1-t)^3$, which is \eqref{eq:Z-running}.

\section{Two numbers: $n_p$ free mesons and $n_s$ copies}
\label{sec:GK}

The Hilbert series hides two numbers.
As we saw in the introduction, every color-singlet state is built from two kinds of ingredients.
The first are $n_p$ linear combinations of the mesons with no relation among them, so they behave like $n_p$ free mesons.
The second are $n_s$ further states, each the starting point of one copy of the Fock space of these free mesons.
In this section we define $n_p$ and $n_s$ precisely, show how they control the growth of the number of states, and compute them.
In that context they are called the Gelfand--Kirillov (GK) dimension and the Bernstein degree.

\subsection{The Hironaka decomposition of the Hilbert series}
\label{sec:hilbert}

The introduction stated the Hironaka decomposition \eqref{eq:hironaka-intro} of $\Hs$ \cite{Sturmfels:2008ait}.
For the color-singlet sector of the vector model it was used in \cite{deMelloKoch:2026dfo} to organize the finite-$N$ Hilbert space, and for matrix integrals in \cite{deMelloKoch:2026sec}.
We call the $j$-th term of \eqref{eq:hironaka-intro}, the space $\CC[\px_1,\dots,\px_{n_p}]\,\sth_j|0\rangle$ of all states $F(\px)\,\sth_j|0\rangle$ with $F$ a polynomial, the $j$-th \emph{copy}.
It looks like the Fock space of $n_p$ free mesons, with $\sth_j|0\rangle$ in the role of the vacuum.
The copies are in one-to-one correspondence with the secondary invariants; we speak of copies for the states and of secondary invariants for the polynomials $\sth_j$.
The direct sum in \eqref{eq:hironaka-intro} means that every color singlet is a sum of one state from each copy, $\sum_jF_j(\px)\,\sth_j|0\rangle$, in exactly one way.
This is the non-trivial part of the statement: there is no relation $\sum_jF_j\,\sth_j=0$ with $F_j$ not all zero.
In the running example, $F_1(\vec\bp)+F_2(\vec\bp)\,\bp_0=0$ forces $F_1=F_2=0$.
In general this property is not automatic, and in commutative algebra a ring that has it is called Cohen--Macaulay.
For us it is guaranteed by a theorem of Hochster and Roberts \cite{Hochster:1974}:
the invariants of a group like $U(N)$, whose representations are completely reducible, always form such a ring,
and $\Hs$ is of this kind, since it consists of the $U(N)$-invariant polynomials in the creation operators.
The sum is direct, but it need not be orthogonal: two states from different copies are linearly independent, but their inner product in the Fock space need not vanish.

For the color singlets the primary invariants can be chosen linear in the $\bC^j_i$ (section~\ref{sec:primaries}).
Each of them then contributes a factor $1/(1-t)$, which gives \eqref{eq:H-s-intro} with
\begin{equation}
    s(t)=\sum_{n=0}^{\bar n}s_n\,t^n\,,\qquad s_0=1\,,\qquad s_n\in\mathbb Z_{\ge0}\,.
    \label{eq:hironaka}
\end{equation}
Here $s_n$ is the number of secondary invariants of degree $n$, that is, the number of copies whose lowest state has $n$ mesons;
the copy built on the vacuum gives $s_0=1$, and $\bar n$, the degree of $s(t)$, is the largest number of mesons in a secondary invariant.
Because the sum is direct, the Hilbert series is the sum of those of the copies, $t^{\deg\sth_j}/(1-t)^{n_p}$, so each copy contributes one term $t^{\deg\sth_j}$ to $s(t)$ and the $s_n$ are non-negative. For a ring without this property, $(1-t)^{n_p}{\rm H}(t)$ can have negative coefficients.
For the running example, \eqref{eq:Z-running} gives $n_p=3$ and $s(t)=1+t$,
and for $N=1$ and any $f$, \eqref{eq:Z-N1} gives $n_p=2f-1$, $s(t)=\sum_k\binom{f-1}{k}^2t^k$ and $n_s=\binom{2f-2}{f-1}$.
We will find $n_p=N(2f-N)$ in general in section~\ref{sec:GK-direct}.

The secondary invariants depend on the choice of primary invariants, and so does their number.
Primary invariants of degrees $d_1,\dots,d_{n_p}$ in the mesons contribute $1/(1-t^{d_k})$ instead of $1/(1-t)$,
and the number of secondary invariants becomes $d_1\cdots d_{n_p}$ times the number $n_s$ found with linear ones.
Throughout this paper the primary invariants are linear, and then $n_p$ and the $s_n$ are fixed by ${\rm H}(t)$, since $s(t)=(1-t)^{n_p}{\rm H}(t)$.

\subsection{Growth of the number of states: Gelfand--Kirillov dimension and Bernstein degree}
\label{sec:GK-hilbert}

An infinite-dimensional representation has infinitely many states, but the rate at which their number grows is finite and useful.
Take a representation $V$ of a Lie algebra $\mathfrak g$ and a finite-dimensional subspace $W$ that generates it.
Let $V_{\le n}$ be the space of states that we reach from $W$ with at most $n$ generators,
and $V_n$ the states that are new at step $n$, so that $\dim V_n=\dim V_{\le n}-\dim V_{\le n-1}$.
Think of $n$ as a radius: $V_{\le n}$ is a ball, and $V_n$ its shell.
For large $n$,
\begin{equation}
    \dim V_{\le n}\simeq c\,\frac{n^d}{d!}\,,\qquad \dim V_n\simeq c\,\frac{n^{d-1}}{(d-1)!}\,,
    \label{eq:GK-def}
\end{equation}
and the integers $d$ and $c$ do not depend on $W$.
They are called the GK dimension, $\GK V=d$, and the Bernstein degree, $\Deg V=c$ \cite{Vogan:1991av}.
For $d$ free oscillators, starting from the vacuum, the ball holds the states with at most $n$ quanta and the shell those with exactly $n$,
and $\dim V_{\le n}=\binom{n+d}{d}\simeq n^d/d!$.
So $d$ counts the oscillators, and $c=1$.

For the color singlets we also start from the vacuum, and write $\Hs_{\le n}$ and $\Hs_n$ for the ball and the shell.
Of the generators, only the mesons $\bC^j_i$ add quanta, one meson each,
so $\Hs_{\le n}$ holds the states with at most $n$ mesons and $\Hs_n$ those with exactly $n$.
Since each meson carries one power of $t$, $\dim\Hs_n=h_n$, the coefficient of $t^n$ in ${\rm H}(t)$.
Expanding ${\rm H}(t)=s(t)/(1-t)^{n_p}$ gives
\begin{equation}
    h_n=\sum_{m=0}^{\bar n}s_m\binom{n-m+n_p-1}{n_p-1}\,.
    \label{eq:Vn-count}
\end{equation}
Each term counts the states with $n$ mesons in one copy.
Such a copy starts from a secondary invariant with $m$ mesons,
and we reach $n$ mesons by multiplying it by a polynomial of degree $n-m$ in the $n_p$ primary invariants.
The binomial coefficient is the number of these polynomials.
For large $n$, since $\sum_{m=0}^{\bar n}s_m=n_s$,
\begin{equation}
    \binom{n-m+n_p-1}{n_p-1}\simeq\frac{n^{n_p-1}}{(n_p-1)!}\,,\qquad\text{so}\qquad h_n\simeq n_s\,\frac{n^{n_p-1}}{(n_p-1)!}\,.
\end{equation}
Comparing with \eqref{eq:GK-def}, we find
\begin{equation}
    \GK\Hs=n_p\,,\qquad \Deg\Hs=n_s\,.
    \label{eq:GK-np-ns}
\end{equation}
The GK dimension counts the free mesons, and the Bernstein degree counts the copies.
In the running example, the two copies give $h_n=\binom{n+2}{2}+\binom{n+1}{2}=(n+1)^2\simeq2\,n^2/2!$, so $\GK\Hs=3$ and $\Deg\Hs=2$.
The same pole of ${\rm H}(t)$ at $t=1$ controls high temperatures.
With $t=q^2={\rm e}^{-2\beta}$,
\begin{equation}
    Z(q)\simeq\frac{n_s}{(2\beta)^{n_p}}\,,
    \label{eq:high-T}
\end{equation}
and each free meson gives a factor $1/(2\beta)$, as in equipartition.

\subsection{$n_p$ and $n_s$ from Young diagrams}
\label{sec:GK-direct}

Both numbers can also be computed directly from the ball or the shell, without knowing the primary and secondary invariants.
Since each box of a Young diagram is one meson, the number of mesons is $n=|\ell|$. By \eqref{eq:Z-sum}, $\dim\Hs_{\le n}$ is a sum over the Young diagrams with at most $n$ boxes, and $\dim\Hs_n$ a sum over those with exactly $n$ boxes.
When $f\le N$ this is trivial: the $\bC^j_i$ obey no relation and ${\rm H}=(1-t)^{-f^2}$, so that $\GK\Hs=f^2$ and $\Deg\Hs=1$.

When $f>N$, the Young diagrams have at most $N$ rows, and the remaining
\begin{equation}
    r=f-N
    \label{eq:r-def}
\end{equation}
rows are empty.
For large $n$ the sums are dominated by large Young diagrams, that is, by large quantum numbers,
so the rows $\ell_1,\dots,\ell_N$ can be treated as continuous variables and the sums become integrals: the computation is semiclassical.
In Weyl's formula for the dimension of the $U(f)$ multiplet $\ell$ \cite{Fulton:1991rt}, with $\ell_{N+1}=\cdots=\ell_f=0$,
the factors become $(\ell_i-\ell_j)/(j-i)$ for $i<j\le N$ and $\ell_i/(j-i)$ for $i\le N<j$ when the rows are large (appendix~\ref{app:selberg}).
This gives the measure
\begin{equation*}
    \dd\mu=K_{f,N}\,\dd\ell_1\cdots\dd\ell_N\prod_{1\le i<j\le N}(\ell_i-\ell_j)^2\prod_{i=1}^N\ell_i^{\,2r}
\end{equation*}
on $\ell_1\ge\cdots\ge\ell_N\ge0$, with a constant $K_{f,N}$ given in appendix~\ref{app:selberg}.
Let $B_n$ be the region $\ell_1+\cdots+\ell_N\le n$, a ball, and $S_n$ its boundary $\ell_1+\cdots+\ell_N=n$, a shell.
Their volumes are
\begin{equation}
    {\rm Vol}(B_n)=\int\dd\mu\;\Theta\big(n-\ell_1-\cdots-\ell_N\big)\,,\qquad
    {\rm Vol}(S_n)=\int\dd\mu\;\delta\big(n-\ell_1-\cdots-\ell_N\big)\,.
    \label{eq:GK-integral}
\end{equation}
For large $n$ the number of states in the quantum ball $\Hs_{\le n}$ approaches the volume of $B_n$,
and the number of states in the quantum shell $\Hs_n$ approaches the volume of $S_n$.
Rescaling $\ell_i=n\,x_i$ makes the regions independent of $n$, and each ingredient gives a power of $n$:
the $N$ rows give $n^N$, the squared differences $n^{N(N-1)}$, and the factors $\ell_i^{\,2r}$, which come from the $r$ empty rows, give $n^{2Nr}$.
The delta function of the shell takes away one power.
Altogether
\begin{equation}
    \GK\Hs=n_p=N+N(N-1)+2N\,r=N\,(2f-N)\,.
    \label{eq:GKdim}
\end{equation}
This agrees with the count $f^2-(f-N)^2$ of the introduction, and it is the number $n_p$ of primary invariants.
By \eqref{eq:GK-def}, the Bernstein degree is $n_p!\,{\rm Vol}(B_1)$, or equally $(n_p-1)!\,{\rm Vol}(S_1)$.
Integrals of this type were evaluated in closed form by Selberg, and the result is (appendix~\ref{app:selberg})
\begin{equation}
    \Deg\Hs=\prod_{i=1}^N\frac{(N-i)!\,(2f-N-i)!}{\big((f-i)!\big)^2}\,.
    \label{eq:Deg}
\end{equation}
For $N=1$ this is $\binom{2f-2}{f-1}$, in agreement with \eqref{eq:Z-N1}.
The same number was found in representation theory \cite{Nishiyama:2001bd},
where it was shown to equal the degree of the cone of $f\times f$ matrices of rank at most $N$ (section~\ref{sec:degree}), the number of points in which it meets a generic plane of complementary dimension that misses its tip. The two agree because $\Hs$ is the ring of polynomial functions on the cone, whose Hilbert series has the degree of the cone as its leading coefficient.
It also has a striking combinatorial meaning \cite{Erickson:2024bd}:
it is the number of \emph{plane partitions} that fit in an $N\times r\times r$ box,
that is, of the ways of stacking unit cubes in the corner of such a box so that the heights decrease away from the corner.
A classical formula of MacMahon counts them \cite{Stanley:1999ec2}:
\begin{equation}
    \Deg\Hs={\rm PP}(N,r,r)=\prod_{i=1}^{N}\prod_{j=1}^{r}\prod_{k=1}^{r}\frac{i+j+k-1}{i+j+k-2}\,;
    \label{eq:PP}
\end{equation}
for the running example the box is a single cube, which can be empty or filled, and ${\rm PP}(1,1,1)=2$.
So $n_s={\rm PP}(N,r,r)$, and for large $n$ the ball and the shell of the color singlets each hold $n_s$ times as many states as those of $n_p$ free mesons.
Section~\ref{sec:vol-sheets} derives the same number as a volume of the classical phase space.
For $N=f-1$, $n_s=f$.

For the representations of $U(f,f)$ dual to the other color multiplets, the GK dimension is the same,
and the Bernstein degree is multiplied by the dimension of the color multiplet (appendix~\ref{app:sectors}).

\section{The classical phase space: a cone of matrices of rank at most $N$}
\label{sec:classical}

Section~\ref{sec:GK} found $n_p$ and $n_s$ by counting states.
We now give them a geometric meaning.
In the classical limit the operators $\bC^j_i$ become ordinary complex numbers, as creation operators do in coherent states.
Together they form an $f\times f$ matrix, and the relations \eqref{eq:relation} become equations on this matrix.
The matrices that satisfy them form the space
\begin{equation}
    \cV_N=\big\{\,\bC\in{\rm Mat}_{f\times f}(\CC)\;:\;\text{all }(N+1)\times(N+1)\text{ minors of }\bC\text{ vanish}\,\big\}\,,
    \label{eq:VN-def}
\end{equation}
that is, the space of $f\times f$ matrices of rank at most $N$,
called a \emph{determinantal variety} \cite{Bruns:1988dr}.
The same space is the classical mesonic moduli space of supersymmetric QCD with gauge group $U(N)$, $f$ flavors and no superpotential,
whose Hilbert series has been studied in that context \cite{Gray:2008yu}.
It is a cone: it is invariant under $\bC\to\Lambda \bC$ for any non-zero complex $\Lambda$, and for $f>N$ its tip $\bC=0$ is a singular point.
The quantum states $P(\bC)|0\rangle$ of section~\ref{sec:setup} are the polynomial functions on this cone.
We will see that $\cV_N$ is the whole classical phase space of the color singlets:
the matrix $\bC$ fixes all the other generators (section~\ref{sec:bundle}).
We need three things from this section: the phase space is the cone $\cV_N$, of complex dimension $n_p$ \eqref{eq:reduced-dim};
it carries a symplectic form, whose volume section~\ref{sec:vol-sheets} turns into $n_s$;
and its wave functions are the polynomials in $\bC$ (section~\ref{sec:bundle}).
The symplectic form comes from the language of coadjoint orbits, which we recall first and which returns for the fermions in section~\ref{sec:u2r}.

\subsection{Coadjoint orbits}
\label{sec:coadjoint}

Let $G$ be a Lie group and $\mathfrak g^*$ the dual of its Lie algebra $\mathfrak g$, so that an element $\phi\in\mathfrak g^*$ assigns a number $\langle\phi,X\rangle$ to each $X\in\mathfrak g$.
The group acts on $\mathfrak g^*$ by the coadjoint action, defined so that the pairing is invariant.
For the unitary groups of this paper we identify $\mathfrak g^*$ with $\mathfrak g$ through the trace, $\langle\phi,X\rangle=\tr(\phi X)$, with Hermitian generators as usual in physics;
then the coadjoint action is the adjoint action, conjugation $\phi\mapsto g\phi g^{-1}$.
The coadjoint orbit of $\phi$ is the set of all elements reached in this way \cite{Kirillov:2004orbit}:
\begin{equation}
    {\cal O}_{\phi}=\big\{\,g\,\phi\,g^{-1}\;:\;g\in G\,\big\}\subset\mathfrak g\,.
\end{equation}
For $SO(3)$, $\phi$ is a vector $\vec L$, the group rotates it, and the orbits are the spheres $|\vec L|=j$.

An orbit is a phase space.
A point $\phi$ of the orbit can only be moved by the group, so the tangent directions of the orbit at $\phi$ are the infinitesimal rotations $[X,\phi]$, one for each $X\in\mathfrak g$.
To two such directions we assign the symplectic area
\begin{equation}
    \omega_\phi\big([X,\phi],[Y,\phi]\big)=\tr\big(\phi\,[X,Y]\big)\,,
    \label{eq:KKS}
\end{equation}
the non-degenerate Kirillov--Kostant--Souriau form.
In this phase space the components $\phi_a=\tr(\phi\,T_a)$ along a basis $T_a$ of $\mathfrak g$ have the Poisson brackets of the Lie algebra, $[\phi_a,\phi_b]_{\rm PB}=f_{ab}{}^c\,\phi_c$,
each $\phi_a$ generates the rotation by $T_a$, and the Casimir invariants are constant.
Kirillov's orbit method proposes to associate to the orbit an irreducible representation, its quantization \cite{Kirillov:2004orbit}.
For the sphere $|\vec L|=j$, $\omega$ is the area form divided by $j$,
and the quantization is spin $j$ when $2j$ is a positive integer, with $2j+1$ states, about one per cell of size $2\pi\hbar$ of the symplectic area $4\pi j$.

Orbits can also be cones.
For the non-compact group $SO(1,2)$ the vector $(L_0,L_1,L_2)$ has an indefinite metric, and the orbits are the level sets of $L_0^2-L_1^2-L_2^2$.%
\footnote{For positive values the level set is a two-sheeted hyperboloid; each of its two pieces is one orbit, quantized by a discrete-series representation.
For negative values it is a one-sheeted hyperboloid, quantized by the principal series.}
For the value zero they are the two halves of the light cone with the origin removed.
In general, the orbit of a nilpotent element of $\mathfrak g$, a matrix $\phi$ with $\phi^k=0$ for some $k$, is called a \emph{nilpotent orbit}:
all Casimir invariants vanish on it, and it is a cone, invariant under rescaling.
The light cone is an example: in $\mathfrak{so}(1,2)\simeq\mathfrak{sl}(2,\RR)$ a null vector is a traceless $2\times2$ matrix with $\phi^2=0$.
A cone does not fix its quantization completely: several representations, which differ by shifts of the energy of order $\hbar$, are attached to the same nilpotent orbit.
Nor is the standard method, geometric quantization, enough on a cone.%
\footnote{Geometric quantization lets the wave functions depend on half of the coordinates
and requires every generator to act on them by a first-order differential operator \cite{Kirillov:2004orbit}.
On a cone some generators must act by second-order operators (section~\ref{sec:bundle}),
and refinements such as the half-form quantization of nilpotent orbits are needed \cite{Vogan:2000pc}.}
For the color singlets, the dual pair will specify the quantization.

Our orbit will be nilpotent in the same sense, its points being $2f\times2f$ matrices $\bM$ with $\bM^2=0$ (section~\ref{sec:nilpotent-orbit});
for the running example it is the phase space of a massless particle in four dimensions, whose momenta fill a light cone.
The dual pair resolves both ambiguities.
It fixes the choice of quantization, and instead of geometric quantization we use the path integral of the worldline action $S=-\ii\int\dd\tau\,\tr(\phi\,g^{-1}\dot g)$ of the orbit
\cite{Alekseev:1988vx,Alekseev:1988ce,Basile:2023vyg}:
the color-singlet constraint gives a worldline action of this kind (section~\ref{sec:nilpotent-orbit}), and its path integral, the color singlets of free oscillators, quantizes the cone.

\subsection{The color singlets as a nilpotent orbit}
\label{sec:nilpotent-orbit}

The color-singlet condition is a Gauss law: the color charges vanish.
Imposing it on the classical oscillators and identifying configurations related by color rotations
leaves a single coadjoint orbit of $U(f,f)$, the classical counterpart of the irreducible representation $\Hs$.
This is the classical form of the dual pair correspondence \cite{Weinstein:1983lp},
used in \cite{Basile:2023vyg,Joung:2024akb} for worldline actions of particles.

We now treat the oscillators of section~\ref{sec:setup} as classical variables, keeping their letters:
the annihilation variables $a^i_a$, $b^a_i$ and their complex conjugates $\tilde a^a_i$, $\tilde b^i_a$, with the canonical Poisson brackets.
The phase space is $\CC^{2fN}$, of real dimension $4fN$.
We collect the variables in two $f\times N$ matrices, with the flavor index as row index and the color index as column index,
and stack them into a $2f\times N$ matrix $X$; we also need the matrix $\metric$ of signature $(f,f)$:
\begin{equation}
    (X_+)_{ia}=\tilde a^a_i\,,\qquad (X_-)_{ia}=b^a_i\,,\qquad
    X=\begin{pmatrix}X_+\\[2pt] X_-\end{pmatrix},\qquad
    \metric=\begin{pmatrix}1_f&0\\0&-1_f\end{pmatrix}.
    \label{eq:X-def}
\end{equation}
Color acts on $X$ from the right, $X\to Xg$ with $g\in U(N)$,
while $U(f,f)$ acts from the left, $X\to h\,X$ with $h^\dagger\metric\,h=\metric$.
The bilinears \eqref{eq:color-generators} and \eqref{eq:uff-generators}, read as functions on the phase space,
are the \emph{moment maps} of the two groups, whose Poisson brackets reproduce the two Lie algebras;
such a pair is the classical form of a dual pair \cite{Weinstein:1983lp}:
\begin{equation}
\begin{gathered}
    \bJ=X^\dagger\metric\,X=X_+^\dagger X_+-X_-^\dagger X_-\,,\\
    \bM=X\,X^\dagger\metric
    =\begin{pmatrix}X_+X_+^\dagger&\!-X_+X_-^\dagger\\[2pt] X_-X_+^\dagger&\!-X_-X_-^\dagger\end{pmatrix}
    =\begin{pmatrix}\bA&-\bC\\ \bCb&\bB\end{pmatrix}.
\end{gathered}
    \label{eq:moment-maps}
\end{equation}
Here $\bJ$ is the $N\times N$ matrix of color charges, and $\bM$ the $2f\times2f$ matrix of $U(f,f)$ generators,
whose blocks are those of \eqref{eq:uff-generators} without the constant shifts; in particular the meson is $\bC=X_+X_-^\dagger$, that is, $\bC^j_i=\tilde a^a_i\,\tilde b^j_a$.
Under $U(f,f)$, $\bJ$ is invariant and $\bM\in\mathfrak u(f,f)$ is conjugated, $\bM\to h\,\bM\,h^{-1}$: this is the coadjoint action of section~\ref{sec:coadjoint}.
The two are tied by an identity that follows directly from the definitions,
\begin{equation}
    \bM^2=X\,\bJ\,X^\dagger\metric\,,
    \label{eq:M2}
\end{equation}
which will make $\bM$ nilpotent once $\bJ=0$.

The color-singlet condition is the constraint $\bJ=0$.
It is imposed by a $U(N)$ gauge field $A_\tau$ in a one-dimensional gauge theory,
\begin{equation}
    S=\int \dd\tau\,\Big[-\ii\,\tr\big(X^\dagger\metric\,\dot X\big)
    -\tr\big(A_\tau\,\bJ\big)-\bH\Big]\,,
    \label{eq:worldline-action}
\end{equation}
whose equation of motion for $A_\tau$ is the Gauss law $\bJ=0$.
Here $\bH=\tr\bA-\tr\bB=\tr(\metric\bM)$ is the classical harmonic Hamiltonian \eqref{eq:H-def};
any other function of the generators $\bM$ would do as well, since only the constraint matters for the phase space.
For $f=2$ and $N=1$ this is the worldline action of a massless particle in twistor variables \cite{Joung:2024akb}.
In this form the quantization is immediate:
the path integral over $X$ gives the Fock space of free oscillators, and the integral over $A_\tau$ imposes the Gauss law, that is, the projection onto the color singlets,
so the quantization of the reduced phase space is $\Hs$.
On a thermal circle the same path integral gives the partition function:
the integral over $X$ gives the oscillator determinants, the gauge field reduces to its holonomy, which is the color rotation $g$,
and the remaining integral over $g$ is the color integral \eqref{eq:Z-integral} of section~\ref{sec:color-integral}.

\paragraph{The reduced phase space is an orbit.}
Classically, the color singlets live on the constraint surface divided by the color rotations, $\bJ^{-1}(0)/U(N)$,
the Marsden--Weinstein reduction at zero \cite{Marsden:1974dsb}.
We assume $N\le f$. For $N>f$ the blocks $X_\pm$ have rank at most $f$, so the rank condition on $\bC$ is empty:
the mesons are free, and the reduced phase space is the space of all $f\times f$ matrices $\bC$ (appendix~\ref{sec:chain}).
The real dimension of the reduced phase space is that of the oscillators, minus $N^2$ for the constraints and $N^2$ for the gauge directions:
\begin{equation}
    \dim_{\RR}\big(\bJ^{-1}(0)/U(N)\big)=4fN-2N^2=2\,N\,(2f-N)=2n_p\,.
    \label{eq:reduced-dim}
\end{equation}
Its functions are the color-invariant functions of $X$, which by the first fundamental theorem \cite{Weyl:1939cg} are functions of the generators $\bM$.
On $\bJ=0$ and for $X$ of maximal rank $N$, the identity \eqref{eq:M2} and the form of $\bM$ give
\begin{equation}
    \bM^2=0\,,\qquad \rk \bM=N\,,\qquad \metric \bM\ge0\,,
    \label{eq:orbit-eqs}
\end{equation}
the last because $\metric\bM=(\metric X)(\metric X)^\dagger$.
Conversely, every $\bM$ obeying \eqref{eq:orbit-eqs} comes from an $X$ with $\bJ=0$, unique up to a color rotation,
and any two of them are conjugate under $U(f,f)$, by Witt's theorem.
So the reduced phase space is the single nilpotent orbit
\begin{equation}
    {\cal O}_N=\big\{\,\bM\in\mathfrak u(f,f)\;:\;\bM^2=0\,,\ \rk \bM=N\,,\ \metric \bM\ge0\,\big\}\,.
\end{equation}
Since the brackets of the generators reproduce $\mathfrak u(f,f)$, it carries the symplectic form \eqref{eq:KKS}.
Writing $X=h\,X_0$ with $h\in U(f,f)$, up to a color rotation that the gauge field removes,
the kinetic term of \eqref{eq:worldline-action} becomes $-\ii\,\tr(\bM_0\,h^{-1}\dot h)$ with $\bM_0=X_0X_0^\dagger\metric$,
the orbit action of section~\ref{sec:coadjoint} with $\phi=\bM_0$.
The orbit is $U(f,f)$ divided by the stabilizer of a point, $(U(N)\times U(r,r))\ltimes N_W$:
a color rotation, the Bogoliubov transformations of the $r$ unused flavors, and a nilpotent group $N_W$ of null rotations. The factor $U(r,r)$, acting on $r=f-N$ flavors, will reappear in section~\ref{sec:bf} in its compact form $U(2r)$, as the symmetry of fermions with $r$ flavors.

Nothing in ${\cal O}_N$ is chosen by hand.
The number of colors fixes its rank, and the positivity, inherited from the oscillator vacuum,
selects among the nilpotent orbits of that rank the \emph{holomorphic} one:
the mesons $\bC$ are holomorphic coordinates on it (section~\ref{sec:bundle}), and it is quantized by a lowest weight representation
(a highest weight representation in the mathematical convention).
Reversing the inequality, $\metric\bM\le0$, gives the orbit of the matrices $-\bM$.
It is the phase space one would obtain by flipping the Fock vacuum, exchanging the creation and annihilation variables,
and on it the $\bCb$'s rather than the $\bC$'s are the holomorphic coordinates.
Where $X$ has rank $k<N$, $\bM$ lies on a smaller orbit ${\cal O}_k$ in the closure of ${\cal O}_N$, as the tip lies in the closure of a cone.
There the color rotations do not act freely, and the reduced phase space, the whole closure $\overline{{\cal O}_N}$, is singular.
The closure is cut out by $\bM^2=0$, $\rk\bM\le N$ and $\metric\bM\ge0$.
In particular, since $\bM$ is built from a $2f\times N$ matrix, its block $\bC$ has rank at most $N$, and all its $(N+1)\times(N+1)$ minors vanish:
these are the classical relations \eqref{eq:relation}.
The orbits obtained by changing the number of colors or the color charge are described in appendix~\ref{sec:chain}.

For $f=2$ and $N=1$, $X_+$ is a single column $\tilde a_i$ and $X_-$ a single column $b_i$,
so $\bC^j_i=\tilde a_i\,\tilde b^j$ is a column times a row and $\det\bC=0$.
Written as $\bC=\bp_0\,1+\vec\bp\cdot\vec\sigma$, this is the statement that a complex null momentum factorizes into two spinors:
the relation \eqref{eq:relation} is the mass-shell condition of the massless particle.
Since $\tilde a_i$ and $\tilde b^j$ are arbitrary complex vectors, $\bC$ covers the whole complex cone, and both roots $\bp_0=\pm\sqrt{\vec\bp^{\,2}}$ lie on ${\cal O}_1$:
the sign of $\metric\bM$ selects a vacuum, not a sheet of the cone.

\subsection{The orbit as a bundle over Grassmannians}
\label{sec:bundle}
To see that the mesons $\bC$ alone are coordinates on ${\cal O}_N$, as claimed at the start of section~\ref{sec:classical}, we solve the constraint.
It says that the two color Gram matrices coincide, $X_+^\dagger X_+=X_-^\dagger X_-\equiv\bG$.
This $N\times N$ matrix is Hermitian, and it is positive definite when $X$ has rank $N$,
since on $\bJ=0$ a vector annihilated by $X_+$ is also annihilated by $X_-$.
So each block is an orthonormal $N$-frame in $\CC^f$ times $\bG^{1/2}$:
\begin{equation}
    X_+=E_+\,\bG^{1/2}\,,\qquad X_-=E_-\,\bG^{1/2}\,,\qquad E_+^\dagger E_+=E_-^\dagger E_-=1_N\,.
    \label{eq:polar}
\end{equation}
A color rotation $g$ acts by $E_\pm\to E_\pm\,g$ and $\bG\to g^\dagger\bG\,g$.
An orthonormal frame up to a rotation $E\to E\,g$ is just the $N$-plane it spans in $\CC^f$, a point of the Grassmannian
\begin{equation}
    Gr(N,f)=\{E:E^\dagger E=1_N\}/U(N)=U(f)/\big(U(N)\times U(f-N)\big)\,,
\end{equation}
of complex dimension $N(f-N)$; the plane is described by the projector $EE^\dagger$ onto it.
In terms of these, the meson is
\begin{equation}
    \bC=E_+\,\bG\,E_-^\dagger\,.
    \label{eq:meson-polar}
\end{equation}
It is invariant only under the common color rotation, whereas the two planes are invariant under separate rotations of the two frames.
Beyond the planes, $\bC$ therefore carries the relative rotation of the frames, a unitary $N\times N$ matrix,
which together with the positive Hermitian matrix $\bG$ fills out $GL(N,\CC)$ by the polar decomposition.
So ${\cal O}_N$ is a bundle over pairs of planes with fiber $GL(N,\CC)$ and projection
\begin{equation}
    \pi:\ \bC\;\longmapsto\;\big(E_+E_+^\dagger,\ E_-E_-^\dagger\big)\in Gr(N,f)\times Gr(N,f)\,,
    \label{eq:bundle-proj}
\end{equation}
which sends $\bC$ to the projectors onto its image, the span of $E_+$, and onto the orthogonal complement of its kernel, the span of $E_-$.
Its real dimension is $4N(f-N)+2N^2=2n_p$.

The meson also determines the other generators: $\bCb=\bC^\dagger$, and since $\bA=E_+\bG E_+^\dagger$ and $\bB=-E_-\bG E_-^\dagger$,
$\bA=(\bC\bC^\dagger)^{1/2}$ and $\bB=-(\bC^\dagger\bC)^{1/2}$.
So ${\cal O}_N$ is the space of matrices $\bC$ of rank $N$, and its closure is the determinantal variety $\cV_N$ of \eqref{eq:VN-def},
defined by the minors of $\bC$ alone; $\bM^2=0$ and $\metric\bM\ge0$ then hold automatically.
Thus $\cV_N$ is the reduced phase space in holomorphic coordinates, with $\dim_{\CC}\cV_N=n_p$.

Quantization requires a polarization, a choice of half of the coordinates for the wave functions to depend on.
For a single oscillator the wave functions are holomorphic in $z=(x+\ii p)/\sqrt2$, and the polynomials $z^n$ are the Fock states; this is the Bargmann model \cite{Bargmann:1961hsa}.
Here we likewise take holomorphic coordinates on $\cV_N$, and the bundle provides them.
In the standard chart of each Grassmannian,
\begin{equation}
    \bC=\begin{pmatrix}1_N\\ Y_+\end{pmatrix}K\begin{pmatrix}1_N& Y_-\end{pmatrix}
    =\begin{pmatrix}K&KY_-\\ Y_+K&Y_+KY_-\end{pmatrix},
    \label{eq:chart}
\end{equation}
with $Y_+$ and $Y_-^{\,T}$ complex $r\times N$ matrices describing the two planes and $K$ an $N\times N$ matrix.
Here $K$ is the fiber coordinate in the frames $(1_N;Y_\pm)$ of the two planes, so it is invertible; such frames exist where the upper-left block of $\bC$ is invertible.
The chart covers this part of ${\cal O}_N$, and its $n_p=N^2+2Nr$ entries are holomorphic coordinates there.
Elsewhere on ${\cal O}_N$ we may choose any $N$ rows $I=\{i_1,\dots,i_N\}$ for the first plane and, independently, any $N$ columns $J=\{j_1,\dots,j_N\}$ for the second.
We write $\bC^J_I$ for the $N\times N$ block of the entries $\bC^j_i$ with $i\in I$ and $j\in J$; its determinant is an $N\times N$ minor.
In this chart $K=\bC^J_I$,
and these $\binom fN^2$ charts cover ${\cal O}_N$, leaving out only the lower orbits, where every $N\times N$ minor of $\bC$ vanishes, as the running example shows.

In the running example, $(f,N)=(2,1)$, the chart \eqref{eq:chart} reads
\begin{equation}
    \bC=\begin{pmatrix}1\\ y_+\end{pmatrix}k\begin{pmatrix}1& y_-\end{pmatrix},
    \label{eq:chart-21}
\end{equation}
with three complex coordinates $(k,y_+,y_-)$.
Writing $\bC=\bp_0\,1+\vec\bp\cdot\vec\sigma$, the condition $\det\bC=0$ is the complex light cone of the introduction,
with $k=\bp_0+\bp_3$ and $y_\pm=(\bp_1\pm\ii \bp_2)/(\bp_0+\bp_3)$.
Here $k=\bp_+$ is the light-cone momentum, and $y_+$ and $y_-$ fix the directions of the column and the row of $\bC$.
The chart fails where $\bp_+=0$ but $\bC\neq0$, for example when the column is along $(0,1)$ and $y_+$ is infinite;
this is a failure of the coordinates, not of the cone.
The lower-right entry gives a second chart,
\begin{equation}
    \bC=\begin{pmatrix}y'_+\\ 1\end{pmatrix}k'\begin{pmatrix}y'_-& 1\end{pmatrix},\qquad
    k'=\bp_0-\bp_3\,,\quad y'_\pm=\frac{\bp_1\mp\ii\bp_2}{\bp_0-\bp_3}\,,
    \label{eq:chart-21b}
\end{equation}
with $y'_\pm=1/y_\pm$ on the overlap.
Since $N=1$, the block $\bC^J_I$ is a single entry: \eqref{eq:chart-21} has $K=\bC^1_1=k$, and \eqref{eq:chart-21b} has $K=\bC^2_2=k'$.
The column and the row point independently, so all four entries are needed;
$\bC=\big(\begin{smallmatrix}0&1\\0&0\end{smallmatrix}\big)$, for instance, lies only in the chart with $K=\bC^2_1$.
Together the four charts cover the cone except its tip $\bC=0$.

The wave functions are holomorphic functions on $\cV_N$, and those of finite energy are the polynomials in $\bC$, the states $P(\bC)|0\rangle$.
One might worry that the singular points, where $\bC$ has rank below $N$, require extra states.
They do not.
The minors generate all polynomials that vanish on $\cV_N$, and $\cV_N$ is normal, which means that a function holomorphic away from the singular points extends over them.
So the wave functions on the smooth orbit ${\cal O}_N$ are exactly the polynomials in $\bC$ modulo the minors, that is, $\Hs$ \cite{Bruns:1988dr}; in the running example the only singular point is the tip of the light cone.
On these functions $\bC$ acts by multiplication, $\bA$ and $\bB$ by first-order operators, and $\bCb$ by a second-order one, as the special conformal generators do in momentum space.
This is where the simplest geometric quantization falls short (section~\ref{sec:coadjoint}), and the dual pair supplies the missing operator.

\subsection{The real slice: momentum space}
\label{sec:real-slice}
The color singlets also have an analog of the Schr\"odinger model of an oscillator, in which the wave functions depend on half of the real coordinates,
here the momenta, rather than holomorphically on all of them.
Setting $E_+=E_-\equiv E$, that is, taking the two sets of oscillators to have the same frame,
makes $\bC=E\bG E^\dagger$ a positive semi-definite Hermitian matrix of rank $N$.
These matrices form a space $\Omega_N$ of real dimension $2N(f-N)+N^2=n_p$, half that of the orbit, which plays the role of momentum space.
The plane of $E$ is the direction of the momentum, and the positive matrix $\bG$ sets its size; its trace is half the energy.
The other half of the orbit, the second plane and the relative rotation of the frames, carries the remaining $n_p$ real dimensions
and plays the role of the positions conjugate to the momenta.
A known result realizes $\Hs$ on square-integrable functions on $\Omega_N$,
with the measure $\propto(\det \bG)^{f-N}\dd \bG\,\dd\Omega_{Gr}$ \cite{Rossi:1976ac}; this is the Schr\"odinger model of $\Hs$.

On the real slice the $\bp_\mu$ are real, with $\bp_0=|\vec\bp|>0$:
$\Omega_1$ is the forward light cone, and its measure is $\dd^3\bp/|\vec\bp|$.
The two planes of section~\ref{sec:bundle} coincide, $y_+=\bar y_-$, and with $\vec n=\vec\bp/|\vec\bp|$ the coordinates of the charts \eqref{eq:chart-21} and \eqref{eq:chart-21b},
$y_+=(n_1+\ii n_2)/(1+n_3)$ and $y'_+=(n_1-\ii n_2)/(1-n_3)$, are the stereographic projections of the direction of motion from the south and the north pole:
the first chart misses only a particle moving along $-\hat z$, the second only one moving along $+\hat z$.
The other half of the orbit carries the three real numbers conjugate to $\vec\bp$, the position $\vec x$ of the particle \cite{Joung:2024akb}.
So the reduced phase space is that of a massless particle in four dimensions, $(\vec x,\vec\bp)$,
and its quantization is the free massless scalar of \eqref{eq:Z-running}.
Of the two roots $\bp_0=\pm\sqrt{\vec\bp^{\,2}}$, which both lie on the complex cone (section~\ref{sec:nilpotent-orbit}), only $\bp_0=|\vec\bp|$ survives on the real slice, where $\bC=E\bG E^\dagger$ is positive;
section~\ref{sec:degree} relates these two sheets to the two secondary invariants.

\section{Primary and secondary invariants: global directions and sheets}
\label{sec:counting}

The Hironaka decomposition says that the color singlets are $n_s$ copies, each a Fock space of $n_p$ free mesons.
Sections~\ref{sec:GK} and~\ref{sec:classical} have shown where the number $n_p$ comes from:
the classical phase space $\cV_N$ has complex dimension $n_p$.
It is then tempting to choose $n_p$ coordinates on it and quantize them as $n_p$ free mesons.
This works locally but not globally, and seeing why is the best way to understand the primary and secondary invariants (section~\ref{sec:why-not-coordinates}).
The primary invariants are directions that are global on the cone but cover it finitely many times (section~\ref{sec:primaries}).
The secondary invariants are found by restricting the mesons to the directions the primary ones leave out (section~\ref{sec:degree}).
They are as many as the sheets of this covering, and their number $n_s$ is a volume (section~\ref{sec:krull}).

\subsection{Why coordinates are not enough}
\label{sec:why-not-coordinates}

Take the running example, $(f,N)=(2,1)$, with $\bC=\bp_0\,1+\vec\bp\cdot\vec\sigma$ and the single relation $\det \bC=0$.
Section~\ref{sec:classical} provides good coordinates on the light cone $\cV_1$, those of the chart \eqref{eq:chart-21},
$k=\bp_+$ and $y_\pm=(\bp_1\pm\ii \bp_2)/\bp_+$.
As they stand they cannot serve as free mesons: $y_\pm$ are ratios, not polynomials in the mesons, and do not act on the vacuum.
The natural replacement is the three entries of $\bC$ from which the chart is built, the light-cone components
\begin{equation}
    \bp_+=\bp_0+\bp_3=\bC^1_1\,,\qquad \bp_1-\ii \bp_2=\bC^2_1\,,\qquad \bp_1+\ii \bp_2=\bC^1_2\,.
\end{equation}
They are three numbers for a three-dimensional cone, and the remaining entry $\bp_-=\bp_0-\bp_3=\bC^2_2$ is fixed by the relation,
\begin{equation}
    \bp_+\,\bp_-=\bp_1^2+\bp_2^2\,.
    \label{eq:lc-relation}
\end{equation}
If these three were free mesons, the color singlets would be the polynomials in $\bp_+$ and $\bp_1\pm\ii \bp_2$ acting on the vacuum,
with ${\rm H}=1/(1-t)^3$. The actual answer is $(1+t)/(1-t)^3$.

The missing states are easy to find. The state $\bp_-|0\rangle$ is a perfectly good color singlet, one of the four mesons,
but it is not a polynomial in the three coordinates.
The relation \eqref{eq:lc-relation} would give $\bp_-=(\bp_1^2+\bp_2^2)/\bp_+$, and \emph{one cannot divide by a creation operator}.
What the relation does allow is to trade any product $\bp_+\bp_-$ for $\bp_1^2+\bp_2^2$, so every color singlet is uniquely a sum of two kinds of terms.
The terms without $\bp_-$ are the polynomials in the three coordinates, counted by $1/(1-t)^3$.
The terms with $\bp_-^n$, $n\ge1$, cannot contain $\bp_+$, so they are $\bp_-^n|0\rangle$ times polynomials in $\bp_1\pm\ii\bp_2$ alone,
a Fock space of only two free mesons for each $n$, counted by $\sum_{n\ge1}t^n/(1-t)^2=t/(1-t)^3$.
Together they give the right count, $(1+t)/(1-t)^3$, but with the light-cone coordinates as free mesons it takes infinitely many copies,
all but one of fewer free mesons, rather than two copies of three.
Geometrically, the three coordinates fail where $\bp_+=0$: there $\bp_-$ varies freely along whole lines, and the extra copies describe functions along them.
This is reminiscent of the zero-mode problem of light-cone quantization, where the modes with $\bp_+=0$ have to be added separately.

Now use the same relation as in the introduction, as an equation for the energy,
\begin{equation}
    \bp_0^2=\vec\bp^{\,2}\,.
    \label{eq:energy-relation}
\end{equation}
Here nothing has to be divided: any power of $\bp_0$ higher than the first can be lowered by \eqref{eq:energy-relation},
and every color singlet is uniquely of the form \eqref{eq:towers-ex}, $F_1(\vec\bp)+\bp_0F_2(\vec\bp)$.
The count is again $1/(1-t)^3+t/(1-t)^3$, but now both terms are Fock spaces of the same three free mesons:
two copies, as the Hironaka decomposition requires.
The price is that $\vec\bp$ are not coordinates on the cone: fixing $\vec\bp$ leaves the two points $\bp_0=\pm\sqrt{\vec\bp^{\,2}}$.
But nothing is lost, and nothing is singular.

The comparison contains the whole idea.
In \eqref{eq:energy-relation} the highest power of the eliminated variable $\bp_0$ has coefficient one, so it can be lowered without dividing;
in \eqref{eq:lc-relation} the coefficient of $\bp_-$ is $\bp_+$, and lowering $\bp_-$ would require dividing by $\bp_+$, which fails where $\bp_+=0$.
In general, we look for $n_p$ combinations $\px_1,\dots,\px_{n_p}$ of the mesons such that each of the $f^2-n_p$ remaining mesons $\py_\alpha$ obeys an equation whose highest power has coefficient one,
\begin{equation}
    \py_\alpha^{m_\alpha}+a_{\alpha,1}(\px)\,\py_\alpha^{m_\alpha-1}+\dots+a_{\alpha,m_\alpha}(\px)=0\,,
    \label{eq:monic}
\end{equation}
with polynomial coefficients $a_{\alpha,k}(\px)$, one equation for each $\py_\alpha$ separately.
Then powers of the other mesons can always be lowered, and only finitely many copies are needed.
The $\px$'s act as free mesons, and by the Cohen--Macaulay property of section~\ref{sec:hilbert} the copies are independent.
Combinations $\px$ with this property are called primary invariants \cite{Sturmfels:2008ait}; they are automatically algebraically independent.
The secondary invariants are a basis of what remains after all the lowering;
since the $\py$'s obey further relations among themselves, there are fewer of them than products of powers $\py_\alpha^{k_\alpha}$ with $k_\alpha<m_\alpha$.
Coordinates on the phase space are one-to-one but cannot be global.
Primary invariants are global and nowhere singular, at the price of being finitely many-to-one.

\subsection{Primary invariants: a test on the cone}
\label{sec:primaries}

Whether $n_p$ given combinations of the mesons satisfy \eqref{eq:monic} can be decided by a single look at the phase space.
Take them linear, $\px_i(\bC)=\sum_{j,k}c_{i,j}^{\;k}\,\bC^j_k$ with constant coefficients, as $\vec\bp$ are in the running example. Then
\begin{equation}
    \px_1,\dots,\px_{n_p}\ \text{are primary invariants}
    \ \Longleftrightarrow\ 
    \text{on }\cV_N,\ \px_1=\dots=\px_{n_p}=0\ \text{only at }\bC=0\,.
    \label{eq:sop-test}
\end{equation}
The right-hand side says that the $\px$'s vanish together only at the tip; such a set of functions is called a \emph{system of parameters}.
Since the cone is invariant under rescaling, this means that $\bC$ cannot grow while the $\px$'s stay fixed: wherever $\bC$ is large, some $\px_i$ is large too.
The two sides are then equivalent.
If \eqref{eq:monic} holds, setting $\px=0$ makes every coefficient $a_{\alpha,k}(\px)$ vanish, since they are homogeneous of positive degree, so $\py_\alpha^{m_\alpha}=0$ and $\bC=0$.
Conversely, if the $\px$'s vanish only at the tip, fixing them confines $\bC$ to a bounded region of the cone.
A bounded algebraic set has only finitely many points, so each $\py_\alpha$ takes finitely many values, and these are the roots of an equation of the form \eqref{eq:monic} \cite{Sturmfels:2008ait}.

In terms of the linear subspace $L$ of $f\times f$ matrices on which all $\px_i$ vanish,
of dimension $f^2-n_p=r^2$, the test reads
\begin{equation}
    L\cap\cV_N=\{0\}\,:
    \label{eq:sop}
\end{equation}
$L$ contains no non-zero matrix of rank at most $N$.
In the running example $L$ is the line of multiples of the identity, $\bp_0\,1_2$, and $\det(\bp_0\,1_2)=\bp_0^2$ vanishes only at $\bp_0=0$;
for the light-cone coordinates $L$ would be the line of $\bp_-$, which lies on the cone.
(For $f\le N$ there is no relation, $L=\{0\}$, and $n_s=1$.)

Why do the light-cone coordinates fail?
They are single entries of $\bC$, $\bp_+=\bC^1_1$ and $\bp_1\pm\ii\bp_2=\bC^1_2,\bC^2_1$,
so $L$ is spanned by the remaining entry, $\bC^2_2=\bp_-$, and a matrix with a single non-zero entry has rank one, the lowest possible rank, so it lies on the cone for every $N$.
The same happens for any choice of $n_p$ entries of $\bC$: $L$ is spanned by the remaining entries and contains matrices of rank one.
The primary invariants must therefore combine several entries, so that $L$ is tilted away from the coordinate directions.
It is simplest to choose $L$ first: the primary invariants are then the linear forms that vanish on it.
In the running example, take $L$ to be the line of the identity,
\begin{equation}
    L=\{\bp_0\,1_2\}=\big\{\bC:\ \bC^1_1-\bC^2_2=\bC^1_2=\bC^2_1=0\big\}\,,
    \label{eq:L-running}
\end{equation}
whose non-zero elements have rank two.
The linear forms that vanish on it can be read off from \eqref{eq:L-running}: they are the primary invariants $\px_1=\bC^1_1-\bC^2_2=2\bp_3$, $\px_2=\bC^1_2=\bp_1+\ii\bp_2$ and $\px_3=\bC^2_1=\bp_1-\ii\bp_2$, that is, $\vec\bp$.

How should $L$ be chosen for general $f$ and $N$?
We need $L$, of dimension $r^2$, to meet the cone, of dimension $f^2-r^2$, only at the origin.
The two dimensions add up to that of the whole space, so this is the usual situation, as for two lines through the origin of a plane:
most ways of combining the entries work, and only special ones, like the light-cone coordinates, fail.\footnote{That linear primary invariants always exist is a classical result of commutative algebra, Noether normalization \cite{Bruns:1993cm}; it is the choice behind the denominator $(1-t)^{n_p}$ of the Hilbert series.}
Among these infinitely many choices, it helps to have one explicit choice that works for all $f$ and $N$; it generalizes the identity of the running example.
Let $W$ be an $f\times f$ matrix whose only non-zero entries form an arbitrary $r\times r$ block $w$ in the upper-left corner,
and let $S$ be the lower shift matrix, with ones just below the diagonal, $S_{i+1,i}=1$, so that $S^kW(S^T)^k$ moves this block $k$ steps down the diagonal.
Add the $N+1$ shifted blocks with weights $\binom Nk$; where they overlap, their entries add, and since $f=r+N$ the last block ends in the lower-right corner:
\begin{equation}
    L=\Big\{\,\sum_{k=0}^{N}\binom Nk\,S^k\,W\,(S^T)^k\;:\;W=\begin{pmatrix}w&0\\0&0\end{pmatrix},\ w\in{\rm Mat}_{r\times r}\Big\}\,.
    \label{eq:binomial-L}
\end{equation}
Since $w$ is an arbitrary $r\times r$ matrix, $L$ has dimension $r^2$.
In the examples:
\begin{itemize}
\item \emph{The running example.} The weights $1,1$ give the line $w\,1_2$ of the identity, \eqref{eq:L-running}, and the primary invariants $\px_1,\px_2,\px_3$, that is, $\vec\bp$.
\item \emph{$(f,N)=(3,1)$.} The two shifted $2\times2$ blocks overlap in the middle entry, and
\begin{equation}
    L=\left\{\begin{pmatrix}w_{11}&w_{12}&0\\ w_{21}&w_{11}+w_{22}&w_{12}\\ 0&w_{21}&w_{22}\end{pmatrix}\right\}.
    \label{eq:L-31}
\end{equation}
The linear forms that vanish on it are the primary invariants
\begin{equation}
    \px_1=\bC^3_1\,,\quad \px_2=\bC^3_2-\bC^2_1\,,\quad \px_3=\bC^1_1-\bC^2_2+\bC^3_3\,,\quad \px_4=\bC^1_2-\bC^2_3\,,\quad \px_5=\bC^1_3\,,
\end{equation}
alternating sums of the mesons along the diagonals.
\item \emph{$(f,N)=(3,2)$.} Now $r=1$, so $w$ is a single number, and the weights $1,2,1$ give the line
\begin{equation}
    L=\big\{\,w\,{\rm diag}(1,2,1)\,\big\}\,,
    \label{eq:L-32}
\end{equation}
whose non-zero elements have rank three.
The linear forms that vanish on it are the six off-diagonal mesons $\bC^j_i$, $i\neq j$, which we call $\px_1,\dots,\px_6$, and two combinations of the diagonal ones,
$\px_7=\bC^1_1-\bC^3_3$ and $\px_8=\bC^1_1-\bC^2_2+\bC^3_3$: eight primary invariants, as $n_p=N(2f-N)=8$.
\end{itemize}

Why does this $L$ work?
Look first at the simplest case, where $w$ has a single non-zero entry.
Its $N+1$ shifted blocks then sit on a diagonal, each in its own row and its own column, so the matrix has rank $N+1$, even though $w$ itself has rank one.
For a general $w$ the shifted blocks overlap, as in the middle entry of \eqref{eq:L-31}, and their entries could cancel and lower the rank.
The weights cannot be arbitrary: with equal weights the cancellation does occur once $N\ge2$ and $r\ge2$.
The binomial weights are a convenient choice for which one can show that it never happens (appendix~\ref{app:sop}):
every non-zero matrix of $L$ has rank at least $N+1$, so $L$ meets the cone only at the origin.
Nothing else is special about this $L$; any $L$ that passes the test \eqref{eq:sop} gives equally good primary invariants.
For $N=1$ the primary invariants are always alternating sums of the mesons along the diagonals, as in \eqref{eq:L-31}; for $f=2$ they are $\vec\bp$.

\paragraph{The test as a Cauchy problem.}
Replace each $\bC^j_i$ by a derivative $\partial/\partial\xi_j{}^i$ acting on functions of $f^2$ variables $\xi$.
The relations \eqref{eq:relation} become a system of linear differential equations:
all $(N+1)\times(N+1)$ minors of the matrix of derivatives annihilate the field.
The polynomials in $\bC$ modulo the relations are dual to the polynomial solutions,
through the pairing $\langle P,\phi\rangle=P(\partial)\phi|_{\xi=0}$ (Fischer duality \cite{Fischer:1917dp}).
In the running example $\det\bC=0$ becomes the wave equation $\Box\phi=0$, in the spacetime of the massless particle of section~\ref{sec:real-slice},
and $\cV_N$, the characteristic cone of the system, generalizes the light cone.
Choosing primary invariants is choosing which directions are spatial, the $\px$'s, while the $r^2$ directions of $L$ play the role of time.
The test \eqref{eq:sop} then says that no time direction is characteristic,
the condition for a Cauchy problem with a unique polynomial solution for given data.
For the wave equation, $\vec\bp$ leave the time direction $\bp_0$, which is not null, and a solution is fixed by two data, $\phi$ and $\dot\phi$, matching $s(t)=1+t$.
The light-cone coordinates leave instead the null direction $\bp_-$,
an initial value problem on a null surface that needs only one datum and loses the zero modes (section~\ref{sec:why-not-coordinates}).
In general, $s_n$ counts the data with $n$ time derivatives, and the secondary invariants are the Cauchy data:
$n_s$ functions of the $n_p$ spatial variables determine a solution.

\subsection{Secondary invariants: the sheets}
\label{sec:degree}

The primary invariants also tell us how to find the secondary invariants.
Every color singlet is $\sum_k\sth_k\,F_k(\px)$.
Setting all the $\px$'s to zero keeps only the constant terms of the $F_k$, so what survives is spanned by the secondary invariants.
On the other hand, setting the $\px$'s to zero restricts the mesons to $L$, where they become polynomials in the $r^2$ coordinates of $L$, subject to the relations restricted to $L$.
So the secondary invariants are a basis of the polynomials on $L$ modulo the relations restricted to $L$.
Since the relations are the $(N+1)\times(N+1)$ minors, every polynomial on $L$ of degree at most $N$ survives; the minors begin to remove polynomials from degree $N+1$ on.
Since $L$ has $r^2$ coordinates, $s(t)=(1-t)^{-r^2}+O(t^{N+1})$.

The examples show how this works.
\begin{itemize}
\item \emph{The running example.} $L$ is the line $w\,1_2$ of \eqref{eq:L-running}, with $w=\bp_0$, and the relation restricted to it is $\det(w\,1_2)=w^2=0$.
What survives is $1$ and $w$, and the secondary invariants are $1$ and $\bp_0$, as found in section~\ref{sec:why-not-coordinates}.
\item \emph{$(f,N)=(3,1)$.} $L$ is \eqref{eq:L-31}, with coordinates $w_{11},w_{12},w_{21},w_{22}$, on which the mesons become
\begin{equation}
\begin{gathered}
    \bC^1_1=w_{11}\,,\qquad \bC^2_1=\bC^3_2=w_{12}\,,\qquad \bC^1_2=\bC^2_3=w_{21}\,,\\
    \bC^3_3=w_{22}\,,\qquad \bC^2_2=w_{11}+w_{22}\,,\qquad \bC^3_1=\bC^1_3=0\,.
\end{gathered}
\end{equation}
With one color the relations are the nine $2\times2$ minors, and on $L$ they read
\begin{equation}
\begin{gathered}
    w_{11}w_{12}\,,\quad w_{12}^2\,,\quad w_{11}w_{21}\,,\quad w_{11}w_{22}\,,\quad w_{12}w_{22}\,,\quad w_{21}^2\,,\quad w_{21}w_{22}\,,\\
    w_{11}(w_{11}+w_{22})-w_{12}w_{21}\,,\qquad (w_{11}+w_{22})w_{22}-w_{12}w_{21}\,.
\end{gathered}
\label{eq:minors-31}
\end{equation}
Since they are quadratic, $1$ and the four $w_{ij}$ survive.
Of the ten quadratic monomials, seven vanish at once, and with $w_{11}w_{22}=0$ the last two relations give $w_{11}^2=w_{12}w_{21}=w_{22}^2$, so a single quadratic survives.
All cubic monomials vanish; for instance $w_{22}^3=w_{22}\,w_{12}w_{21}=w_{12}\,(w_{21}w_{22})=0$.
The secondary invariants are therefore
\begin{equation}
    1\,,\qquad \bC^1_1\,,\ \bC^2_1\,,\ \bC^1_2\,,\ \bC^3_3\,,\qquad (\bC^3_3)^2\,,
    \label{eq:sec-31}
\end{equation}
which reduce on $L$ to $1$, the four $w_{ij}$ and $w_{22}^2$, with $s(t)=1+4t+t^2$ and $n_s=6$.
The one of top degree could equally be $(\bC^1_1)^2$ or $\bC^2_1\bC^1_2$, which reduce to the same element.
\item \emph{$(f,N)=(3,2)$.} $L$ is the line \eqref{eq:L-32}, on which $\bC^1_1=\bC^3_3=w$, $\bC^2_2=2w$, and all other mesons vanish.
With two colors the only relation is $\det\bC$, which on $L$ is $2w^3$.
So $1$, $w$ and $w^2$ survive, and the secondary invariants are $1$, $\bC^1_1$ and $(\bC^1_1)^2$, with $s(t)=1+t+t^2$ and $n_s=3$.
\item \emph{Any $r=1$.} $L$ is the line of $w\,{\rm diag}\big(\binom N0,\dots,\binom NN\big)$, the relation $\det\bC$ restricted to it is proportional to $w^f$, and the secondary invariants are $1,\bC^1_1,\dots,(\bC^1_1)^N$.
\item \emph{$(f,N)=(4,2)$.} All monomials of degree at most two in the four $w_{ij}$ survive, four of degree three and one of degree four, so $s(t)=1+4t+10t^2+4t^3+t^4$.
\end{itemize}
In general the top degree is $Nr$, with a single secondary invariant there (section~\ref{sec:bf}); which monomials survive in between depends on the choice of $L$, but their number in each degree is fixed by $s(t)$.

\paragraph{Sheets.}
Each remaining meson $\py_\alpha$ obeys its own equation \eqref{eq:monic},
so it is a multivalued function of the $\px$'s with $m_\alpha$ branches, as $\bp_0=\pm\sqrt{\vec\bp^{\,2}}$ is in the running example.
Over a given value of the $\px$'s the mesons take finitely many values, one set for each point of the fiber of the projection $\cV_N\to\CC^{n_p}$,
and as the $\px$'s vary these points sweep out the \emph{sheets} of $\cV_N$.
A sheet is a joint choice of branches for all the $\py_\alpha$.
Two sheets meet on the zero locus of a discriminant, and going around it exchanges them, as going around $z=0$ exchanges the two values of $\sqrt z$.
Since $\cV_N$ is irreducible, these exchanges connect all the sheets:
$\cV_N$ is a single space that covers $\CC^{n_p}$ several times, the Riemann surface of the functions $\py_\alpha(\px)$ in $n_p$ complex dimensions.
Over the origin of $\CC^{n_p}$ the fiber is $L\cap\cV_N=\{0\}$: all sheets meet there, as in the running example the two roots $\bp_0=\pm\sqrt{\vec\bp^{\,2}}$ merge at $\vec\bp=0$, where $\bp_0^2=\vec\bp^{\,2}$ becomes $\bp_0^2=0$, with the double root $\bp_0=0$,
and the secondary invariants found above are what remembers this collision.

Table~\ref{tab:examples} collects the examples.
In each of them, fixing the $\px$'s turns the relations into equations for the remaining mesons, and the sheets are their solutions.
For $(f,N)=(3,1)$ each of the four remaining mesons takes six values, but a solution fixes all four at once: the sheets are six joint choices, not $6^4$ independent ones.
For $r=1$ the matrix is fixed up to the line $L$, $\bC=\bC_0+w\,{\rm diag}\big(\binom N0,\dots,\binom NN\big)$, and $\det\bC=0$ is an equation of degree $f$ for $w$:
its $f$ roots are the sheets; two of them meet where two roots coincide, and all of them at the origin.
\begin{table}[t]
\centering\small
\renewcommand{\arraystretch}{1.25}
\setlength{\tabcolsep}{5pt}
\begin{tabular}{cccccc}
\hline
$(f,N)$ & $n_p$ & relations on $L$ & secondary invariants & sheets: roots of & $n_s$\\
\hline
$(2,1)$ & $3$ & $w^2$ & $1,\ \bp_0$ & $\bp_0^2=\vec\bp^{\,2}$ & $2$\\
$(3,1)$ & $5$ & nine quadrics \eqref{eq:minors-31} & \eqref{eq:sec-31} & nine quadrics & $6$\\
$(3,2)$ & $8$ & $w^3$ & $1,\ \bC^1_1,\ (\bC^1_1)^2$ & a cubic in $w$ & $3$\\
$(N+1,N)$ & $f^2-1$ & $w^f$ & $1,\ \bC^1_1,\dots,(\bC^1_1)^N$ & degree $f$ in $w$ & $f$\\
$(4,2)$ & $12$ & sixteen cubics & $1,4,10,4,1$ in degrees $0,\dots,4$ & sixteen cubics & $20$\\
\hline
\end{tabular}
\caption{The examples of this section: the relations restricted to the space $L$ where the primary invariants vanish, the secondary invariants that survive them,
and the equations whose solutions, at fixed primary invariants, are the sheets. In every row the number of secondary invariants equals the number of sheets, $n_s$.}
\label{tab:examples}
\end{table}

\paragraph{Sheets and secondary invariants.}
In every example the number of sheets equals the number of secondary invariants.
The Hironaka decomposition writes every function on $\cV_N$ uniquely as $\sum_k\sth_k\,F_k(\px)$, that is, as $n_s$ functions of the $\px$'s.
A function on a space with $n$ sheets over $\CC^{n_p}$ is also $n$ functions of the $\px$'s: its values on the $n$ sheets.
Away from the points where sheets meet, one description can be turned into the other, so $n_s$ is the number of sheets, as drawn in figure~\ref{fig:sheets}a.
The sheets can also be counted geometrically.
Fixing the $\px$'s means cutting $\cV_N$ with a plane parallel to $L$, and since $L$ meets the cone only at the origin, the cut is a finite set of points, one on each sheet.
Their number is the \emph{degree} of the cone, the number of points in which a generic plane of complementary dimension meets it
(two for the light cone, cut by a line), and \eqref{eq:Deg} counts them \cite[Example~19.10]{Harris:1992ag}:
\begin{equation}
    \Deg\Hs=n_s=\deg\cV_N\,.
\end{equation}
The secondary invariants and the sheets are equal in number but are not matched one to one.
The values $\sth_k(s)$ of the secondary invariants on the sheets $s$ form an $n_s\times n_s$ matrix, invertible away from the points where sheets meet,
which converts one description into the other, as a change of basis does.
In the running example this matrix is $\big(\begin{smallmatrix}1&|\vec\bp|\\1&-|\vec\bp|\end{smallmatrix}\big)$:
the secondary invariant $1$ takes the same value on the two sheets and $\bp_0$ opposite values,
so $F_1(\vec\bp)$ and $F_2(\vec\bp)\,\bp_0$ are the even and the odd functions, each spread over both sheets.
The same picture was found for matrix integrals in \cite{deMelloKoch:2026sec}, where the number of sheets was conjectured to equal the number of secondary invariants
and the sheets were read as saddles of an integral over the invariants \cite{deMelloKoch:2026sec,deMelloKoch:2026hgr};
for the color singlets the equality follows from the Cohen--Macaulay property.

\subsection{The number of sheets is a volume}
\label{sec:krull}

We now have two meanings of $n_s$: the Bernstein degree of section~\ref{sec:GK}, which we computed as a volume, and the number of sheets of section~\ref{sec:degree}.
The Hironaka decomposition says that they are equal, but not why a volume should count sheets.
The reason is that the volume is a phase-space volume, and each sheet carries the phase space of $n_p$ free mesons.

Recall how a phase space counts states.
Each quantum state occupies a cell of volume $(2\pi\hbar)^{n_p}$, so for large $E$ the number of states with energy below $E$ approaches the volume of the region below $E$, in units of cells.
For a single oscillator the states are the polynomials in $z=(x+\ii p)/\sqrt2$, and the disc $|z|^2\le n\hbar$, of area $2\pi\hbar\,n$ in the $(x,p)$ plane, holds $n$ cells.
On ${\cal O}_N$, $\hbar$ times the number of mesons is $\tr\bG$, half the harmonic Hamiltonian \eqref{eq:H-def} without its zero-point energy,
\begin{equation}
    \tfrac12 \bH=\tr \bA=-\tr \bB=\tr \bG\,.
\end{equation}
So the ball and the shell of section~\ref{sec:GK-hilbert} are the regions
\begin{equation}
    B_n=\{\tr\bG\le n\hbar\}\,,\qquad S_n=\{\tr\bG=n\hbar\}
    \label{eq:ball-shell-orbit}
\end{equation}
of the phase space; the lower orbits in its closure have zero volume and do not contribute.
Since $\bC$ determines $\bG$ (section~\ref{sec:bundle}), $\tr\bG=\tr(\bC\bC^\dagger)^{1/2}$ is the sum of the singular values of $\bC$, for $N=1$ simply its length.
So $B_1$ is the part of the cone within distance $\hbar$ of its tip, the \emph{unit ball} of the introduction, and $S_1$ is its boundary, the \emph{link}.

The volume of $B_n$ is its Liouville volume, which grows as $n^{n_p}$, not as the Euclidean volume of the matrices.
The shell has odd dimension, so by its volume we mean, as in section~\ref{sec:GK-direct}, the number of states per unit of $n$, ${\rm Vol}(S_n)=\dd\,{\rm Vol}(B_n)/\dd n$.
In these terms
\begin{equation}
    \Deg\Hs=n_p!\,{\rm Vol}(B_1)=(n_p-1)!\,{\rm Vol}(S_1)\,,
    \label{eq:GK-vol}
\end{equation}
and the computation of section~\ref{sec:GK-direct} is a computation of this volume.
The eigenvalues $\gamma_i$ of $\bG$ are action variables, quantized as $\gamma_i=\hbar\ell_i$ with $\ell_i$ the rows of a Young diagram;
the continuous $\ell_i$ of section~\ref{sec:GK-direct} are the actions $\gamma_i/\hbar$.
At fixed actions, $\bA$ and $-\bB$ run over coadjoint orbits of $U(f)$, whose volumes are the dimensions of the multiplets for large $\ell$ (appendix~\ref{app:selberg}).
In the running example ${\rm Vol}(B_1)=\int_0^1\gamma^2\,\dd\gamma=2/3!$.

\paragraph{Why the volume counts the sheets.}
\label{sec:vol-sheets}
Start with $n_p$ free mesons.
Their number, $\sum_i|z_i|^2/\hbar$, generates the common rotation of all the phases, $z_i\to{\rm e}^{\ii\theta}z_i$.
Dividing the shell by this rotation leaves the complex lines through the origin, the projective space $\CC P^{n_p-1}$ of \emph{directions}.
The ball is built from shells, and each shell from the directions times the circle of the rotation, so its volume is an integral over the directions:
\begin{equation}
    {\rm Vol}(B_n)=\int_0^n\dd \nu\;{\rm Vol}(S_\nu)\,,\qquad {\rm Vol}(S_\nu)=\frac{{\rm vol}_\nu(\text{directions})}{(2\pi\hbar)^{n_p-1}}\,,
    \label{eq:DH}
\end{equation}
where ${\rm vol}_\nu$ is the volume of the directions with the symplectic form they inherit at energy $\nu\hbar$ (the Duistermaat--Heckman theorem \cite{Duistermaat:1982dh}).

The cone works in the same way.
$\tr\bG$ generates the common rotation of all the mesons, $\bC\to{\rm e}^{\ii\theta}\bC$, and together with the radius this phase forms the complex scaling $\bC\to\Lambda\bC$.
So the cone, without its tip, is a family of complex lines through the origin, one for each point of its space of directions, the projective variety $\mathbb P(\cV_N)$.
Dividing the shell by the phase gives this space; it is a phase space in its own right, and its quantization is the quantum shell $\Hs_n$, the polynomials of degree $n$ in $\bC$ \cite{Guillemin:1982gs}.
So ${\rm Vol}(S_n)$ is the volume of $\mathbb P(\cV_N)$, and it remains to see why this volume counts sheets.

The symplectic form on the directions is like the magnetic field of a monopole: its total flux through a closed complex surface depends only on how many times the surface wraps around,
and for a complex surface the volume equals this flux (Wirtinger's theorem \cite{Harris:1992ag}).
The ratios of the primary invariants map $\mathbb P(\cV_N)$ onto $\CC P^{n_p-1}$, since they vanish together only at the tip,
and a generic direction has $n_s$ preimages, one on each sheet, all counted with the same sign because the map is holomorphic.
So $\mathbb P(\cV_N)$ wraps $n_s$ times around $\CC P^{n_p-1}$, and with the volumes $1/n_p!$ and $1/(n_p-1)!$ of the unit ball and shell of $\CC^{n_p}$,
\begin{equation}
\begin{gathered}
    {\rm Vol}(B_n)=n_s\,\frac{n^{n_p}}{n_p!}\,,\qquad {\rm Vol}(S_n)=n_s\,\frac{n^{n_p-1}}{(n_p-1)!}\,,\\
    n_s=\deg\cV_N=\frac{{\rm Vol}(B_1)}{{\rm Vol}\big(B_1^{\CC^{n_p}}\big)}=\frac{{\rm Vol}(S_1)}{{\rm Vol}\big(S_1^{\CC^{n_p}}\big)}\,.
\end{gathered}
    \label{eq:ns-ball}
\end{equation}
Each sheet carries the phase space of $n_p$ free mesons, as drawn in figure~\ref{fig:sheets}.
In the running example $\mathbb P(\cV_1)$ is the quadric $\bp_0^2=\vec\bp^{\,2}$ in $\CC P^3$; the ratios $(\bp_1:\bp_2:\bp_3)$ map it twice onto $\CC P^2$, so its volume is twice that of $\CC P^2$.

Readers who count states in holography will recognize this geometry: there the leading pole of a Hilbert series is the volume of the link in units of the round sphere \cite{Martelli:2006yb},
so $n_s$ is the volume of the link of $\cV_N$.%
\footnote{For Calabi--Yau cones the volume of the link is usually quoted in a different normalization, in which the holomorphic volume form has charge $n_p$.
With one unit of charge per meson its charge is $fN$ (section~\ref{sec:Z-closed}), so each meson is assigned the charge $n_p/fN$, and $n_s$ is multiplied by $(fN/n_p)^{n_p}$.
For the running example, the conifold, this gives $2\,(2/3)^3=16/27$, the volume of the Sasaki--Einstein manifold $T^{1,1}$ \cite{Klebanov:1998hh} in units of the round sphere.}

The same statement has a quantum version, familiar from the quantum Hall effect.
Since $\cV_N$ is normal (section~\ref{sec:bundle}), the color singlets with $n$ mesons are exactly the holomorphic sections of the line bundle $\mathcal O(n)$ on $Y=\mathbb P(\cV_N)$:
quantizing $Y$ with its reduced symplectic form, the field of a monopole, they are its lowest Landau level \cite{Haldane:1983xm,Douglas:2008pz}.
On $\CC P^{n_p-1}$ this is the degeneracy $\binom{n+n_p-1}{n_p-1}$ of $n_p$ free mesons with $n$ quanta \cite{Karabali:2002im};
for the quadric of $(f,N)=(2,1)$, $Y\simeq\CC P^1\times\CC P^1$, each meson adds one flux quantum through each sphere, and the $(n+1)^2$ states are a spin $\frac n2$ on each sphere.
For $N<f$ the covering $Y\to\CC P^{n_p-1}$ is necessarily branched, since $\CC P^{n_p-1}$ is simply connected and $Y$ is irreducible.

\section{Secondary invariants as fermions}
\label{sec:bf}

The Hironaka decomposition factorizes the partition function,
\begin{equation}
    Z(q)=q^{fN}\times\frac{1}{(1-t)^{n_p}}\times s(t)\,,
\end{equation}
much as the partition function of a molecule factorizes into its free translational motion and a finite spectrum of internal states.
The $n_p$ primary invariants play the role of the free motion, along the global directions of the phase space;
the secondary invariants form a finite internal system, with $n_s=s(1)$ states and the spectrum $s(t)$.
From now on we call the secondary invariants, graded by their degree, the \emph{internal states}.
Section~\ref{sec:krull} explained how many there are; this section asks what they are.

\subsection{The secondary invariants look fermionic}
\label{sec:hints}

Section~\ref{sec:degree} found the internal states explicitly in a few cases. Their spectra are
\begin{equation}
    s(t)=1+t\,,\qquad 1+4t+t^2\,,\qquad 1+t+t^2\,,\qquad 1+4t+10t^2+4t^3+t^4
    \label{eq:spectra}
\end{equation}
for the running example and for $(f,N)=(3,1)$, $(3,2)$ and $(4,2)$.
The first three belong to two infinite families.
With $r=f-N$ as in \eqref{eq:r-def},
the family $N=1$ has $s_k=\binom rk^2$, by \eqref{eq:Z-N1},
and the family $r=1$, whose internal states are the powers of $\bC^1_1$, has $s(t)=1+t+\dots+t^N$.
The last spectrum belongs to neither family; we return to it in section~\ref{sec:observation}.
Three features of these spectra point to fermions.

First, the spectrum is finite.
A bosonic mode can be excited any number of times, a fermionic mode at most once,
so finitely many internal states are what finitely many fermionic modes would give.

Second, the coefficients count choices without repetition, as an exclusion principle would.
In the family $N=1$, $\binom rk^2$ is the number of ways of choosing $k$ of the $r$ flavors twice:
$k$ particles and $k$ antiparticles, each flavor occupied at most once.
In the family $r=1$, the $N+1$ states look like $k=0,1,\dots,N$ particle--antiparticle pairs, at most one pair per color.

Third, in all these examples the spectra are palindromic,
\begin{equation}
    s(t)=t^{\bar n}\,s(t^{-1})\,,\qquad \bar n=Nr\,,
    \qquad\text{equivalently}\qquad
    {\rm H}(t^{-1})=(-1)^{n_p}\,t^{\,n_p-\bar n}\,{\rm H}(t)\,:
    \label{eq:palindromic}
\end{equation}
each reads the same from the top as from the bottom, like a filled Fermi sea of depth $\bar n$ under the exchange of particles and holes.

Together these features suggest that the internal system is a system of fermions, and the two families fix its content.
In the family $N=1$ the binomials are set by $r$, so $r$ should count the flavors;
in the family $r=1$ the length $N+1$ of the spectrum is set by $N$, so $N$ should count the colors.
We are led to fermions with the same $N$ colors and $r=f-N$ flavors.
The next subsection builds this system and checks it against all four spectra above.

\subsection{A fermionic vector model}
\label{sec:observation}

Consider fermionic oscillators with $N$ colors and $r$ flavors:
creation operators $\tilde\psi^a_u$ in the fundamental of color, like $\tilde a^a_i$,
and $\tilde\chi^u_a$ in the conjugate, like $\tilde b^i_a$,
with flavor indices $u,v=1,\dots,r$ and the anticommutators
\begin{equation}
    \{\psi^u_a\,,\,\tilde\psi^b_v\}=\delta^b_a\,\delta^u_v\,,\qquad
    \{\chi^a_u\,,\,\tilde\chi^v_b\}=\delta^a_b\,\delta^v_u\,.
\end{equation}
The color-invariant bilinears play the roles of \eqref{eq:uff-generators}.
The rotations $\tilde\psi^a_u\,\psi^v_a$ and $-\tilde\chi^v_a\,\chi^a_u$ of the two flavors generate $U(r)\times U(r)$, as $\bA$ and $\bB$ generate $U(f)\times U(f)$,
and the fermionic mesons
\begin{equation}
    \bD^v_u=\tilde\psi^a_u\,\tilde\chi^v_a\,,\qquad
    \bar\bD^v_u=(\bD^u_v)^\dagger=\chi^a_u\,\psi^v_a
    \label{eq:D-def}
\end{equation}
create and annihilate a fermion--antifermion pair, as $\bC^j_i$ and $\bCb^j_i$ do.
Being products of two fermions, the mesons $\bD^v_u$ commute with one another,
and, as for the bosons, every color singlet is a polynomial in them acting on the vacuum \cite{Howe:1989nad}.
The difference is that the polynomials truncate:
a monomial vanishes as soon as it would put two fermions in the same mode.
So the color-singlet sector is finite.
Weighting each fermion by $q$, its partition function is given by the same color integral as \eqref{eq:Z-integral},
with each bosonic factor $1/(1-q\,z)$ replaced by the fermionic factor $1+q\,z$:
\begin{equation}
    Z_{\rm fer}(t)=\int_{U(N)}\dd g\;\det(1+q\,g)^r\,\det(1+q\,g^{-1})^r\,.
    \label{eq:Z-fer}
\end{equation}
Each meson $\bD^v_u$ contains two fermions, so $Z_{\rm fer}$ depends only on $t=q^2$, as ${\rm H}$ does.

The color singlets can be counted as in section~\ref{sec:seesaw}, from the dual pair $(U(N),U(r))$ that the fermions $\tilde\psi^a_u$ and the fermions $\tilde\chi^v_a$ each carry \cite{Howe:1989nad}:
for each of them, the color rotations and the flavor rotations are the full commutants of one another.
Consider first the states $\tilde\psi^{a_1}_{u_1}\cdots\tilde\psi^{a_k}_{u_k}|0\rangle$.
Since the $\tilde\psi$'s anticommute, such a state changes sign when the pairs $(u_s,a_s)$ undergo an odd permutation.
So whenever the color indices have the symmetry of a Young diagram $\lambda^T$,
the flavor indices have the symmetry of the transposed diagram $\lambda$:
the minus sign turns symmetrization into antisymmetrization.
(We write $\lambda$ for the diagrams of the fermions, to keep them apart from the diagrams $\ell$ of the bosons.)
The fermionic counterpart of \eqref{eq:schur-weyl} is
\begin{equation}
    \bigoplus_{|\lambda|=k}\,[\lambda^T]_{U(N)}\otimes[\lambda]_{U(r)}\,,
    \label{eq:skew-howe}
\end{equation}
with each $\lambda$ appearing once.
Here $\lambda^T$ has at most $N$ rows, because more than $N$ colors cannot be antisymmetrized,
and $\lambda$ has at most $r$ rows, because more than $r$ flavors cannot be antisymmetrized either.
So $\lambda$ fits in the rectangle $(N^r)$, with $r$ rows of length $N$.
The rectangle itself is reached when all the $Nr$ modes $\tilde\psi^a_u$ are filled;
this state is unique, and transforms as $(\det g)^r$ under a color rotation $g$ and as $(\det h)^N$ under a flavor rotation $h\in U(r)$, that is as $\lambda^T=(r^N)$ and $\lambda=(N^r)$.
For the $\tilde\chi$'s the same argument gives the conjugate multiplets $\overline{[\tilde\lambda^T]}_{U(N)}\otimes\overline{[\tilde\lambda]}_{U(r)}$.

As in section~\ref{sec:seesaw}, a color singlet exists only if $\tilde\lambda=\lambda$, and then exactly one;
in it each contracted pair $\tilde\psi^a_u\,\tilde\chi^v_a$ becomes a meson $\bD^v_u$.
So the color singlets contain each multiplet $[\lambda]_{U(r)}\otimes\overline{[\lambda]}_{U(r)}$ with $\lambda\subset(N^r)$ exactly once,
with $({\rm dim}_{U(r)}\lambda)^2$ states made of $k=|\lambda|$ mesons, of weight $t^k$.
Hence
\begin{equation}
    Z_{\rm fer}(t)=\sum_{\lambda\subset(N^r)}\big({\rm dim}_{U(r)}\lambda\big)^2\,t^{|\lambda|}\,,
    \label{eq:Zfer-sum}
\end{equation}
where $\lambda$ runs over all the diagrams in the rectangle:
from the empty diagram, the vacuum, to the rectangle itself, the state in which all the modes of $\tilde\psi^a_u$ and of $\tilde\chi^v_a$ are filled, $(\det\bD)^N|0\rangle$.
That state is unique and gives the top term $t^{Nr}$:
it is the filled Fermi sea of \eqref{eq:palindromic}, and reading $s(t)$ from the top counts the holes in it (appendix~\ref{app:det-proof}).
In the bosonic sum \eqref{eq:Z-sum} the $N$ colors limit the number of rows of $\ell$, and the sum is infinite;
here they limit the length of the rows of $\lambda$, and the sum is finite.
Now compare with the spectra \eqref{eq:spectra}.
For $N=1$ the diagrams are single columns of $k\le r$ boxes, with ${\rm dim}_{U(r)}\lambda=\binom rk$, which gives the squares $\binom rk^2$.
For $r=1$ they are single rows of $k\le N$ boxes, with dimension one, which gives $1+t+\dots+t^N$: the color singlets $(\bD^1_1)^k|0\rangle$, at most one pair per color.
For $(f,N)=(4,2)$, $(N^r)=(2,2)$ and $Z_{\rm fer}=1+4t+(9+1)t^2+4t^3+t^4$, where the two terms at order $t^2$ come from $\lambda=(2)$ and $\lambda=(1,1)$.

\paragraph{Boson--fermion duality.}
All four spectra are reproduced, and not by accident of these examples:
for every $f\ge N$, the numerator of the bosonic Hilbert series is the fermionic partition function,
\begin{equation}
    {\rm H}(t)=\frac{Z_{\rm fer}(t)}{(1-t)^{n_p}}\,,
    \qquad\text{that is}\qquad
    s(t)=Z_{\rm fer}(t)\,,\qquad n_p=N(2f-N)\,.
    \label{eq:bf}
\end{equation}
\noindent This is the boson--fermion duality.
In words, the color singlets of $N$ colors and $f$ bosonic flavors
are $n_p$ free mesons times the color singlets of $N$ colors and $r=f-N$ fermionic flavors:
the internal system guessed in section~\ref{sec:hints} is exactly this fermionic vector model.
It is a duality of spectra: the two sides have the same number of states at each energy.
The fermions are not operators on $\Hs$, and no map between the states is implied (section~\ref{sec:discussion}).
Section~\ref{sec:proof} proves it.

\subsection{Proof: one eigenvalue at a time}
\label{sec:proof}

The proof reduces both partition functions to integrals over a single eigenvalue, where the duality becomes an elementary identity.

Both partition functions, \eqref{eq:Z-integral} and \eqref{eq:Z-fer}, are integrals over the color rotation $g$
whose integrands depend only on its eigenvalues $z_a={\rm e}^{\ii\theta_a}$.
Weyl's integration formula turns them into integrals over the $N$ eigenvalues \cite{Mehta:2004rm},
\begin{equation}
    \frac{1}{N!}\oint\prod_{a=1}^N\frac{\dd z_a}{2\pi\ii\,z_a}\;
    \Delta(z)\,\Delta(z^{-1})\,\prod_{a=1}^N F(z_a)\,,
    \qquad
    \Delta(z)=\det\big[z_a^{\,m-1}\big]_{a,m=1}^N\,,
    \label{eq:slater-form}
\end{equation}
with $F(z)=[(1-q\,z)(1-q/z)]^{-f}$ for ${\rm H}$ and $F(z)=[(1+q\,z)(1+q/z)]^{r}$ for $Z_{\rm fer}$.
The Vandermonde determinant $\Delta$ is a Slater determinant:
whatever the statistics of the quarks, the eigenvalues repel one another like fermions.

Because $\Delta$ is a determinant, the $N$-fold integral is an $N\times N$ determinant of integrals over one eigenvalue,
and in it the powers $z^{m-1}$ may be replaced by any polynomials of degree $m-1$ (appendix~\ref{app:det-proof}).
For the bosons we take $(1-q\,z)^{m-1}$, which cancels $m-1$ of the $f$ powers of $1/(1-q\,z)$;
for the fermions we take $(1+q\,z)^{m-1}$, which adds $m-1$ to the $r$ powers of $1+q\,z$. Then
\begin{equation}
\begin{aligned}
    {\rm H}(t)&=q^{-N(N-1)}\det_{1\le m,n\le N}\mathcal I_{\rm b}(f-m+1,\,f-n+1)\,,\\
    Z_{\rm fer}(t)&=q^{-N(N-1)}\det_{1\le m,n\le N}\mathcal I_{\rm f}(r+m-1,\,r+n-1)\,,
\end{aligned}
    \label{eq:H-det}
\end{equation}
with the single-eigenvalue integrals
\begin{equation}
\begin{aligned}
    \mathcal I_{\rm b}(a,b)&=\oint\frac{\dd z}{2\pi\ii\,z}\,\frac{1}{(1-q\,z)^a\,(1-q/z)^b}\,,\\
    \mathcal I_{\rm f}(a,b)&=\oint\frac{\dd z}{2\pi\ii\,z}\,(1+q\,z)^a\,(1+q/z)^b\,.
\end{aligned}
    \label{eq:IJ}
\end{equation}
So the $m$-th row of the bosonic determinant carries $f-m+1$ bosonic flavors, and that of the fermionic one $r+m-1$ fermionic flavors.

For a single eigenvalue the duality is an elementary identity.
The change of variables $z=(w+q)/(1+q\,w)$, which maps the unit circle to itself, gives (appendix~\ref{app:det-proof})
\begin{equation}
    \mathcal I_{\rm b}(a,b)=\frac{\mathcal I_{\rm f}(a-1,\,b-1)}{(1-t)^{a+b-1}}\,:
    \label{eq:euler}
\end{equation}
bosons with $a$ flavors are fermions with $a-1$ flavors, times $a+b-1$ free modes.
For $a=b=2$ this is the running example, $\sum_m(m+1)^2t^m=(1+t)/(1-t)^3$.

Now apply \eqref{eq:euler} to every entry of the bosonic determinant.
The entry in row $m$ and column $n$ becomes a fermionic entry with $f-m$ and $f-n$ flavors, divided by
\begin{equation}
    (1-t)^{2f+1-m-n}=(1-t)^{f+\frac12-m}\,(1-t)^{f+\frac12-n}\,.
\end{equation}
The first factor depends only on the row and the second only on the column, so both come out of the determinant.
Together they give $\prod_{m=1}^N(1-t)^{2f+1-2m}=(1-t)^{n_p}$:
row $m$ releases $2f+1-2m$ free modes, and the $N$ rows release the $n_p=N(2f-N)$ free mesons.
What remains is a fermionic determinant whose rows carry $f-1,\dots,f-N$ flavors.
Read backwards, these are $r,\dots,r+N-1$ with $r=f-N$, the rows of $Z_{\rm fer}$ in \eqref{eq:H-det},
and reversing the order of the rows and of the columns does not change a determinant.
Hence ${\rm H}(t)=Z_{\rm fer}(t)/(1-t)^{n_p}$, which is \eqref{eq:bf}.

The proof also shows in what sense fermions are bosons with a negative number of flavors.
Since only the $z^0$ terms survive the integral, $\mathcal I_{\rm f}(a,b)=\mathcal I_{\rm b}(-a,-b)$,
and \eqref{eq:euler} relates $a$ bosonic flavors to $1-a$: a reflection about $1/2$.
For $N$ eigenvalues it becomes a reflection about $N/2$, from $f$ to $N-f=-r$ (appendix~\ref{app:det-proof}).
A fermion loop counts as minus a boson loop, as for Faddeev--Popov ghosts.

\subsection{A hidden symmetry: one multiplet of $U(2r)$}
\label{sec:u2r}

The counting \eqref{eq:Zfer-sum} hides a larger symmetry.
For fermions, unlike bosons, creation and annihilation operators may be exchanged:
the anticommutator treats them symmetrically, so the hole created by $\chi^a_u$ has positive norm, like the particle created by $\tilde\chi^u_a$.
For bosons the exchange would flip the sign of the commutator;
this is the indefinite metric $\metric$ of section~\ref{sec:nilpotent-orbit}, which makes their flavor group the non-compact $U(f,f)$.
Trading $\tilde\chi^u_a$ for its hole $\chi^a_u$, all $2r$ flavors transform in the fundamental of color:
the creation operators are $\tilde\psi^a_I=(\tilde\psi^a_u,\chi^a_u)$ and the annihilation operators $\psi^I_a=(\psi^u_a,\tilde\chi^u_a)$, with $I=1,\dots,2r$.
The flavor group becomes the compact $U(2r)$. Its generators and those of color are
\begin{equation}
    \bL_I{}^J=\tilde\psi^a_I\,\psi^J_a\,,\qquad \bJ^a{}_b=\tilde\psi^a_I\,\psi^I_b\,,
    \label{eq:M-fer}
\end{equation}
and the off-diagonal blocks of $\bL$ are the fermionic mesons $\bD^v_u$ and $\bar\bD^v_u$ of \eqref{eq:D-def}.

In these variables the vacuum $|0\rangle$ is a filled sea of $\chi$'s, with $\bJ^a{}_b=r\,\delta^a_b$.
So the color singlets of section~\ref{sec:observation} are the states on which a color rotation acts by $(\det g)^r$, the rectangle $(r^N)$,
and under the dual pair $(U(N),U(2r))$ their flavor multiplet is the transposed rectangle $(N^r)$.
The fermionic color singlets thus form a single multiplet of $U(2r)$:
all the internal states are connected by adding or removing fermionic mesons,
as all the bosonic color singlets form a single, infinite multiplet of $U(f,f)$.
In mathematics, that the numerator is the graded character of a finite-dimensional representation of a smaller group is the Enright--Shelton reduction \cite{Enright:1987es,Enright:2004hs};
here that representation is realized by fermions.
The dual pair $(U(N),U(2r))$ and its multiplet $(N^r)$ are well known \cite{Howe:1989nad}; what is added here is that this fermionic structure is the numerator of the bosonic model.

\paragraph{The orbit: a Grassmannian.}
The multiplet $(N^r)$ is the quantization of a compact phase space, and the dual pair tells which one.
As for the bosons in \eqref{eq:M2}, the generators \eqref{eq:M-fer} are tied by a quadratic identity,
\begin{equation}
    \bL_I{}^J\,\bL_J{}^K=(N+2r)\,\bL_I{}^K-\tilde\psi^a_I\,\psi^K_b\,\bJ^b{}_a\,,
    \label{eq:M2-fer}
\end{equation}
which on the color singlets, $\bJ^b{}_a=r\,\delta^b_a$, becomes
\begin{equation}
    \bL^2=(N+r)\,\bL\,,\qquad \tr\bL=Nr\,.
    \label{eq:M2-fer-singlet}
\end{equation}
For the bosons the corresponding conditions, $\bM^2=0$ and $\rk\bM=N$, defined the orbit ${\cal O}_N$;
here they define a coadjoint orbit of $U(2r)$.
A Hermitian matrix with $\bL^2\propto\bL$ is a multiple of a projector, and the trace fixes its rank:
up to the shift of $N$ by $r$, an ordering effect like the zero-point energy,
$\bL$ is $N$ times the projector onto an $r$-plane of the flavor space $\CC^{2r}$.
So the orbit is the Grassmannian $Gr(r,2r)$ of these planes.
Its points are the Fermi seas, the states in which every color fills the same $r$-plane of flavors; the vacuum is one of them.

The number of colors enters only as a scale.
With $\bL=N\,\Pi$ the conditions are $\Pi^2=\Pi$ and $\tr\Pi=r$, so the orbit is the same space for every $N$; what grows with $N$ is its size as a phase space.
The symplectic form \eqref{eq:KKS} is proportional to $\bL$, so the volume of the orbit grows like $N^{r^2}$, with $r^2$ its complex dimension,
and so does the number of states, one for each cell of volume $(2\pi\hbar)^{r^2}$:
they form the multiplet $(N^r)$ (the Borel--Weil theorem \cite{Kirillov:2004orbit}), as a sphere of area proportional to $j$ carries the $2j+1$ states of spin $j$.
This is the opposite of the bosons, where $N$ is the rank of $\bM$ and fixes the shape and the dimension of the cone, which has no scale:
the rank of the bosons has become the level of the fermions.
It also means that the classical limit of the fermionic side is large $N$, not large energy;
since only the ratio of the size of the orbit to that of a cell matters, $1/N$ plays the role of $\hbar$.

This orbit is the fermionic counterpart of the orbit correspondence of section~\ref{sec:nilpotent-orbit}.
Classically the $\psi$'s are Grassmann-odd worldline variables; their bracket is symmetric, so it is preserved by $O(4Nr)$ instead of a symplectic group,
and $(U(N),U(2r))$ is a dual pair inside it.
The value $\bJ=r\,1_N$ is central, so on the color side the orbit is a single point, as the origin was for the bosons:
in the worldline action it is a Chern--Simons, or Fayet--Iliopoulos, term $r\int\dd\tau\,\tr A_\tau$, and in the symmetric ordering it is simply $\bJ=0$.

The Grassmannian also has a place in the geometry of the cone, as far as counting goes.
At a point of rank $N$ the directions normal to $\cV_N$ are the $r\times r$ matrices that map the kernel of $\bC$ to its cokernel, the $r+r$ unused flavors,
and $Gr(r,2r)$ is their compactification;
the group $U(r,r)$ in the stabilizer of ${\cal O}_N$ acts on the same flavors, with $U(2r)$ its compact form.
In this sense the internal states are the polynomials on these normal directions, cut off at level $N$:
on the cone the $N$ colors bound the rows of the diagrams, across it the columns.

\paragraph{The numbers $n_s$ and $s(t)$.}
We can now explain why $n_s$ is the dimension of a multiplet, as announced in the introduction.
At $t=1$ the sum \eqref{eq:Zfer-sum} counts all the states of $(N^r)$, so with \eqref{eq:bf}
\begin{equation}
    n_s={\rm dim}_{U(2r)}(N^r)={\rm PP}(N,r,r)\,,
    \label{eq:deg-dimUf}
\end{equation}
\noindent in agreement with \eqref{eq:Deg}; the second equality is well known \cite{Stanley:1999ec2}.%
\footnote{Since ${\rm PP}(N,r,r)$ is symmetric in the sides of the box, $n_s$ is also ${\rm dim}_{U(f)}(r^N)$, with the roles of $N$ and $r$ exchanged. This second reading does not carry the grading:
for $(f,N)=(3,1)$ no $U(1)$ subgroup of $U(3)$ grades the six states of $(2)$ as $1+4t+t^2$.}

The polynomial $s(t)$ belongs to $U(2r)$ as well.
The degree counts the fermions $\tilde\psi^a_u$, which carry the first $r$ flavors: it is the sum of the first $r$ diagonal generators, $\sum_{u=1}^r\bL_u{}^u$.
It generates the $U(1)$ subgroup ${\rm diag}(t\,1_r,1_r)$, and $s(t)$ is the character of $(N^r)$ on it:
\begin{equation}
    s(t)=s_{(N^r)}(\underbrace{t,\dots,t}_{r},\underbrace{1,\dots,1}_{r})\,,
    \label{eq:s-character}
\end{equation}
with $s_{(N^r)}$ the Schur polynomial.
On the Grassmannian this $U(1)$ is a rotation, whose generator is a height running from $0$ to $Nr$, and $s_k$ is the number of states at height $k$.
For $r=1$ the Grassmannian is a sphere and the internal states are a spin $\frac N2$, one state at each height.
For $r\ge2$ the distribution is the Jacobi integral \eqref{eq:thermo-Jacobi} of appendix~\ref{app:thermo},
which concentrates near the middle at large $N$ (section~\ref{sec:secondary-thermodynamics}).

To check \eqref{eq:s-character}, split $(N^r)$ under $U(r)\times U(r)$.
A state of degree $k$ contains $k$ fermions $\tilde\psi$, in a multiplet $\lambda$ of the first $U(r)$ with $|\lambda|=k$.
The second $U(r)$ sees the $Nr-k$ holes left in the sea.
They form the complement $\hat\lambda$ of $\lambda$ in the rectangle, rotated by $180^\circ$, which has the same dimension as $\lambda$:
the $k$ fermions $\tilde\chi$ form $\overline\lambda$, the sea is $(\det h)^N$, and $\hat\lambda=\overline\lambda\otimes(\det h)^N$.
For $N=r=2$ and $\lambda=(1)$, for instance, $\hat\lambda=(2,1)$.
So $(N^r)$ contains each $\lambda\otimes\hat\lambda$ once \cite{Stanley:1999ec2},
and on ${\rm diag}(t\,1_r,1_r)$ it gives $\sum_\lambda t^{|\lambda|}({\rm dim}\,\lambda)^2$, which is \eqref{eq:Zfer-sum}.

Counting holes instead of particles amounts to exchanging the two blocks.
This is an element of the Weyl group of $U(2r)$, which leaves the character invariant:
$s(t)=t^{Nr}s(1/t)$, the palindromic property \eqref{eq:palindromic}.
On the fermionic side it is the particle--hole symmetry;
particles and holes on a rectangular background diagram appear also in the collective description of matrix models \cite{Jevicki:2024jmy}.
On the bosonic side it is the Gorenstein property of $\Hs$ \cite{Stanley:1978hf}:
modulo the primary invariants, the secondary invariants of degrees $n$ and $Nr-n$ pair perfectly into the single one of top degree $Nr$.
The canonical module of the square determinantal ring is therefore trivial up to a grading shift, so that $V_N$ is Calabi--Yau in the algebraic sense, though generally singular\footnote{For a positively graded Cohen--Macaulay domain, Stanley's reciprocity criterion relates the palindromicity of the Hilbert-series numerator to the Gorenstein property. Here the square determinantal ring is Gorenstein, with canonical module $\omega_{R_N}\cong R_N(-Nf)$. The Calabi--Yau terminology refers to the triviality of the ungraded canonical module, not to smoothness or to Ricci-flatness of the physical phase-space metric.}. The running example is the conifold.

\subsection{The internal states as stacks of cubes}
\label{sec:stacks}

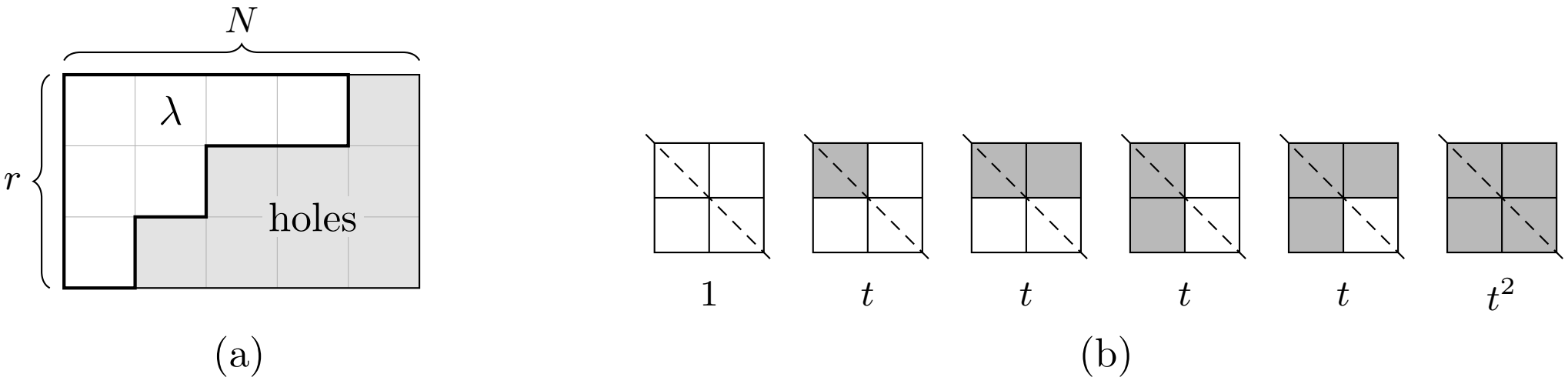
\begin{figure}[t]
\centering
\begin{tikzpicture}[scale=0.94]
\begin{scope}[scale=1.3,yshift=-0.25cm]
\fill[gray!22] (0,0) rectangle (2.5,1.5);
\fill[white] (0,1.5)--(2.0,1.5)--(2.0,1.0)--(1.0,1.0)--(1.0,0.5)--(0.5,0.5)--(0.5,0)--(0,0)--cycle;
\foreach \x in {0,0.5,...,2.5} \draw[gray!60,very thin] (\x,0)--(\x,1.5);
\foreach \y in {0,0.5,1,1.5} \draw[gray!60,very thin] (0,\y)--(2.5,\y);
\draw[thick] (0,1.5)--(2.0,1.5)--(2.0,1.0)--(1.0,1.0)--(1.0,0.5)--(0.5,0.5)--(0.5,0)--(0,0)--cycle;
\draw (0,0) rectangle (2.5,1.5);
\node[font=\small,fill=white,inner sep=1.5pt] at (0.75,1.25) {$\lambda$};
\node[font=\small,fill=gray!22,inner sep=1.5pt] at (1.75,0.5) {holes};
\draw[decorate,decoration={brace,amplitude=4pt}] (0,1.6)--(2.5,1.6) node[midway,above=3pt,font=\footnotesize] {$N$};
\draw[decorate,decoration={brace,amplitude=4pt,mirror}] (-0.1,1.5)--(-0.1,0) node[midway,left=3pt,font=\footnotesize] {$r$};
\end{scope}
\node[font=\small] at (1.6,-0.95) {(a)};
\fill[white] (5.40,0.50) rectangle ++(0.5,0.5);
\fill[white] (5.90,0.50) rectangle ++(0.5,0.5);
\fill[white] (5.40,0.00) rectangle ++(0.5,0.5);
\fill[white] (5.90,0.00) rectangle ++(0.5,0.5);
\draw (5.40,0) rectangle ++(1,1); \draw (5.90,0)--++(0,1); \draw (5.40,0.5)--++(1,0);
\draw[densely dashed] (5.32,1.08)--(6.48,-0.08);
\node[font=\footnotesize] at (5.90,-0.38) {$1$};
\fill[gray!55] (6.85,0.50) rectangle ++(0.5,0.5);
\fill[white] (7.35,0.50) rectangle ++(0.5,0.5);
\fill[white] (6.85,0.00) rectangle ++(0.5,0.5);
\fill[white] (7.35,0.00) rectangle ++(0.5,0.5);
\draw (6.85,0) rectangle ++(1,1); \draw (7.35,0)--++(0,1); \draw (6.85,0.5)--++(1,0);
\draw[densely dashed] (6.77,1.08)--(7.93,-0.08);
\node[font=\footnotesize] at (7.35,-0.38) {$t$};
\fill[gray!55] (8.30,0.50) rectangle ++(0.5,0.5);
\fill[gray!55] (8.80,0.50) rectangle ++(0.5,0.5);
\fill[white] (8.30,0.00) rectangle ++(0.5,0.5);
\fill[white] (8.80,0.00) rectangle ++(0.5,0.5);
\draw (8.30,0) rectangle ++(1,1); \draw (8.80,0)--++(0,1); \draw (8.30,0.5)--++(1,0);
\draw[densely dashed] (8.22,1.08)--(9.38,-0.08);
\node[font=\footnotesize] at (8.80,-0.38) {$t$};
\fill[gray!55] (9.75,0.50) rectangle ++(0.5,0.5);
\fill[white] (10.25,0.50) rectangle ++(0.5,0.5);
\fill[gray!55] (9.75,0.00) rectangle ++(0.5,0.5);
\fill[white] (10.25,0.00) rectangle ++(0.5,0.5);
\draw (9.75,0) rectangle ++(1,1); \draw (10.25,0)--++(0,1); \draw (9.75,0.5)--++(1,0);
\draw[densely dashed] (9.67,1.08)--(10.83,-0.08);
\node[font=\footnotesize] at (10.25,-0.38) {$t$};
\fill[gray!55] (11.20,0.50) rectangle ++(0.5,0.5);
\fill[gray!55] (11.70,0.50) rectangle ++(0.5,0.5);
\fill[gray!55] (11.20,0.00) rectangle ++(0.5,0.5);
\fill[white] (11.70,0.00) rectangle ++(0.5,0.5);
\draw (11.20,0) rectangle ++(1,1); \draw (11.70,0)--++(0,1); \draw (11.20,0.5)--++(1,0);
\draw[densely dashed] (11.12,1.08)--(12.28,-0.08);
\node[font=\footnotesize] at (11.70,-0.38) {$t$};
\fill[gray!55] (12.65,0.50) rectangle ++(0.5,0.5);
\fill[gray!55] (13.15,0.50) rectangle ++(0.5,0.5);
\fill[gray!55] (12.65,0.00) rectangle ++(0.5,0.5);
\fill[gray!55] (13.15,0.00) rectangle ++(0.5,0.5);
\draw (12.65,0) rectangle ++(1,1); \draw (13.15,0)--++(0,1); \draw (12.65,0.5)--++(1,0);
\draw[densely dashed] (12.57,1.08)--(13.73,-0.08);
\node[font=\footnotesize] at (13.15,-0.38) {$t^2$};
\node[font=\small] at (9.53,-0.95) {(b)};
\end{tikzpicture}
\caption{(a) A Young diagram $\lambda$ of the fermionic model in the rectangle $(N^r)$, here $N=5$, $r=3$ and $\lambda=(4,2,1)$.
The boxes of $\lambda$ are the particles and the shaded complement the holes; exchanging them turns the degree $|\lambda|$ into $Nr-|\lambda|$.
(b) The six stacks of cubes in the $2\times2\times1$ box, seen from above; a shaded square is a column of height one.
Each stack is one internal state of $(f,N)=(3,1)$, and its degree is the number of cubes on the dashed diagonal: $s(t)=1+4t+t^2$.}
\label{fig:stacks}
\end{figure}

The plane partitions of section~\ref{sec:GK-direct}, the stacks of unit cubes in the corner of an $r\times r\times N$ box,
now have a simple meaning: each stack is one color singlet of the fermionic model.
Describe a stack by the heights $\pi_{ij}\le N$ of its columns of cubes, $i,j=1,\dots,r$, which decrease along the rows and the columns.
The heights on the diagonal, $\pi_{11}\ge\dots\ge\pi_{rr}$, form a Young diagram $\lambda$ inside the rectangle $(N^r)$ (figure~\ref{fig:stacks}a):
this is the diagram shared by the $\tilde\psi$'s and the $\tilde\chi$'s.
The heights above the diagonal form the upper triangular block, and those below it the lower one.
Read the upper block along the lines parallel to the diagonal,
\begin{equation}
    \lambda^{(k)}=\big(\pi_{1,1+k}\,,\,\pi_{2,2+k}\,,\dots,\,\pi_{r-k,r}\big)\,,\qquad k=0,1,\dots,r-1\,,
\end{equation}
starting from $\lambda^{(0)}=\lambda$.
Since the heights decrease along the rows and the columns, the entries of each line lie between those of the line before,
\begin{equation}
    \lambda^{(k)}_i\;\ge\;\lambda^{(k+1)}_i\;\ge\;\lambda^{(k)}_{i+1}\,.
\end{equation}
This is exactly the rule that tells which multiplets $\lambda^{(k+1)}$ of $U(r-k-1)$ appear in a multiplet $\lambda^{(k)}$ of $U(r-k)$.
So the lines $\lambda^{(1)},\dots,\lambda^{(r-1)}$ label one state of the $U(r)$ multiplet $\lambda$, as the magnetic quantum number labels one state of a spin
(they form its Gelfand--Tsetlin pattern \cite{Stanley:1973tr}).
For $r=2$ the upper block is a single height $b$ with $\lambda_1\ge b\ge\lambda_2$, which takes ${\rm dim}_{U(2)}\lambda=\lambda_1-\lambda_2+1$ values.
The upper block is thus a flavor state of the $\tilde\psi$'s, and the lower block, read in the same way, a flavor state of the $\tilde\chi$'s.

A stack is therefore a diagram $\lambda$ with one state of each of its two multiplets, that is, one color singlet.
Its degree is $|\lambda|$, the sum of the heights on the diagonal, or trace ${\rm tr}\,\pi$ of the stack, not the number of cubes. Hence
\begin{equation}
    s(t)=Z_{\rm fer}(t)=\sum_{\pi\,\subset\,r\times r\times N}t^{\,{\rm tr}\,\pi}\,.
    \label{eq:stacks}
\end{equation}
Exchanging $\tilde\psi$ and $\tilde\chi$ reflects the stack across the diagonal,
and the particle--hole symmetry replaces it by its complement in the box, which turns a trace $k$ into $Nr-k$.
For $(f,N)=(2,1)$ the box is a single cube, empty or filled: the two sheets of the light cone are the two states of a spin $\frac12$.
For $(f,N)=(3,1)$ the box is $2\times2\times1$: the empty stack, four stacks with one cube on the diagonal, and the full one, so that $s(t)=1+4t+t^2$ (figure~\ref{fig:stacks}b).

So there is one copy of the free mesons for each stack, starting at the degree given by its trace.
The duality \eqref{eq:bf} does not tell which secondary invariant belongs to which stack:
the secondary invariants depend on the choice of the primary ones, which breaks the flavor symmetry, so they do not form multiplets of $U(2r)$.

\section{Thermodynamics of the secondary invariants}
\label{sec:secondary-thermodynamics}

The secondary invariants form a finite system, and the duality gives this system a Hamiltonian, that of the fermionic model.
We use it three times: to write the partition function in closed form, to find the mean and the spread of the energies of the secondary invariants, and 
to understand the role of the secondary invariants in the thermodynamics on both sides of the large-$N$ phase transition.

\subsection{The Hamiltonian of the secondary invariants}
\label{sec:Z-closed}

Every color singlet is a sum of states $\sth_j\,\px^n|0\rangle$, one secondary invariant times a monomial $\px^n=\px_1^{n_1}\cdots\px_{n_p}^{n_{n_p}}$ in the primary ones \eqref{eq:hironaka-intro}.
A meson has the energy $2$, so this state has the energy $fN+2(n_1+\dots+n_{n_p})+2\deg\sth_j$.
Since $fN=n_p-Nr$, it is the sum of two parts,
\begin{equation}
\begin{gathered}
    \bH=\bH_{\rm prim}+\bH_{\rm sec}\,,\\[2pt]
    \bH_{\rm prim}\,\sth_j\,\px^n|0\rangle=\sum_{i=1}^{n_p}(2n_i+1)\ \sth_j\,\px^n|0\rangle\,,\qquad
    \bH_{\rm sec}\,\sth_j\,\px^n|0\rangle=(2\deg\sth_j-Nr)\ \sth_j\,\px^n|0\rangle\,.
\end{gathered}
    \label{eq:H-split}
\end{equation}
The first part is the energy of $n_p$ free mesons, each with its zero-point energy $1$.
The second depends only on the secondary invariant: it is the energy of the internal system.
This splitting depends on the choice of the primary and secondary invariants; only the sum $\bH$ does not.

The fermionic model has a Hamiltonian of its own.
Give each fermion the energy $1$.
There are $2Nr$ fermionic oscillators, the $\tilde\psi$'s and the $\tilde\chi$'s, and with the zero-point energy $-\frac12$ for each of them the Hamiltonian is the number of fermions minus $Nr$.
A state with $k$ fermionic mesons contains $2k$ fermions, so its energy is $2k-Nr$: it runs from $-Nr$ for the vacuum to $+Nr$ for the filled state.
In terms of the generators $\bL$ of $U(2r)$ in \eqref{eq:M-fer},
\begin{equation}
    \bH_{\rm fer}=\tr(I_{r,r}\,\bL)\,,\qquad I_{r,r}={\rm diag}(1_r,-1_r)\,,
    \label{eq:H-fer}
\end{equation}
because the first $r$ diagonal generators count the $\tilde\psi$'s and the last $r$ count the missing $\tilde\chi$'s.
So the Hamiltonian of the fermions is a generator of $U(2r)$, just as that of the bosons, $\bH=\tr(\metric\,\bM)$, is a generator of $U(f,f)$.

By the duality \eqref{eq:bf}, the $n_s$ secondary invariants have the same degrees as the $n_s$ states of the fermionic model.
So $\bH_{\rm sec}$ and $\bH_{\rm fer}$ have the same eigenvalues, and as far as the energies are concerned $\bH=\bH_{\rm prim}+\bH_{\rm fer}$:
\begin{equation}
    Z(\beta)=\frac{{\rm Tr}_{(N^r)}\,{\rm e}^{-\beta\bH_{\rm fer}}}{(2\sinh\beta)^{n_p}}\,.
    \label{eq:Z-closed}
\end{equation}
\noindent Each factor $1/(2\sinh\beta)$ is one free meson, and the numerator is the fermionic model, ${\rm Tr}_{(N^r)}\,{\rm e}^{-\beta\bH_{\rm fer}}={\rm e}^{\beta Nr}\,s({\rm e}^{-2\beta})$.
The zero-point energies add up as they should: $n_p$ from the mesons and $-Nr$ from the fermions make $fN$, the zero-point energy of the quarks.

The formula has a symmetry.
Exchanging particles and holes changes the sign of $\bH_{\rm fer}$, so its spectrum is symmetric about zero, and therefore $Z(-\beta)=(-1)^{n_p}Z(\beta)$ \cite{Basar:2014jua,McGady:2017rzv}.
Since only positive $\beta$ is physical, this is a property of the function $Z(\beta)$, and its content is the following.
At high temperature $\log Z$ contains only even powers of $\beta$, apart from the logarithm.
And the number of states of energy $E=fN+2n$ is a polynomial in $E$ in which every other power is absent,
\begin{equation}
    d(E)=\frac{n_s}{(n_p-1)!}\Big(\frac E2\Big)^{n_p-1}\Big(1+O\big(E^{-2}\big)\Big)\,,\qquad d(-E)=(-1)^{n_p-1}\,d(E)\,,
    \label{eq:dE}
\end{equation}
so that its leading growth has no correction of order $1/E$.
Both statements hold only if the zero-point energy $fN$ is included in $E$: it is the natural origin of the energy.\footnote{Geometrically,
$fN$ is the degree of the canonical bundle of $Y=\mathbb P(\cV_N)$, $K_Y=\mathcal O(-fN)$ \cite{Bruns:1988dr}; the zero-point energy is the half-form correction of geometric quantization, and $E\to-E$ is Serre duality.
For $f<N$, where the color singlets are free, the symmetry holds only up to a factor, $Z(-\beta)=(-1)^{f^2}{\rm e}^{2f(N-f)\beta}Z(\beta)$.}

\subsection{Mean and spread of the energies}
\label{subsec:secondary-energy-character}

How are the energies of the $n_s$ secondary invariants distributed?
Count each secondary invariant once.
By the duality this is the average over the multiplet $(N^r)$, $\langle A\rangle={\rm Tr}_{(N^r)}A/n_s$.

The mean is fixed by the symmetry of the spectrum: $\langle\bH_{\rm fer}\rangle=0$.
An average secondary invariant has the degree $Nr/2$, half the largest one.

The spread is fixed by group theory.
For a generator of $U(2r)$ with vanishing trace, such as $\bH_{\rm fer}$, the mean square over an irreducible multiplet is determined by the quadratic Casimir $C_2$ of the multiplet:
\begin{equation}
    \langle\bH_{\rm fer}^2\rangle=\frac{2\,C_2(N^r)}{(2r)^2-1}\,\tr I_{r,r}^2=\frac{Nr^2(N+2r)}{4r^2-1}\,,
    \label{eq:thermo-energy-moments}
\end{equation}
with $C_2(N^r)=Nr(N+2r)/4$ in the normalization $\tr T_aT_b=\frac12\delta_{ab}$ of the generators in the fundamental representation, and $\tr I_{r,r}^2=2r$.
For $(f,N)=(3,1)$, where $s(t)=1+4t+t^2$, the six energies are $-2,0,0,0,0,2$, and indeed $\langle\bH_{\rm fer}^2\rangle=\frac43$.
The result is exact at finite $N$, and no secondary invariant had to be constructed.

These two numbers control the partition function at high temperature.
Expanding \eqref{eq:Z-closed} for small $\beta$,
\begin{equation}
    \log Z=-n_p\log2\beta+\log n_s+\Big(\frac12\,\langle\bH_{\rm fer}^2\rangle-\frac{n_p}6\Big)\beta^2+O(\beta^4)\,.
    \label{eq:logZ-highT}
\end{equation}
The first two terms are the high-temperature limit \eqref{eq:high-T}: $n_p$ oscillators, each giving $1/(2\beta)$ as in equipartition, together with an internal system of $n_s$ states of the same energy.
The $\beta^2$ term is the first correction, and it has two sources:
$-n_p/6$ because the levels of the mesons are discrete, and $\frac12\langle\bH_{\rm fer}^2\rangle$ because the internal states do not all have the same energy. (The two cancel for $r=1$.)

\subsection{Large \texorpdfstring{$N$}{N}: from mesons to quarks}
\label{sec:secondary-largeN}

Let $N$ and $r$ both be large, with a fixed ratio
\begin{equation}
    \rho=\frac rN\,.
\end{equation}
The number of flavors $f=(1+\rho)N$ is then large as well.
In this limit the internal system is large, and it has a phase transition.

There are many secondary invariants, and nearly all have the same energy.
Their number follows from $n_s=\prod_{i,j=1}^r(N+i+j-1)/(i+j-1)$, whose logarithm becomes an integral:
\begin{equation}
\begin{gathered}
    \log n_s\simeq N^2\,\varphi(\rho)\,,\\
    \varphi(\rho)=\tfrac12(1+2\rho)^2\log(1+2\rho)-(1+\rho)^2\log(1+\rho)-\rho^2\log\rho-2\rho^2\log2\,.
\end{gathered}
    \label{eq:thermo-entropy-asympt}
\end{equation}
Measured from the lowest one, a secondary invariant of degree $k$ has the energy $2k$.
By section~\ref{subsec:secondary-energy-character} the average of $2k$ is $Nr=\rho N^2$, and its spread is $\langle\bH_{\rm fer}^2\rangle^{1/2}\simeq\frac N2\sqrt{1+2\rho}$, smaller by a factor of order $N$.
So almost all secondary invariants have an energy close to $\rho N^2$.

Can so many heavy states matter?
Each of them is suppressed by the factor ${\rm e}^{-\beta\rho N^2}$, but there are ${\rm e}^{N^2\varphi(\rho)}$ of them.
Together they weigh ${\rm e}^{N^2(\varphi(\rho)-\beta\rho)}$ against the lowest one, which is large for $T>\rho/\varphi(\rho)$ and small for $T<\rho/\varphi(\rho)$.
This competition between the number of the states and their energy is the reason for a transition.
The value of its temperature, however, is not right: the estimate ignores the few secondary invariants of low energy, which the Boltzmann factor favors.
The exact sum is needed, and the fermionic model gives it.

\begin{figure}[t]
\centering
\definecolor{seqA}{HTML}{84B9F3}\definecolor{seqB}{HTML}{257DE0}\definecolor{seqC}{HTML}{0E3D7E}
\begin{tikzpicture}
\begin{axis}[name=pd,width=6.4cm,height=5.3cm,xlabel={$\rho=r/N$},ylabel={$T$},xmin=0,xmax=3,ymin=0,ymax=3,
  axis lines=left,tick label style={font=\footnotesize},label style={font=\small},title={\small (a)},title style={yshift=-4pt}]
\addplot[black,thick,domain=0.16:3,samples=80]{1/ln(1+2*x)};
\node[font=\footnotesize,align=center] at (axis cs:1.85,1.85){$2fN-N^2$\\quark oscillators};
\node[font=\footnotesize] at (axis cs:1.1,0.33){$f^2$ mesons};
\node[font=\footnotesize,anchor=south west] at (axis cs:2.3,0.6){$T_c$};
\end{axis}
\begin{axis}[at={(pd.outer south east)},anchor=outer south west,xshift=4mm,width=7.6cm,height=5.3cm,
  xlabel={$T$},ylabel={$N^{-2}\log(Z_N/Z_\infty)$},xmin=0.6,xmax=1.5,ymin=-0.028,ymax=0.0105,ytick={0,-0.01,-0.02},
  axis lines=left,tick label style={font=\footnotesize},label style={font=\small},title={\small (b)},title style={yshift=-4pt},
  scaled y ticks=false,y tick label style={/pgf/number format/fixed,/pgf/number format/precision=2},
  extra x ticks={0.9102},extra x tick labels={$T_c$},extra x tick style={tick label style={font=\footnotesize}},
  legend style={font=\footnotesize,draw=none,fill=none,at={(0.40,0.04)},anchor=south west},legend cell align=left]
\draw[black!55,densely dotted] (axis cs:0.9102,-0.028)--(axis cs:0.9102,0.0105);
\addplot[seqA,very thick,densely dotted] coordinates{(0.60,-0.000000) (0.65,-0.000000) (0.70,-0.000001) (0.75,-0.000006) (0.80,-0.000025) (0.85,-0.000081) (0.90,-0.000217) (0.95,-0.000494) (1.00,-0.000982) (1.05,-0.001753) (1.10,-0.002867) (1.15,-0.004368) (1.20,-0.006280) (1.25,-0.008616) (1.30,-0.011372) (1.35,-0.014539) (1.40,-0.018100) (1.45,-0.022034) (1.50,-0.026318)};\addlegendentry{$N=10$}
\addplot[seqB,thick,dashed] coordinates{(0.60,-0.000000) (0.65,-0.000000) (0.70,-0.000000) (0.75,-0.000000) (0.80,-0.000001) (0.85,-0.000011) (0.90,-0.000053) (0.95,-0.000184) (1.00,-0.000493) (1.05,-0.001078) (1.10,-0.002020) (1.15,-0.003371) (1.20,-0.005160) (1.25,-0.007394) (1.30,-0.010068) (1.35,-0.013167) (1.40,-0.016672) (1.45,-0.020559) (1.50,-0.024804)};\addlegendentry{$N=20$}
\addplot[seqC,thick,dashdotted] coordinates{(0.60,-0.000000) (0.65,-0.000000) (0.70,-0.000000) (0.75,-0.000000) (0.80,-0.000000) (0.85,-0.000001) (0.90,-0.000012) (0.95,-0.000079) (1.00,-0.000306) (1.05,-0.000815) (1.10,-0.001698) (1.15,-0.003007) (1.20,-0.004764) (1.25,-0.006973) (1.30,-0.009628) (1.35,-0.012712) (1.40,-0.016203) (1.45,-0.020079) (1.50,-0.024315)};\addlegendentry{$N=40$}
\addplot[black,thick] coordinates{(0.600,0.000000) (0.610,0.000000) (0.620,0.000000) (0.630,0.000000) (0.640,0.000000) (0.650,0.000000) (0.660,0.000000) (0.670,0.000000) (0.680,0.000000) (0.690,0.000000) (0.700,0.000000) (0.710,0.000000) (0.720,0.000000) (0.730,0.000000) (0.740,0.000000) (0.750,0.000000) (0.760,0.000000) (0.770,0.000000) (0.780,0.000000) (0.790,0.000000) (0.800,0.000000) (0.810,0.000000) (0.820,0.000000) (0.830,0.000000) (0.840,0.000000) (0.850,0.000000) (0.860,0.000000) (0.870,0.000000) (0.880,0.000000) (0.890,0.000000) (0.900,0.000000) (0.910,0.000000) (0.920,-0.000000) (0.930,-0.000002) (0.940,-0.000008) (0.950,-0.000019) (0.960,-0.000037) (0.970,-0.000062) (0.980,-0.000097) (0.990,-0.000142) (1.000,-0.000198) (1.010,-0.000266) (1.020,-0.000347) (1.030,-0.000442) (1.040,-0.000552) (1.050,-0.000676) (1.060,-0.000816) (1.070,-0.000972) (1.080,-0.001145) (1.090,-0.001334) (1.100,-0.001540) (1.110,-0.001763) (1.120,-0.002004) (1.130,-0.002263) (1.140,-0.002540) (1.150,-0.002835) (1.160,-0.003148) (1.170,-0.003479) (1.180,-0.003828) (1.190,-0.004196) (1.200,-0.004582) (1.210,-0.004986) (1.220,-0.005409) (1.230,-0.005849) (1.240,-0.006308) (1.250,-0.006784) (1.260,-0.007279) (1.270,-0.007791) (1.280,-0.008321) (1.290,-0.008868) (1.300,-0.009433) (1.310,-0.010015) (1.320,-0.010614) (1.330,-0.011230) (1.340,-0.011862) (1.350,-0.012511) (1.360,-0.013177) (1.370,-0.013859) (1.380,-0.014556) (1.390,-0.015270) (1.400,-0.015999) (1.410,-0.016743) (1.420,-0.017503) (1.430,-0.018278) (1.440,-0.019067) (1.450,-0.019871) (1.460,-0.020690) (1.470,-0.021522) (1.480,-0.022369) (1.490,-0.023230) (1.500,-0.024104)};\addlegendentry{$N=\infty$}
\node[font=\footnotesize,anchor=north,align=center] at (axis cs:0.755,0.0102){$Z_N=Z_\infty$\\$f^2$ mesons};
\node[font=\footnotesize,anchor=north,align=center] at (axis cs:1.205,0.0102){$Z_N<Z_\infty$\\quark oscillators};
\end{axis}
\end{tikzpicture}
\caption{(a) The two phases of the color singlets at large $N$, with the critical temperature \eqref{eq:beta-c} as a function of $\rho=r/N$.
(b) The transition at $\rho=1$, seen in the ratio of $Z_N$ to the partition function $Z_\infty$ of $f^2$ free mesons, the low-temperature expression in \eqref{eq:two-phases}:
the exact $N^{-2}\log(Z_N/Z_\infty)$ for $r=N=10,20,40$, from the determinant form of the color integral, and its large-$N$ limit from \eqref{eq:qc-general}.
The ratio is one below $T_c=1/\log3$ and decreases as $(T-T_c)^3$ just above it.}
\label{fig:transition}
\end{figure}
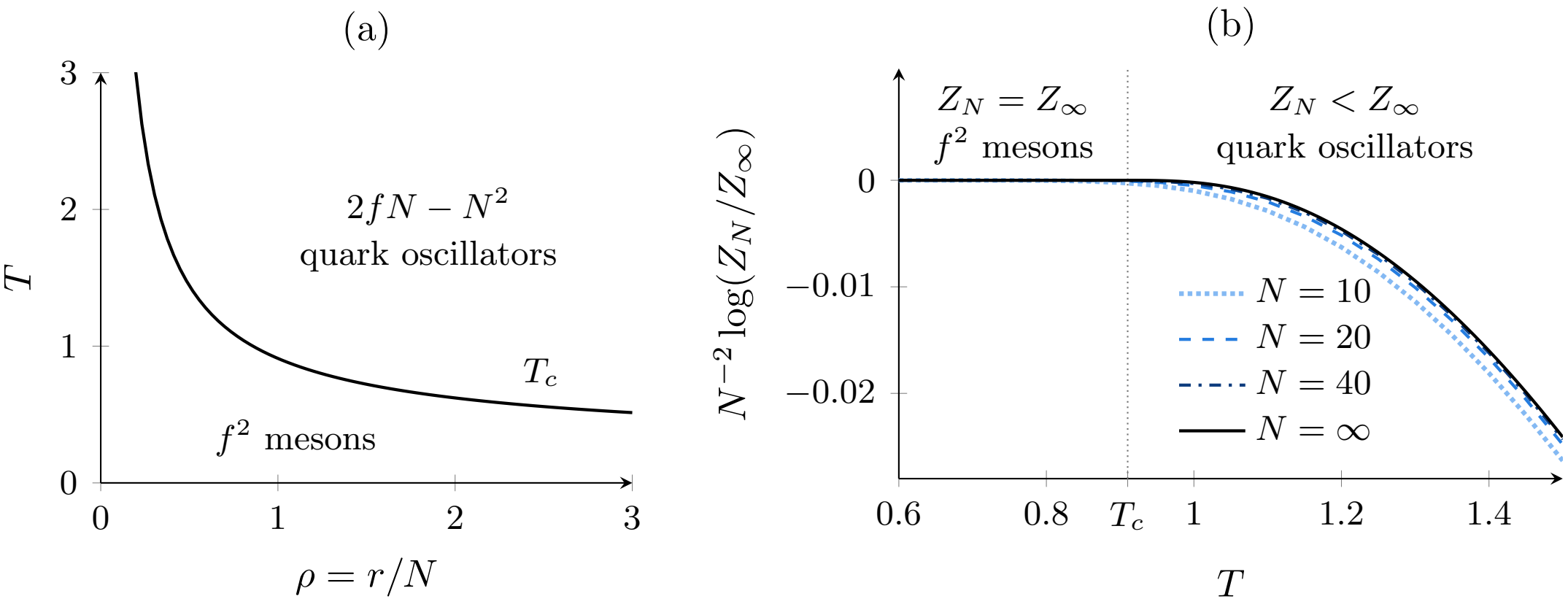

At large $N$ the color integral \eqref{eq:Z-fer} of the fermionic model is the symmetric $E$-model studied in~\cite{Santilli:2020}, where its free energy was obtained
in both phases. We reproduce the result by a saddle-point computation for the eigenvalues of the color rotation (appendix~\ref{app:thermo}), fixing the normalization from the number $n_s$ of secondary invariants, and have checked it against the exact integral for $N$ up to 40 (figure~\ref{fig:transition}b). The result is
\begin{equation}
    \lim_{N\to\infty}\frac{1}{N^2}\log{\rm Tr}_{(N^r)}\,{\rm e}^{-\beta\bH_{\rm fer}}=
    \begin{cases}
    \rho\,\beta-\rho^2\log\big(1-{\rm e}^{-2\beta}\big)\,,&\beta\ge\beta_c\,,\\[4pt]
    \varphi(\rho)+(1+2\rho)\log\cosh\dfrac\beta2\,,&\beta\le\beta_c\,,
    \end{cases}
    \label{eq:qc-general}
\end{equation}
with the critical temperature $T_c=1/\beta_c$ given by
\begin{equation}
    {\rm e}^{-\beta_c}=\frac{1}{1+2\rho}=\frac{N}{2f-N}\,.
    \label{eq:beta-c}
\end{equation}
It is of order one, and it is not the estimate $\rho/\varphi(\rho)$.

The two phases are easy to recognize in the full partition function \eqref{eq:Z-closed}. With $N^2(1+2\rho)=n_p$, and to leading order in $N^2$ in the exponent,
\begin{equation}
    Z\simeq\frac{{\rm e}^{-\beta fN}}{\big(1-{\rm e}^{-2\beta}\big)^{f^2}}\quad(T<T_c)\,,\qquad\qquad
    Z\simeq\frac{n_s}{\big(4\sinh\frac\beta2\big)^{n_p}}\quad(T>T_c)\,.
    \label{eq:two-phases}
\end{equation}
Below $T_c$ this is a gas of mesons: $f^2$ oscillators of energy 2, on the vacuum of energy $fN$. The secondary invariants supply the contribution of the $r^2=f^2-n_p$ mesons that are not primary invariants, and the finite number of colors is not felt at leading order. Above $T_c$ the secondary invariants play a different role: their partition function supplies precisely the factor that converts the thermodynamics of the $n_p$ meson oscillators into that of $n_p$ oscillators of energy 1. The energy and the specific heat are thus those of a gas of quarks: $n_p=2fN-N^2$ oscillators, each with its zero-point energy $1/2$. Their number is that of the quark and antiquark oscillators less the $N^2$ degrees of freedom removed by the color reduction. In this thermodynamic sense the transition is the analog of the deconfinement transition of free gauge theories on a sphere \cite{Sundborg:1999ue,Aharony:2003sx,Schnitzer:2004qt}, here without gluons: the mesons give way to their constituents (figure~\ref{fig:transition}a).
The number of states is not that of free quarks: it is smaller by the temperature-independent factor $n_s/2^{n_p}$, and the energies of the color singlets are still $fN+2n$.
In this phase the internal system has the energy $\langle\bH_{\rm fer}\rangle_\beta=-\frac{n_p}2\tanh\frac\beta2$,
which rises to zero, where half of the fermionic oscillators are filled, at infinite temperature.

The transition is a gentle one.
The free energy, the energy and the specific heat are continuous at $T_c$; only the slope of the specific heat jumps.
Such a transition is said to be of third order.
To see it, compare $Z$ with the gas of mesons at every temperature.
Let $Z_\infty={\rm e}^{-\beta fN}/(1-{\rm e}^{-2\beta})^{f^2}$ be the partition function of $f^2$ free mesons, the first expression in \eqref{eq:two-phases} used at all temperatures, and write $Z_N$ for $Z$.
Then $Z_N/Z_\infty=(1-t)^{r^2}s(t)$.
Below $T_c$ the ratio is one, up to exponentially small corrections; above $T_c$ it is smaller than one, because the relations remove states (figure~\ref{fig:transition}b).
Just above $T_c$,
\begin{equation}
    \log\frac{Z_N}{Z_\infty}\simeq-N^2\,\frac{(1+2\rho)^2}{24\,\rho\,(1+\rho)}\,(\beta_c-\beta)^3\,.
    \label{eq:third-order}
\end{equation}

What happens at $T_c$ can be seen in the color integral \eqref{eq:Z-fer}.
The eigenvalues ${\rm e}^{\ii\theta}$ of the color rotation $g$ repel each other, and so tend to spread evenly over the circle.
The fermions weigh them by $|1+q\,{\rm e}^{\ii\theta}|^{2r}$, which is smallest at $\theta=\pi$, and so push them away from there.
At low temperature the repulsion wins and the eigenvalues cover the whole circle.
As the temperature rises their density at $\theta=\pi$ decreases; it reaches zero at $T_c$, and above $T_c$ an empty arc opens around $\theta=\pi$.
This is how the transition of Gross, Witten and Wadia happens \cite{Gross:1980he,Wadia:1980cp}.
Their model, which comes from lattice gauge theory in two dimensions, is the simplest integral of this kind:
the eigenvalues of a unitary matrix are weighed by ${\rm e}^{cN\cos\theta}$, and the empty arc opens, in a third-order transition, when the constant $c$ exceeds one.
Our weight reduces to theirs when there are many flavors and few quanta: for $r\gg N$ and small $q$, $|1+q\,{\rm e}^{\ii\theta}|^{2r}\simeq{\rm e}^{2rq\cos\theta}$,
so that $c=2rq/N$, and their critical point $c=1$ is the limit $r\gg N$ of \eqref{eq:beta-c}.

The transition has been met before, in two forms.
In gauge theory, free theories on a sphere with $N_f$ fundamental fields and $N_f/N$ fixed have a third-order deconfinement transition \cite{Skagerstam:1983gv,Schnitzer:2004qt};
it was found by keeping only the leading term of the weight, which, for our integral, we find to be the limit just described.
In probability, draw a Young diagram $\lambda$ with at most $r$ rows with probability proportional to $({\rm dim}_{U(r)}\lambda)^2\,t^{|\lambda|}$, the terms of \eqref{eq:Zfer-sum} without the bound on the columns.
Then $Z_N/Z_\infty$ is the probability that its first row is at most $N$.
The critical point \eqref{eq:beta-c} is where the typical length of the first row reaches $N$,
and the cubic behavior in \eqref{eq:third-order} agrees with the left-tail asymptotics of the Tracy--Widom law governing its fluctuations \cite{Johansson:2000sf,Majumdar:2014ms}.
The same probability governs the giant graviton expansion, to which we return in a sequel.
The free energy in both phases was obtained in \cite{Santilli:2020}. Our construction gives a physical interpretation of this result in terms of the secondary invariants: their fermionic realization explains how mesonic thermodynamics gives way to quark-like thermodynamics across the transition.

Finally, the ratio $\rho$ can be taken to either end.
For $\rho\to0$, that is, $1\ll r\ll N$, the internal system is comparatively small, $\log n_s\simeq r^2\big[\log\frac Nr+\frac32-2\log2\big]$, and the transition moves to high temperature, $T_c\simeq N/(2r)$.
In this corner the free energy can also be found in a second way, from an integral over the Grassmannian $Gr(r,2r)$ of section~\ref{sec:u2r}, and the two results agree (appendix~\ref{app:thermo}).
For $\rho\to\infty$, that is, $r\gg N$, the color constraint becomes negligible:
$\log n_s\simeq2Nr\log2$ and the spread $\sqrt{Nr/2}$ are those of $2Nr$ free fermionic oscillators, and $T_c\simeq1/\log(2r/N)$ decreases only slowly.

\section{Summary and discussion}
\label{sec:discussion}

The color singlets of $N$ colors and $f$ flavors have the Hilbert series
\begin{equation}
    {\rm H}(t)=\frac{s(t)}{(1-t)^{n_p}}\,,\qquad n_p=N(2f-N)\,,\qquad s(1)=n_s\,:
\end{equation}
$n_p$ free mesons times a finite system of $n_s$ states.
The number $n_p$ is the dimension of the classical phase space, the cone of matrices of rank at most $N$;
$n_s$ is the number of its sheets over the primary invariants, or the volume of its unit ball in units of that of $\CC^{n_p}$ \eqref{eq:ns-ball};
and $s(t)$ is the partition function of the same $N$ colors with $r=f-N$ fermionic flavors, a character of $U(2r)$.
Two lessons stand out.
Finite $N$ is a shape of phase space: it restricts $\CC^{f^2}$ to a cone, as the mass shell restricts the four-momenta to the light cone.
And finite $N$ is fermionic, at the level of the spectrum: the relations among the bosons are traded for the exclusion principle of fermions,
and the number of colors turns from a bound on the rank into a level.
The fermions also reveal the role of the secondary invariants in the thermodynamics. At large $N$ they restore the thermodynamics of $f^2$ free mesons below a third-order transition, and convert mesonic thermodynamics into that of $2fN-N^2$ effective quark oscillators above it, with the normalization of the partition function determined by $n_s$ (section~\ref{sec:secondary-largeN}).

\label{sec:field-theory}
Vector models are dual to higher-spin gravity in AdS \cite{Vasiliev:2003ev,Sezgin:2002rt,Klebanov:2002ja,Giombi:2012ms}.
Collective field theory rewrites them in terms of bilocal color singlets \cite{Jevicki:1979mb,Das:2003vw,deMelloKoch:2010wdf};
with $K$ modes the bilocal field is a $K\times K$ matrix of rank at most $N$,
and imposing this bound gives the finite-$N$ Hilbert space \cite{deMelloKoch:2026dfo,Ahn:2026fop}.
Our model is the case of $K=f$ modes of equal energy, worked out completely.

On $S^{d-1}$ the flavors are the modes of the field, and at temperature $T$ about $f_{\rm eff}\sim T^{d-1}$ of them are excited.
For $f_{\rm eff}<N$ the mesons are free and $\log Z\sim f_{\rm eff}^{\,2}$, as for a gas of higher-spin fields;
for $f_{\rm eff}>N$ the phase space is the cone, with $n_p\simeq2Nf_{\rm eff}$, and $\log Z\sim N f_{\rm eff}$, as for $N$ free fields.
The change at $f_{\rm eff}\sim N$ is the transition of \cite{Shenker:2011zf}.
This cut-off at $f_{\rm eff}$ is a heuristic, since the modes have different energies and our duality assumes equal ones;
for the oscillator model, where all the modes have the same energy, the two regimes are the two phases \eqref{eq:two-phases}, with $f^2$ and $2fN-N^2$ oscillators, and the free energy is known in closed form at large $N$.

The fermions suggest how to think of the phase beyond the transition.
Below $N$ quanta all the $f^2$ mesons are free, since $s(t)=(1-t)^{-r^2}+O(t^{N+1})$ (section~\ref{sec:degree}).
So finite $N$ does not remove the $r^2$ directions normal to the cone: as far as counting goes, it curls them up into the Grassmannian $Gr(r,2r)$, whose size is $N$ (section~\ref{sec:u2r}).
In the collective theory $1/N$ is the coupling, and the phase space of the fermionic bilocals is a compact K\"ahler space quantized at level $N$ \cite{deMelloKoch:2026dfo}.
The internal system then has finitely many states, but no order of the $1/N$ expansion can show it: up to $N$ quanta, $s(t)$ is the same as $(1-t)^{-r^2}$, the count for $r^2$ free mesons.
The bound is felt only above $N$ quanta, with a weight of order ${\rm e}^{-2\beta N}$: it is a non-perturbative effect, in the spirit of the stringy exclusion principle \cite{Maldacena:1998bw}.
Whether this compact space, or a sheet of the cone, has a meaning in the bulk remains open;
a related construction for matrix models is \cite{Budzik:2026ggq}.

\label{sec:susy-gg}
The cone $\cV_N$ is the mesonic moduli space of supersymmetric QCD \cite{Seiberg:1994pq,Gray:2008yu}, and ${\rm H}(t)$ counts its chiral operators.
The standard readings of such a Hilbert series \cite{Benvenuti:2006qr,Martelli:2006yb}, the order of the pole as a dimension, a palindromic numerator as a Calabi--Yau condition and the leading coefficient as a volume,
acquire here a second meaning: free mesons, the particle--hole symmetry of the fermions, and the number of sheets, the dimension of a $U(2r)$ multiplet.
In sequels we relate the duality to Aharony duality \cite{Aharony:1997bx}, which unlike ours exchanges $N$ colors with $f-N$ at a fixed number of flavors,
and show that the giant graviton expansion of the vector model is governed by the same fermions:
its $k$-th term contains $k$ giant gravitons that behave as fermions with $f-N$ states, so it stops after $f-N$ terms.
In matrix models the trace relations decide which BPS states survive at finite $N$ and which are fortuitous;
secondary invariants have been proposed to mark non-perturbative sectors \cite{deMelloKoch:2026sec,deMelloKoch:2026hgr},
and fortuitous states appear in vector models too \cite{deMelloKoch:2025cec}.
Our results suggest that, at least for vector models, the states that the finite-$N$ relations leave beyond $n_p$ free mesons are counted by the color singlets of free fermions.
These fermions are not the free fermions of the half-BPS sector of matrix models \cite{Corley:2001zk,Berenstein:2004kk}, which are the $N$ eigenvalues of a matrix: here the fermions are quarks, and $N$ is the number of their colors.

\label{sec:real-quaternionic}
The duality is a zero-mode analog of level--rank duality \cite{Naculich:1990pa,Hsin:2016blu}:
the same $N$ bounds the rows of the bosonic diagrams and the columns of the fermionic ones.
Several questions remain open.
The duality equates numbers of states, not states; a construction of the secondary invariants that makes $U(2r)$ manifest would turn it into a duality of states.
Real and quaternionic quarks, with color groups $O(N)$ and $Sp(N)$ and dual groups $Sp(2f,\mathbb R)$ and $O^*(2f)$, can be treated by the same methods.
Finally, the field theory limit, with infinitely many fermionic flavors, should have a meaning in higher-spin gravity,
and the duality may extend to vector models coupled to Chern--Simons theory at finite level, where transitions of the Gross--Witten--Wadia type and their behavior under level--rank duality are known \cite{Jain:2013py}.

\acknowledgments
This work was supported by the Brain Pool program (RS-2025-25457100) and the Individual Basic Research program (RS-2025-00564305) of the National Research Foundation of Korea (NRF), funded by the Ministry of Science and ICT (MSIT).
J.Y. was supported by the National Research Foundation of Korea (NRF) grant funded by the Korean government (MSIT) (RS-2022-NR069038).

\appendix
\section{The Bernstein degree from Young diagrams}
\label{app:selberg}
Weyl's dimension formula \cite{Fulton:1991rt},
\begin{equation}
    {\rm dim}_{U(f)}\ell=\prod_{1\le i<j\le f}\frac{\ell_i-\ell_j+j-i}{j-i}\,,
    \qquad \ell_{N+1}=\cdots=\ell_f=0\,,
    \label{eq:weyl-dim}
\end{equation}
gives for large rows
\begin{equation}
    {\rm dim}_{U(f)}\ell\simeq\prod_{i<j\le N}\frac{\ell_i-\ell_j}{j-i}\prod_{i=1}^N\frac{(N-i)!}{(f-i)!}\,\ell_i^{\,r}\,,
\end{equation}
so the constant in \eqref{eq:GK-integral} is $K_{f,N}=\prod_{i=1}^N\big((f-i)!\big)^{-2}$, using $\prod_{i<j\le N}(j-i)=\prod_i(N-i)!$.
Let $V(s)$ be the integral of $\prod_{i<j}(x_i-x_j)^2\prod_ix_i^{2r}$ over $x_i\ge0$, $\sum_ix_i\le s$, without ordering.
It is homogeneous, $V(s)=s^{n_p}V(1)$, so
\begin{equation}
\begin{aligned}
    n_p!\,V(1)&=\int_0^\infty{\rm e}^{-s}\,\dd V(s)
    =\int_{x_i\ge0}\dd^Nx\;{\rm e}^{-\sum_ix_i}\prod_{i<j}(x_i-x_j)^2\prod_ix_i^{\,2r}\\
    &=\prod_{j=0}^{N-1}(2r+j)!\,(j+1)!\,,
\end{aligned}
\end{equation}
the Laguerre case of Selberg's integral \cite{Mehta:2004rm}.
With $\Deg\Hs=n_p!\,K_{f,N}\,V(1)/N!$ and $j=N-i$ this is \eqref{eq:Deg}; for $N=1$ it is $\binom{2f-2}{f-1}$.

In the language of section~\ref{sec:vol-sheets} this is a Bohr--Sommerfeld count.
The rows $\ell_i$ are the quantized actions $\gamma_i$, the eigenvalues of $\bG$;
at fixed $\gamma$, $\bA$ and $-\bB$ each run over the $U(f)$ coadjoint orbit ${\cal O}_\gamma$ with eigenvalues $(\gamma_1,\dots,\gamma_N,0,\dots,0)$,
whose volume ${\rm vol}\,{\cal O}_\gamma/(2\pi)^{d_\gamma/2}$, with $d_\gamma=n_p-N$, is ${\rm dim}_{U(f)}\ell$ up to relative corrections of order $1/\ell$.
So the integral \eqref{eq:GK-integral} is the volume of the ball $B_n$ of \eqref{eq:ball-shell-orbit}.

\section{Other color sectors and other orbits}
\label{app:sectors}
\paragraph{Other color sectors.}
The seesaw of section~\ref{sec:seesaw} extends to the other color multiplets.
The lowest states, annihilated by all $\bCb^j_i$, have color indices forming a traceless tensor,
with the symmetry $\ell$ of the quarks and $\tilde\ell$ of the antiquarks.
It is an irreducible multiplet $[\ell\oslash\tilde\ell]_{U(N)}$, with highest weight
\begin{equation}
    (\ell_1,\ell_2,\dots,0,\dots,0,\dots,-\tilde\ell_2,-\tilde\ell_1)\,,
    \label{eq:lm-weight}
\end{equation}
which exists if $\ell$ and $\tilde\ell$ have at most $N$ rows together.
The correspondence \eqref{eq:howe} pairs it with the lowest weight representation of $U(f,f)$ built on the $U(f)\times U(f)$ multiplet $(\ell,\tilde\ell)$,
\begin{equation}
    {\cal D}_{U(f,f)}\Big([\ell,\tfrac N2]_{U(f)}\otimes\overline{[\tilde\ell,\tfrac N2]}_{U(f)}\Big)
    \quad\longleftrightarrow\quad
    [\ell\oslash\tilde\ell]_{U(N)}\,,
    \label{eq:dp-correspondence}
\end{equation}
where $[\ell,\frac N2]$ is $\ell$ shifted by $\frac N2$; the color singlets are $\ell=\tilde\ell=\varnothing$.
The extra diagrams do not change the growth of the number of states with $n$, so the GK dimension is the same, and the Bernstein degree is multiplied by the dimension of the color multiplet \cite{Nishiyama:2001bd}: for $N\le f$
\begin{equation}
    \GK=N\,(2f-N)\,,\qquad
    \Deg={\rm dim}_{U(N)}[\ell\oslash\tilde\ell]\;\times
    \prod_{i=1}^N\frac{(N-i)!\,(2f-N-i)!}{\big((f-i)!\big)^2}\,,
    \label{eq:Deg-other}
\end{equation}
Heuristically, as $q\to1$ the color integral localizes at $g=1$, where the character is the dimension.
All these representations have the associated variety $\cV_N$ \cite{Vogan:1991av}.
Classically, fixing $\bJ$ to a non-zero $\phi$ instead of $0$ gives a coadjoint orbit $\bJ^{-1}(\phi)/U(N)_\phi$ of $U(f,f)$ that is not a cone;
for $\bJ=k\,1_N$, for instance, $\bM^2=k\,\bM$.
Its asymptotic cone is ${\cal O}_N$, which is why the GK dimension and the associated variety do not change.

\paragraph{The chain of nilpotent orbits.}
\label{sec:chain}
The holomorphic nilpotent orbits of $U(f,f)$ form a chain,
\begin{equation}
    \{0\}={\cal O}_0\;\subset\;\overline{{\cal O}_1}\;\subset\;\cdots\;\subset\;\overline{{\cal O}_f}\,,
    \qquad
    \dim_\RR{\cal O}_k=2k\,(2f-k)\,,
    \label{eq:orbit-chain}
\end{equation}
where the closure $\overline{{\cal O}_k}$ is obtained by letting the rank drop.
A matrix with $\bM^2=0$ in $2f$ dimensions has rank at most $f$,
so for $N\ge f$ the constraint $\bJ=0$ gives ${\cal O}_f$, all $f\times f$ matrices $\bC$: the mesons are free.
In the holomorphic coordinates the matrices of rank $k$ form a single orbit of $GL(f)\times GL(f)$, with closure $\cV_k$,
so $\cV_1\subset\cdots\subset\cV_f$, and $\cV_{N-1}$ is the singular locus of $\cV_N$.
Quantum mechanically the seesaw between $(U(N),U(f,f))$ and $(U(k)\times U(N-k),U(f,f)\times U(f,f))$
gives a map $\Hs_N\to\Hs_k$, the restriction of the polynomials in $\bC$ to $\cV_k$;
it is onto, and its kernel consists of the multiplets $\ell\otimes\bar\ell$ with more than $k$ rows.

\section{The binomial primary invariants}
\label{app:sop}
We show that every non-zero matrix of the space $L$ of \eqref{eq:binomial-L} has rank larger than $N$.
Write a matrix as $A(\zeta,\eta)=\sum_{i,j}A_{ij}\zeta^i\eta^j$.
A shift of both indices is a multiplication by $\zeta\eta$, so
\begin{equation}
    L=\big\{(1+\zeta\eta)^N\,W(\zeta,\eta)\big\}\,,
    \label{eq:L-polynomial}
\end{equation}
with $W$ of degree at most $r-1$ in each variable, and $\dim L=r^2$.
The rows of $A$ span the polynomials $A(\zeta_0,\eta)$, $\zeta_0\in\CC$.
For $W\ne0$ and generic $\zeta_0$, $A(\zeta_0,\eta)$ is non-zero and has a zero of order $N$ at the generic point $\eta=-1/\zeta_0$.
A space of polynomials of dimension $m$ contains no non-zero polynomial with a zero of order $m$ at a generic point, since the Wronskian of a basis vanishes only at finitely many points.
So the rank is at least $N+1$, which is \eqref{eq:sop}.
The binomial weights make the $N$ zeros coincide:
with unit weights and $r\ge2$, $W=1-\zeta\eta$ would give $A=1-(\zeta\eta)^{N+1}$, a matrix of rank two.

\section{Proofs of the boson--fermion duality}
\label{app:det-proof}
This appendix collects three complements to section~\ref{sec:bf}.
The first fills in the steps of the proof of section~\ref{sec:proof}.
The second proves the duality again, by continuing the number of flavors from $f$ to $-r$, which is the precise form of the statement that fermions are bosons with a negative number of flavors.
The third shows that every fermionic color singlet is obtained from the filled Fermi sea by removing fermionic mesons, as used in section~\ref{sec:observation}.

\paragraph{The eigenvalue proof.}
On the unit circle $|\Delta(z)|^2=\Delta(z)\Delta(z^{-1})$, and Weyl's integration formula \cite{Mehta:2004rm} gives \eqref{eq:slater-form}.
With $\Delta(z)=\det[\phi_m(z_a)]$, Andr\'eief's identity \cite{Forrester:2010lg} turns it into
\begin{equation}
    \det_{1\le m,n\le N}\oint\frac{\dd z}{2\pi\ii\,z}\;\phi_m(z)\,\phi_n(z^{-1})\,F(z)\,.
\end{equation}
Replacing $\phi_m(z)=z^{m-1}$ by $(1\mp q\,z)^{m-1}$ only multiplies the determinant by the leading coefficients $(\mp q)^{m-1}$ of the rows and of the columns, $q^{N(N-1)}$ in all, which is the prefactor of \eqref{eq:H-det}.
The M\"obius map
\begin{equation}
\begin{gathered}
    z=\frac{w+q}{1+q\,w}\,,\qquad
    1-q\,z=\frac{1-t}{1+q\,w}\,,\qquad
    1-\frac qz=\frac{(1-t)\,w}{w+q}\,,\\
    \frac{\dd z}{z}=\frac{(1-t)\,\dd w}{(1+q\,w)(w+q)}
\end{gathered}
\end{equation}
gives \eqref{eq:euler}.
Since $\mathcal I_{\rm b}(a,b)={}_2F_1(a,b;1;t)$ and $\mathcal I_{\rm f}(a,b)={}_2F_1(-a,-b;1;t)$, \eqref{eq:euler} is Euler's transformation
${}_2F_1(a,b;1;t)=(1-t)^{1-a-b}\,{}_2F_1(1-a,1-b;1;t)$ \cite{Andrews:1999sf}.

\paragraph{Euler's transformation.}
By the hook-content formula \cite{Stanley:1999ec2}, with $c(\square)$ the column minus the row of a box and $h(\square)$ its hook length,
\begin{equation}
    {\rm H}(t;f)=\sum_{\ell}\,t^{|\ell|}\prod_{\square\in\ell}\Big(\frac{f+c(\square)}{h(\square)}\Big)^2\,,
    \label{eq:hook-content}
\end{equation}
over the diagrams with at most $N$ rows.
Its coefficients are polynomials in $f$.
At $f=-r$ the factor $f+c$ vanishes in the column $r+1$, the diagrams are cut to the rectangle $(r^N)$,
and the products become the dimensions of the transposed diagrams $\lambda=\ell^T\subset(N^r)$ under $U(r)$: ${\rm H}(t;-r)=Z_{\rm fer}(t)$ by \eqref{eq:Zfer-sum}.
Since ${\rm dim}_{U(N)}\ell=[N]_\ell/\prod h$ with $[a]_\ell=\prod_{\square\in\ell}(a+c(\square))$,
\eqref{eq:hook-content} is the hypergeometric series ${}_2F_1(f,f;N;t\,1_N)$ of matrix argument \cite{Kaneko:1993sj}.
Euler's transformation ${}_2F_1(a,b;c;X)=\det(1-X)^{c-a-b}\,{}_2F_1(c-a,c-b;c;X)$ \cite{Kaneko:1993sj} then gives
\begin{equation}
    (1-t)^{n_p(f)/2}\,{\rm H}(t;f)=(1-t)^{n_p(N-f)/2}\,{\rm H}(t;N-f)\,,\qquad n_p(f)=N(2f-N)\,,
    \label{eq:reflection}
\end{equation}
which with ${\rm H}(t;-r)=Z_{\rm fer}$ is \eqref{eq:bf}.

\paragraph{The Fermi sea.}
The fermionic color singlets are the states $P(\bD)|0\rangle$ \cite{Howe:1989nad}.
They form the multiplet $(N^r)$ of $U(2r)$, with highest weight $|{\rm top}\rangle=(\det\bD)^N|0\rangle$ of degree $Nr$,
and $\langle{\rm top}|P(\bD)Q(\bD)|0\rangle$ pairs the degrees $k$ and $Nr-k$ perfectly.
Indeed, the states that every $\langle{\rm top}|P(\bD)$ annihilates are mapped into themselves by the $\bD$'s, by $U(r)\times U(r)$ and,
since $\langle{\rm top}|\bar\bD=0$ and the commutator of a $\bD$ with a $\bar\bD$ is a generator of $U(r)\times U(r)$, by the $\bar\bD$'s:
they form a multiplet of $U(2r)$ that does not contain $|{\rm top}\rangle$, so there are none.
By Macaulay duality \cite{Bruns:1993cm} the relations are then the $P$ with $P(\partial_z)(\det z)^N=0$,
$(\det z)^N$ being the only polynomial of degree $Nr$ in an $r\times r$ matrix $z$ with the transformation of $|{\rm top}\rangle$ under $GL(r)\times GL(r)$.
So every fermionic color singlet is a derivative of the Fermi sea with respect to the fermionic mesons.

\section{The fermionic partition function at large \texorpdfstring{$N$}{N}}
\label{app:thermo}
The color integral of the fermionic model is the symmetric $E$-model of \cite{Santilli:2020}, whose large-$N$ free energy was obtained there. This appendix reproduces the result \eqref{eq:qc-general} from the eigenvalues of the color rotation, fixing the normalization from the number $n_s$ of secondary invariants, and recovers its corner $\rho\to0$ independently.

\paragraph{The eigenvalues of the color rotation.}
In the color integral \eqref{eq:Z-fer} let $\mu(\theta)$ be the density of the eigenvalues ${\rm e}^{\ii\theta}$ of $g$, normalized to one, and
\begin{equation}
    W(z)=\int\dd\theta\,\mu(\theta)\,\frac{z+{\rm e}^{\ii\theta}}{z-{\rm e}^{\ii\theta}}\,,\qquad W(0)=-1\,,\quad W(\infty)=1\,.
\end{equation}
For $N$ and $r$ large with $\rho=r/N$ fixed, the saddle point of the integrand $\prod_{a<b}|z_a-z_b|^2\prod_a|1+q\,z_a|^{2r}$ is, on the support of $\mu$,
\begin{equation}
    \tfrac12\big[W(z_+)+W(z_-)\big]=U(z)\,,\qquad U(z)=\rho\,\Big[\frac{1}{1+q\,z}-\frac{z}{z+q}\Big]\,,
    \label{eq:saddle-W}
\end{equation}
where $z_\pm$ are the two sides of the unit circle.
If the support is the whole circle, $W=2\rho/(1+qz)-1-2\rho$ inside, $W=-2\rho\,z/(z+q)+1+2\rho$ outside, and
\begin{equation}
    \mu(\pi)=\frac{1}{2\pi}\Big[1-\frac{2\rho\,q}{1-q}\Big]\,.
\end{equation}
The integral is then $(1-t)^{-r^2}$ up to exponentially small corrections, the first line of \eqref{eq:qc-general},
and the density vanishes at $\theta=\pi$ when $q=1/(1+2\rho)$, which is \eqref{eq:beta-c}.
Beyond it the support is an arc $|\theta|\le\theta_c$, and
\begin{equation}
    W(z)=U(z)+\frac{\rho\,q}{S}\,\sqrt{z^2-2z\cos\theta_c+1}\;\Big[\frac{1}{z+q}+\frac{1}{1+q\,z}\Big]\,,\qquad S^2=1+2q\cos\theta_c+q^2\,,
\end{equation}
with the square root cut along the arc and equal to $z$ at infinity; $W(\infty)=1$ gives $S=\rho\,(1+q)/(1+\rho)$.
Then
\begin{equation}
    \frac{1}{N^2}\,q\,\partial_q\log Z_{\rm fer}=\rho\,\big[1-W(-1/q)\big]=\frac{(1+2\rho)\,q}{1+q}-\frac12\,,
\end{equation}
and integrating from $q=1$, where $\log n_s\simeq N^2\varphi(\rho)$,
\begin{equation}
    \frac{1}{N^2}\log Z_{\rm fer}=\varphi(\rho)+(1+2\rho)\log\frac{1+q}{2}-\frac12\log q\,,
\end{equation}
which with ${\rm Tr}\,{\rm e}^{-\beta\bH_{\rm fer}}={\rm e}^{\beta Nr}Z_{\rm fer}$ is the second line of \eqref{eq:qc-general}.
The two lines and their first two derivatives agree at $\beta_c$, and the third derivatives with respect to $\beta$ differ by $(1+2\rho)^2/\big(4\rho(1+\rho)\big)$, which gives \eqref{eq:third-order}.
Both lines agree with the exact integral for $\rho=\frac12,1,2$ and $N$ up to $40$ (figure~\ref{fig:transition}b).

\paragraph{The corner $r\ll N$.}
\label{subsec:secondary-numerator-saddle}
For $\rho\to0$ the same free energy follows from a different integral.
Quantizing $Gr(r,2r)$ (section~\ref{sec:u2r}) gives
\begin{equation}
    \frac{s(t)}{n_s}=\frac{1}{\mathcal Z_r}\int_{[0,1]^r}\prod_{u=1}^r\dd x_u\,
    \prod_{u<v}(x_u-x_v)^2\prod_{u=1}^r\big[1-(1-t)\,x_u\big]^N\,,
    \label{eq:thermo-Jacobi}
\end{equation}
with $\mathcal Z_r$ its value at $t=1$ and $x_u$ the eigenvalues of the projection of a random $r$-plane onto a fixed one; for $r=1$ it gives $(1+t+\dots+t^N)/(N+1)$.
For $1\ll r\ll N$ at fixed $\kappa=2\beta N/r$, the $x_u$ form a logarithmic Coulomb gas on $[0,1]$ in the potential $\kappa\,x$, whose density detaches from $x=1$ at $\kappa=4$:
\begin{equation}
    \lim\frac{1}{r^2}\log\frac{s({\rm e}^{-2\beta})}{n_s}=\mathcal F(\kappa)=
    \begin{cases}
    -\dfrac\kappa2+\dfrac{\kappa^2}{32}\,,&0\le\kappa\le4\,,\\[8pt]
    -\dfrac32-\log\dfrac\kappa4\,,&\kappa\ge4\,.
    \end{cases}
    \label{eq:thermo-F-g}
\end{equation}
With $\beta=\kappa\rho/2$ this is the limit $\rho\to0$ of \eqref{eq:qc-general}: the transition is at $\kappa=4$, that is, $T_c=N/(2r)$,
and $\log(Z_N/Z_\infty)\simeq r^2\big[\mathcal F(\kappa)+\log\frac\kappa4+\frac32\big]$ vanishes for $\kappa\ge4$ and is $r^2(\kappa-4)^3/192$ just below, in agreement with \eqref{eq:third-order}.

\clearpage
\bibliographystyle{JHEP}
\bibliography{VectorModel}

\end{document}